%% file: main.tex
\documentclass{aa}

\nolinenumbers
\renewcommand{\linenumbers}{}

\usepackage{graphicx}
\usepackage{txfonts}
\usepackage{booktabs}
\usepackage{natbib}
\bibpunct{(}{)}{;}{a}{}{,}
\usepackage{xcolor}
\usepackage[colorlinks=true,linkcolor=blue!60!black,citecolor=blue!60!black,urlcolor=blue!60!black]{hyperref}

\newcommand{\astrolink}{\texttt{AstroLink}}
\newcommand{\fuzzycat}{\texttt{FuzzyCat}}
\newcommand{\gaia}{\textit{Gaia}}
\newcommand{\galax}{\texttt{galax}}
\newcommand{\kms}{\mathrm{km\,s^{-1}}}
\newcommand{\masyr}{\mathrm{mas\,yr^{-1}}}
\newcommand{\feh}{\mathrm{[Fe/H]}}
\newcommand{\mh}{\mathrm{[M/H]}}

\begin{document}

\title{The hierarchical structure of the Milky Way}
\subtitle{II. New star clusters and halo candidates confirmed with \textit{Gaia} DR4}

\author{
  Tobias Buck\inst{1, 2}
  \and
  William H. Oliver\inst{1, 2}
}

\institute{
  Interdisziplin\"ares Zentrum f\"ur Wissenschaftliches Rechnen, Universit\"at Heidelberg, Im Neuenheimer Feld 205, D-69120 Heidelberg, Germany\\
  \email{tobias.buck@iwr.uni-heidelberg.de, william.hardie.oliver@gmail.com}
  \and
  Universit\"at Heidelberg, Zentrum f\"ur Astronomie, Institut f\"ur Theoretische Astrophysik, Albert-Ueberle-Stra\ss e 2, D-69120 Heidelberg, Germany
}

\date{Received ...; accepted ...}

\abstract
  % context heading (optional)
  {Unbiased substructure mapping reconstructs Milky Way star formation, heating, and accretion. In Paper~I, \astrolink{} clustered over one billion \gaia{} DR3 stars in 5D astrometry, finding 7410 structures, 1409 uncatalogued across five benchmark catalogues.}
  % aims heading (mandatory)
  {We classify all 1409 uncatalogued structures to uncover missed clusters, associations, and halo remnants, verify them with \gaia{} DR4, and establish faint-end limits.}
  % methods heading (mandatory)
  {Combining \gaia{} DR3, SHBoost, spectroscopy (DESI, GALAH, APOGEE, LAMOST), MIST isochrones, and nine-catalogue star-level cross-matching, we remove contaminants and nested substructure, then apply local phase-space, photometric, extinction, structural, imaging, and orbital tests before DR4 verification.}
  % results heading (mandatory)
  {Over half of the 1409 structures are known matches (mostly moving groups), nested substructure (e.g.\ Magellanic Clouds), extragalactic contaminants, nearby-galaxy crowding artefacts, or dust/field fluctuations. Among isolated candidates, blind \gaia{} DR4 verification confirms 68 new compact, cold star clusters (97\% of bright candidates at $G_{\rm med} < 18.6$; 37 in 6D) plus cold extended associations and filaments. Confirmed clusters show significant mass segregation and a radial age dichotomy: none inside the solar circle exceed $1.4\,\mathrm{Gyr}$, whereas all old ($4$--$8\,\mathrm{Gyr}$) discoveries lie in the outer disc at $|Z_G| \approx 0.5$--$0.6\,\mathrm{kpc}$. Beyond the inner disc, DR4 reveals a young northern-warp OB cluster ($16$--$21\,\mathrm{kpc}$), a vertically heated outer-disc feather, and a 6D Sagittarius-outskirts overdensity ($25$--$27\,\mathrm{kpc}$), but no bright uncatalogued halo globular clusters or dwarfs. Every candidate fainter than $G_{\rm med} \approx 18.6$ disperses in DR4, exposing proper-motion noise truncation.}
  % conclusions heading (optional)
  {These discoveries trace active warp star formation, outer-disc survival of heated low-mass clusters, continuous hierarchical dissolution, and bright-halo completeness down to $G_{\rm med} \approx 18.6$. Reaching fainter structures in \gaia{} DR4 requires local extinction null tests and covariance-aware memberships.}


\titlerunning{The hierarchical structure of the Milky Way II}
\authorrunning{T. Buck \& W. H. Oliver}

\maketitle

\input{sections/01_introduction}
\input{sections/02_data_and_methods}
\input{sections/03_all1249_census}
\input{sections/04_stress_tests_and_orbits}
\input{sections/05_gold_and_frontier_discoveries}
\input{sections/06_discussion_and_conclusions}

\begin{acknowledgements}
T.B. is funded by the Carl-Zeiss-Stiftung through the NEXUS program. This work is supported by the Deutsche Forschungsgemeinschaft (DFG, German Research Foundation) -- 573580088. This work has made use of data from the European Space Agency (ESA) mission \gaia{} (\url{https://www.cosmos.esa.int/gaia}), processed by the \gaia{} Data Processing and Analysis Consortium (DPAC), together with public catalogues from SHBoost, DESI~DR1, GALAH, APOGEE, LAMOST, the Unified Cluster Catalogue, SIMBAD, and VizieR. This research has made use of \texttt{hips2fits}, a service provided by CDS, Strasbourg Astronomical Observatory, France. The Digitized Sky Surveys were produced at the Space Telescope Science Institute under U.S.\ Government grant NAG W-2166.
\end{acknowledgements}

\bibliographystyle{aa}
\bibliography{references}

\begin{appendix}
\input{sections/07_appendix}
\end{appendix}

\end{document}

%% file: sections/01_introduction.tex
\section{Introduction}
\label{sec:intro}

Star clusters, moving groups, and stellar streams preserve a fossil record of star formation, dynamical heating, and satellite accretion across the history of the Milky Way \citep{Helmi2020}, providing empirical benchmarks for both sub-grid star-formation prescriptions \citep{Buck2019,Krumholz2019} and cosmological simulations of Milky Way-mass galaxy formation and merger-driven disc evolution \citep{Grand2017,Hopkins2018,Buck2020,Buder2026a,Buder2026b}. Over the past decade, precise astrometry and homogeneous photometry such as from \gaia{} Data Release~3 \citep[DR3;][]{GaiaDR3_2023} have transformed our census of these structures, driving a rapid expansion in catalogues of Galactic open clusters \citep{CantatGaudin2020,CastroGinard2022,He2022,Hunt2023,Perren2023,Hunt2024}, globular clusters \citep{Vasiliev2021}, dwarf galaxies \citep{Battaglia2022}, and tidal streams \citep{Malhan2018,Ibata2019,Ibata2021,Malhan2022,Mateu2023}. Together, the latest release of the Unified Cluster Catalogue \citep[UCC;][]{Perren2023}\footnote{\url{https://ucc.ar/}; version 260615, \url{https://doi.org/10.5281/zenodo.20705026}} now lists more than 18\,000 candidate star clusters across the sky, creating the impression that the bright \gaia{} DR3 cluster census may already be approaching completeness.

Yet most existing searches are tailored to a single object class and rely on spatial tiling, fixed density thresholds, or assumed cluster morphologies. In Paper~I \citep{Oliver2026}, we took a complementary approach by applying the model-agnostic, hierarchical density-based clustering algorithm \astrolink{} \citep{Oliver2024} directly to a locally magnitude-complete sample of over one billion \gaia{} DR3 stars in five-dimensional astrometric space. Weighted by the inverse survey selection function and mapped through a precision-stabilising distance contraction, \astrolink{} identified 7410 statistically significant structures ($S \ge 3.8\sigma$) spanning compact bound clusters, extended moving groups, Magellanic complexes, and diffuse streams. When cross-matched against five benchmark catalogues--\citet{Hunt2024}, the UCC \citep{Perren2023}, \citet{Vasiliev2021}, \citet{Battaglia2022}, and \texttt{galstreams} \citep{Mateu2023}--a striking subset of 1409 clusters (19.0\% of the catalogue, containing 120\,819 unique stars) returned no positive-overlap counterpart in any of the five reference lists.

What actually hides in this uncatalogued tail of the Milky Way's phase-space hierarchy? Because Paper~I intentionally refrained from imposing astrophysical priors during clustering, an unmatched 5D overdensity does not automatically correspond to a new star cluster. At high Galactic latitudes, background quasars and resolved knots in nearby galaxies pile up near zero parallax and proper motion, while the distance contraction of Paper~I naturally compresses distant halo field stars into apparent proper-motion clumps. Along the Galactic plane, patchy interstellar extinction can carve artificial density enhancements (dust windows), and coherent spiral-arm ripples can mimic loose associations. Conversely, genuine clusters that were recently catalogued outside the five Paper~I reference sets, or diffuse moving groups whose membership overlap fell below strict Jaccard thresholds, can also appear formally unmatched. Distinguishing genuine discoveries from these subtle failure modes is not only essential for completing the \gaia{} DR3 cluster census, but also directly informs how blind clustering methods must be validated as \gaia{} Data Release~4 \citep[DR4;][]{GaiaDR4_2026} arrives.

In this paper, we carry out the first complete, unbiased astrophysical characterisation of all 1409 uncatalogued \astrolink{} structures from Paper~I. Rather than pre-filtering the sample, we classify every structure uniformly using full \gaia{} DR3 astrometry, photometry, source classifications, and radial velocities, complemented by SHBoost stellar parameters \citep{Khalatyan2024}, ground-based spectroscopy from DESI~DR1 \citep{DESIDR1_2025}, GALAH \citep{Buder2021,Buder2024}, APOGEE \citep{Abdurrouf2022}, and LAMOST \citep{Cui2012}, homogeneous MIST isochrone modelling \citep{Choi2016}, and Paper~I's exact star-level availability-aware cross-matching extended to four additional \gaia{}-era catalogues \citep{Kounkel2019,Kounkel2020,CantatGaudin2020,CastroGinard2022}. Building on this global census, we pursue two parallel discovery tracks: first, we subject all 438 isolated Tier~1 cluster candidates (defined in Sec.~\ref{sec:data_xmatch}) uniformly to morphology-adaptive validation tests and 6D Galactic orbit integrations in \galax{} \citep{Starkman2024} specifically designed to isolate a high-purity Track~A DR3 sample of 84 compact, gravitationally bound Gold star-cluster candidates; second, we retain extended, elongated, and lower-surface-density structures in Track~B, investigating 13 outer-disc, halo, and bulge Frontier candidates alongside dedicated appendix audits of 15 single-star overlap systems and 16 notable extended/elongated structures. Finally, we immediately cross-match all 97 Gold and Frontier discoveries (2474 member stars) against the newly released \gaia{} DR4 astrometry and deeper RVS radial velocities to distinguish confirmed cold clusters (68 of 84 Gold candidates) from faint noise-truncated overdensities and directly quantify the faint-end limits of blind DR3 clustering.

The structure of this paper is as follows. In Sec.~\ref{sec:data} we describe the multi-survey data compilation, availability-aware cross-matching, isochrone modelling, candidate tiering, and validation framework. In Sec.~\ref{sec:census} we present the complete physical breakdown of all 1409 uncatalogued structures. Sec.~\ref{sec:stresstests} details our uniform validation diagnostics across all 438 Tier~1 candidates, structural fits, optical imaging, 6D Galactic orbit integrations, and blind \gaia{} DR4 verification alongside the faint-end clustering horizon. In Sec.~\ref{sec:discoveries} we present the DR4-confirmed Gold star clusters, outer-disc and halo Frontier discoveries, and extended/boundary systems. Finally, Sec.~\ref{sec:discussion} synthesises the astrophysical implications for Milky Way assembly and disc evolution, outlines methodological lessons for full-sky \gaia{} DR4 clustering (Paper~III), and summarises our conclusions.

%% file: sections/02_data_and_methods.tex
\section{Data and evaluation methodology}
\label{sec:data}

\subsection{The uncatalogued \astrolink{} sample}
\label{sec:data_sample}

Our parent sample consists of all 1409 clusters in the public Paper~I \astrolink{} DR3 catalogue \citep{Oliver2026} that have zero positive-overlap match in any of the five external catalogues evaluated in that work. Because \astrolink{} organises overdensities into a tree, the published stellar catalogue assigns each clustered star to the deepest node to which it belongs. To recover the complete physical membership of every structure, we reconstruct full membership lists by traversing the hierarchy and collecting all stars assigned either directly to a given node or to any of its descendants. Across all 1409 unmatched structures this yields 127\,420 cluster memberships drawn from 120\,819 unique \gaia{} DR3 stars, with detection significances spanning $S = 3.8$--$12.3\sigma$ and cluster sizes extending up to $1.5 \times 10^4$ stars.

A structural distinction immediately separates two populations within this hierarchy. For 1161 clusters, neither the cluster itself nor any ancestor node in the \astrolink{} tree is matched to a known catalogue object; we refer to these as isolated unknowns. The remaining 248 clusters are nested descendants of a matched parent structure---predominantly star-forming complexes embedded within the Large and Small Magellanic Clouds, the Sagittarius system, or nearby OB associations. Keeping track of this hierarchical ancestry prevents internal substructure of already known massive systems from being counted as independent Milky Way discoveries.

\subsection{Multi-survey astrometric, photometric, and spectroscopic data}
\label{sec:data_surveys}

To characterise all 1409 structures uniformly, we retrieved \gaia{} DR3 astrometry, three-band photometry, quality diagnostics, Discrete Source Classifier \citep[DSC;][]{Delchambre2023} probabilities, GSP-Phot extinctions \citep{Andrae2023}, radial velocities, and GSP-Spec/FLAME parameters for all 120\,819 unique member stars. We augmented these with two spectroscopic layers: (i)~SHBoost~2024 \citep{Khalatyan2024} (39\,105 stellar matches across 1201 clusters, providing photometric metallicities, extinctions, temperatures, and masses where ground-based spectra are absent), and (ii)~archival spectroscopic surveys---\gaia{} RVS and GSP-Spec \citep{RecioBlanco2023}, GALAH~DR3/DR4 \citep{Buder2021,Buder2024}, DESI~DR1 \citep{DESIDR1_2025}, APOGEE~DR17 \citep{Abdurrouf2022}, and LAMOST~DR7 \citep{Cui2012}. Querying DESI~DR1 across all 776 clusters north of $\delta = -33^\circ$ returned 680 faint ($G = 17$--$20$) spectra, cleanly separating 42 clusters with stellar spectra from 39 background quasar/galaxy clumps. Combined across all surveys, 610 clusters have at least one radial velocity, 279 have $N_{\rm RV} \ge 3$, and 145 have quality-filtered spectroscopic metallicities (requiring clean GSP-Spec and GALAH stellar-parameter flags to remove hot-star template artefacts).

\subsection{Cross-matching, isochrone modelling, and candidate tiering}
\label{sec:data_xmatch}

In Paper~I, every \astrolink{} structure was cross-matched star by star against \citet{Hunt2024} (7167 clusters), the 2026 UCC release \citep[18\,299 entries;][]{Perren2023}, \citet{Vasiliev2021}, \citet{Battaglia2022}, and \texttt{galstreams} \citep{Mateu2023} using availability-aware recovery, purity, Jaccard index, and the bidirectional nine-state relationship classification ($\mathrm{rel} = 0$--$8$, where $\mathrm{rel} = 8$ denotes zero shared $P_{\rm mem} \ge 0.5$ members). Preserving exact consistency with Paper~I, we apply the identical availability-aware star-level algorithm on Paper~I's 1.032-billion-star input subsample $S_A$ (reproducing Paper~I's UCC indices to $0.00$ across all 7410 clusters) to four additional \gaia{}-era catalogues with star-level membership tables: Theia~\citet[KC19; 1640 strings, 288\,370 stars]{Kounkel2019}, Theia~\citet[KCS20; 8293 groups, 987\,376 stars]{Kounkel2020}, \citet[CG20; 2017 clusters, 234\,128 stars with $P_{\rm mem} \ge 0.5$]{CantatGaudin2020}, and \citet[CG22; 628 UBC clusters, 25\,466 stars]{CastroGinard2022}. For DR2-based catalogues (KC19, KCS20, CG20), exact 64-bit \texttt{source\_id} joins are supplemented by a $1.0''$ coordinate rescue for DR2$\to$DR3 re-indexed stars (recovering 17 stars in KC19 and 27 in KCS20). Any cluster with $n_{\rm inter} \ge 1$ ($\mathrm{rel} \neq 8$) is classified as a matched known structure, while all 15 single-star ($n_{\rm inter} = 1$) overlap systems are audited separately in Appendix~\ref{app:sso_extended}. Strictly separated from this nine-catalogue star-level join, we perform a supplementary positional check against pre-\gaia{} centroid-only legacy lists---MWSC \citep{Kharchenko2013}, \citet{Bica2019}, and SIMBAD \citep{Wenger2000}---requiring proper-motion and distant-parallax ($\varpi < 0.25\,\mathrm{mas}$) consistency near globular clusters and excluding extragalactic or Magellanic identifiers.

Excluding 68 extragalactic contaminants (Sec.~\ref{sec:census_contam}) and two systems lacking two-band photometry, we derived homogeneous distances, ages, metallicities, and extinctions for 1339 Milky Way structures by fitting solar-scaled MIST~v1.2 isochrones \citep{Choi2016} (\texttt{phase} $\ge 0$, $\log_{10}(\mathrm{age/yr}) = 6.6$--$10.10$ [$4\,\mathrm{Myr}$--$12.6\,\mathrm{Gyr}$], $\feh = -2.0$ to $+0.5\,\mathrm{dex}$, \citealt{WangChen2019} extinction) in the \gaia{} DR3 $(G, G_{\rm BP}-G_{\rm RP})$ CMD. Metallicity searches three nearest $0.25\,\mathrm{dex}$ nodes around the clean spectroscopic median when $N_{\rm spec,[Fe/H]} \ge 2$ (four nodes for $\feh \le -0.65$), defaulting otherwise to SHBoost median $\mh$ (or $-0.25\,\mathrm{dex}$). Fits minimise a 90\%-trimmed Huber loss in orthogonal colour--magnitude distance (with a $0.35\times$ bright-star weight at $G < G_{\rm med} - 1.5$) over a local distance-modulus window ($\pm 1.4\,\mathrm{mag}$, refined within $\pm 0.8\,\mathrm{mag}$ inside $\mathrm{DM} \in [5, 19]$) with weak Gaussian priors on distance (from parallax when $\varpi > 0.20\,\mathrm{mas}$ and $\varpi/\sigma_\varpi > 5$, else SHBoost) and SHBoost $A_V$, quantified by the median orthogonal colour residual $\Delta c$. For distant hot OB clusters or halo giants where FGK-trained SHBoost underestimates distance (e.g.\ \texttt{1-1339}, \texttt{1-2070}), we relax the local distance window during targeted \gaia{} DR4 refits (Sec.~\ref{sec:discoveries}). Profiling the loss curve across age yields plausible intervals and flags turnoff/RGB fits at the $12.6\,\mathrm{Gyr}$ grid limit (\texttt{old\_grid\_bound}) and lower-main-sequence-only fits spanning $\ge 1.0\,\mathrm{dex}$ (\texttt{ms\_unconstrained}).

Combining our hierarchical ancestry flags, catalogue cross-matches, archival spectroscopic kinematics, and MIST fits, we classify all 1409 structures sequentially into six top-level categories prior to targeted validation. First, we remove extragalactic contaminants (DESI~DR1 $(N_{\rm QSO} + N_{\rm gal}) \ge 3$ exceeding $N_{\rm star}$, \gaia{} DSC $f_{\rm QSO} \ge 0.30$, $f_{\rm gal} \ge 0.30$, or median $P_{\rm star} < 0.35$, or zero-motion knots with $|\boldsymbol{\mu}| < 1.2\,\masyr$, $\varpi_w < 0.15\,\mathrm{mas}$, and $r_{50} \le 12'$ inside bright nearby galaxies), nested descendants of Paper~I matched parents, foreground Milky Way crowding artefacts projected onto the optical discs of M31 ($<1.5^\circ$), NGC~185 ($<0.30^\circ$), or M83 ($<0.25^\circ$), known catalogue matches ($n_{\rm inter} \ge 1$ in KCS20/KC19/CG20/CG22 plus legacy matches), and spectroscopically refuted hot field overdensities ($N_{\rm RV} \ge 3$ with robust median-absolute-deviation radial-velocity dispersion $\sigma_{\rm RV} = 1.4826 \times \mathrm{MAD} > 35\,\kms$). From the remaining 902 isolated, catalogue-clean Milky Way structures, we define \emph{Tier~1} new cluster candidates (438 systems) via either a 6D spectroscopic branch---$N_{\rm RV} \ge 4$, $\sigma_{\rm RV} \le 10.0\,\kms$, and $\Delta c \le 0.145\,\mathrm{mag}$, or $N_{\rm RV} \ge 5$, $\sigma_{\rm RV} \le 13.5\,\kms$, and $\Delta c \le 0.080\,\mathrm{mag}$ (44 systems)---or a compact 5D isochrone-locked branch---$r_{50} \le 18'$, total 2D MAD-based proper-motion dispersion $\sigma_\mu = (\sigma_{\mu_\alpha^*}^2 + \sigma_{\mu_\delta}^2)^{1/2} \le 0.55\,\masyr$ (relaxed to $1.2\,\masyr$ for $d_{\rm iso} < 0.85\,\mathrm{kpc}$), $\Delta c \le 0.075\,\mathrm{mag}$, and $N_\star \ge 15$ or $S \ge 4.2\sigma$ (394 systems). Remaining isolated structures meeting looser coherence thresholds---cold RV pairs/groups ($N_{\rm RV} \ge 2$, $\sigma_{\rm RV} \le 10.0\,\kms$, $\Delta c \le 0.15\,\mathrm{mag}$), high-latitude/distant candidates ($|b| \ge 12^\circ$ or $d_{\rm iso} \ge 5.0\,\mathrm{kpc}$, $\Delta c \le 0.105\,\mathrm{mag}$, $\sigma_\mu \le 0.65\,\masyr$, $r_{50} \le 30'$), or moderate disc candidates ($r_{50} \le 22'$, $\sigma_\mu \le 0.85\,\masyr$, $\Delta c \le 0.105\,\mathrm{mag}$, $N_\star \ge 15$)---form \emph{Tier~2} promising candidates (238 systems), while broader ($r_{50} > 25'$ or $\sigma_\mu > 1.2\,\masyr$) or weak-CMD fluctuations (226 systems) are grouped as uninteresting overdensities.

\begin{figure*}
  \centering
  \includegraphics[width=0.94\textwidth]{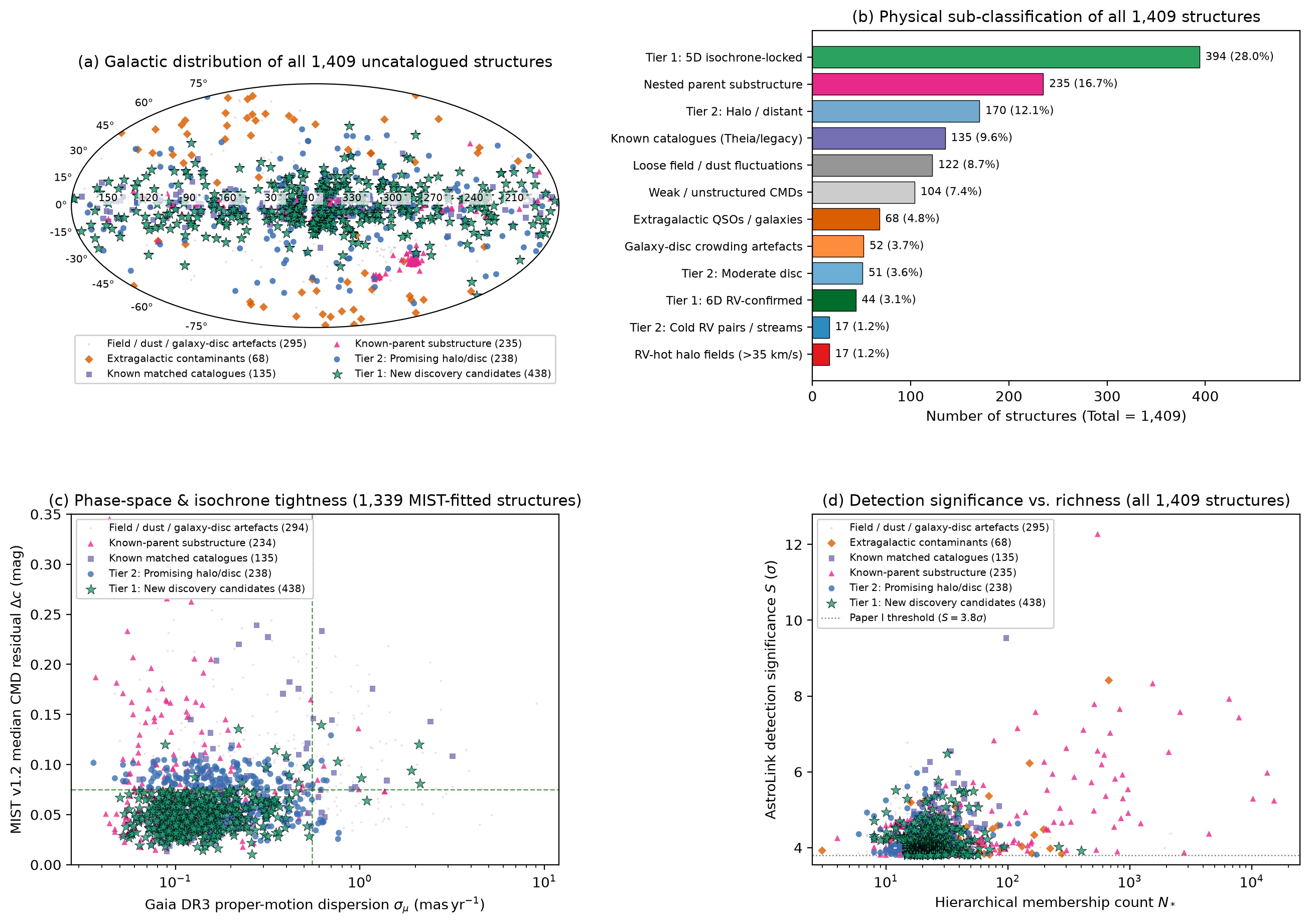}
  \caption{Complete astrophysical census of all 1409 uncatalogued \gaia{} DR3 \astrolink{} structures. (a)~Galactic Mollweide map colour-coded by category: isolated Tier~1 candidates (438, green stars), missed known clusters (135, purple squares), nested Milky Way/Magellanic substructures (235, pink triangles), and extragalactic contaminants (68, orange diamonds). (b)~Counts across all twelve sub-classifications, highlighting the 52 foreground Milky Way selection-function artefacts projected onto M31, NGC~185, and M83. (c)~Median MIST CMD residual $\Delta c$ versus proper-motion dispersion $\sigma_\mu$ across all 1339 MIST-fitted Milky Way structures. (d)~Detection significance $S$ versus hierarchical member count $N_\star$.}
  \label{fig:census}
\end{figure*}

\subsection{Track~A bound-cluster validation and Galactic orbit integration}
\label{sec:data_stress}

Because patchy extinction windows and spiral-arm waves can mimic clean CMDs and narrow proper motions while \astrolink{} also recovers genuine moving groups, elongated associations, and streams our validation framework is explicitly two-track. We evaluate all 438 isolated Tier~1 candidates together with 10 high-reward Tier~2 outer-disc, halo, and bulge Frontier and benchmark targets (including \texttt{1-2950} and dust-window benchmark \texttt{1-705}; 448 systems in total, plus the 15 single-star overlap systems audited identically in Appendix~\ref{app:sso_extended}) using five uniform diagnostics (full mathematical definitions in Appendix~\ref{app:annulus}) designed to isolate compact, gravitationally bound star clusters in \emph{Track~A} while retaining extended or lower-surface-density systems in \emph{Track~B}:
\begin{enumerate}
  \item \emph{Exact untruncated morphology-adaptive 5D local contrast ($\Sigma_{\rm core,ell}/\Sigma_{\rm field,5D}$) and \citet{LiMa1983} significance ($Z_{\rm LiMa}$).} Using complete, untruncated \gaia{} DR3 counts ($\mathrm{RUWE} < 1.2$, $G \le G_{75}$) across an uncapped outer control annulus (restricted to transverse flanking sectors $|\Delta\theta| > 30^\circ$ when $b/a < 0.6$, with \citealt{Gehrels1986} $1\sigma$ lower limits where $k_{\rm bg} = 0$), $\Sigma_{\rm core,ell}/\Sigma_{\rm field,5D}$ conservatively compares clustered members inside the eigen-aligned 50\%-enclosed ellipse against the local 5D field density, while $Z_{\rm LiMa}$ and $f_{\rm contam}$ evaluate apples-to-apples total on-region counts $N_{\rm on}$ against the same background ring.
  \item \emph{Local-field CMD permutation test ($p_{\rm CMD}$, $Z_{\rm CMD}$).} Three hundred magnitude-matched random draws of $N_\star$ stars from a spatially uniform control-annulus subsample measure the empirical chance probability $p_{\rm CMD}$ of matching the observed isochrone residual $\Delta c$.
  \item \emph{Parallax-matched extinction null test ($\Delta A_G$).} Comparing median \gaia{} GSP-Phot $A_G$ of cluster members exclusively against parallax-matched control-annulus stars removes foreground/background dust gradients and exposes arcminute-scale dust holes (which survive Paper~I's observed-$G$ selection-function weighting) as negative $\Delta A_G$ paired with low 5D contrast.
  \item \emph{Structural profiles, mass segregation, and blending sanity checks.} We fit 2D truncated \citet{Plummer1911} profiles via maximum likelihood (checked with a Kolmogorov--Smirnov test), test for 2D radial mass segregation via one-sided Mann--Whitney $U$ rank-sum tests \citep{MannWhitney1947}, and verify non-redundant blending indicators (astrometric excess noise, image-parameter harmonic amplitude, and visibility periods) alongside Paper~I's built-in $\mathrm{RUWE} < 1.2$ and $S_{\rm Gaia} > 0.99$ cuts.
  \item \emph{Optical sky imaging.} We inspect DSS2-Color cutouts \citep{Lasker1990} via CDS \texttt{hips2fits} \citep{Fernique2015} across all Gold and Frontier discoveries to exclude diffraction spikes, nebular artefacts, or background galaxies.
\end{enumerate}

Finally, for all 57 validated Gold, Frontier, and benchmark systems with archival radial velocities (and all newly \gaia{} DR4 6D-unlocked systems in Sec.~\ref{sec:disc_dr4}), we integrate $\pm 1\,\mathrm{Gyr}$ Milky Way orbits in \texttt{MilkyWayPotential2022} \citep{PriceWhelan2017} using \galax{} \citep{Starkman2024} with 200 Monte Carlo realisations per cluster ($R_\odot = 8.178\,\mathrm{kpc}$, \citealt{GRAVITY2019}; $Z_\odot = 20.8\,\mathrm{pc}$, \citealt{BennettBovy2019}; $\boldsymbol{V}_\odot = (11.1, 248.0, 7.25)\,\kms$, \citealt{Schonrich2010,ReidBrunthaler2020}; prograde-positive $L_Z = R_G V_\phi$). Orbits based on $N_{\rm RV} < 3$ archival velocities are treated as provisional until multi-star \gaia{} DR4 RVS velocities become available. We classify orbits as thin disc ($z_{\max} \le 0.70\,\mathrm{kpc}$, $e \le 0.22$, subdivided at $r_{\rm apo} = 11.5\,\mathrm{kpc}$), thick disc/transition ($0.70 < z_{\max} \le 2.50\,\mathrm{kpc}$ or $0.22 < e \le 0.45$), and halo or vertically excited outer disc ($z_{\max} > 2.50\,\mathrm{kpc}$ or $e > 0.45$).

%% file: sections/03_all1249_census.tex
\section{Physical anatomy of the uncatalogued structures}
\label{sec:census}

\begin{figure*}[t]
  \centering
  \includegraphics[width=0.96\textwidth]{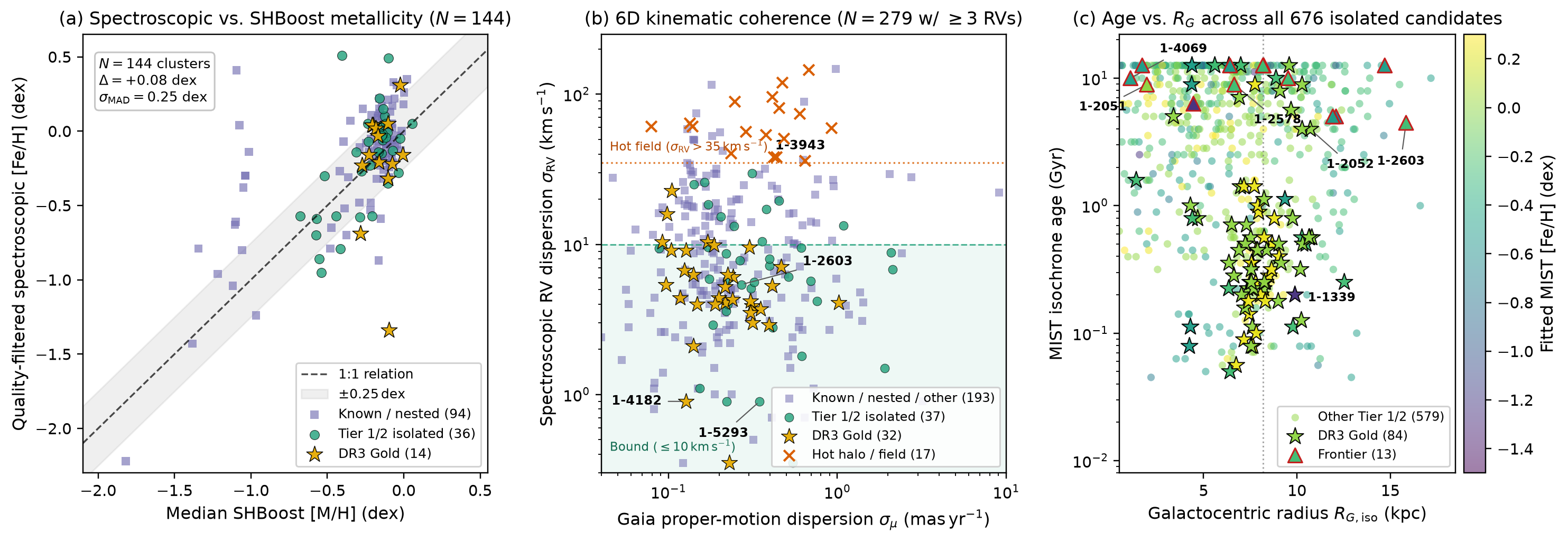}
  \caption{Global spectroscopic and stellar-population checks across the 1409-cluster sample. (a)~Quality-filtered spectroscopic metallicities (\gaia{} GSP-Spec, GALAH, APOGEE, LAMOST) against SHBoost $\mh$ across 144 overlapping Milky Way clusters ($\Delta = +0.08\,\mathrm{dex}$, $\sigma_{\rm MAD} = 0.25\,\mathrm{dex}$). (b)~Radial-velocity dispersion $\sigma_{\rm RV}$ versus proper-motion dispersion $\sigma_\mu$ across 279 clusters with $N_{\rm RV} \ge 3$, cleanly separating cold bound clusters ($\sigma_{\rm RV} \lesssim 10\,\kms$) from 17 hot halo fields ($\sigma_{\rm RV} > 35\,\kms$). (c)~Best-fit MIST age versus Galactocentric radius $R_{G,\mathrm{iso}}$ across all 676 isolated Tier~1/2 candidates, highlighting the 84 DR3 Gold candidates (stars) and 13 Frontier systems (red-edged triangles).}
  \label{fig:specval}
\end{figure*}

\input{tables/table1_census}

Applying the evaluation framework of Sec.~\ref{sec:data} divides the 1409 Paper~I unmatched structures into six physically distinct regimes (Table~\ref{tab:census}, Fig.~\ref{fig:census}).

\subsection{Known catalogue matches and nested Magellanic substructure}
\label{sec:census_known}

Slightly over a quarter of the 1409 structures correspond to previously catalogued systems or nested descendants inside matched parents. First, 235 structures (16.7\%) are Milky Way or Magellanic nested nodes inside an already matched Paper~I parent (reconciling all 248 nested nodes once 13 nested extragalactic clumps are counted in Sec.~\ref{sec:census_contam}), predominantly star-forming complexes within the LMC and SMC (e.g.\ \texttt{1-2604-31} and \texttt{1-2604-38} at $d \approx 50\,\mathrm{kpc}$, $\mathrm{RV} \approx +280$--$292\,\kms$), plus Sagittarius and nearby OB associations.

Second, extending Paper~I's exact star-level availability-aware cross-matching to four additional \gaia{}-era catalogues recovers 131 isolated matched structures (145 total before removing 13 nested nodes and one $r_{50}=93'$ M31-disc artefact, \texttt{1-5645}). \citet{CastroGinard2022} returns zero matches and \citet{CantatGaudin2020} yields one isolated match (\texttt{1-2356}, sharing one star with UFMG~1), confirming that Paper~I's matching against \citet{Hunt2024} and the 2026 UCC already captured essentially all published open clusters. Virtually all new star-level matches (130 isolated structures, 66 also in KC19) come from the expansive 8293-group Theia~KCS20 catalogue \citep{Kounkel2020} (median $n_{\rm inter} = 8$, IQR $4$--$13$; 47 True~1--1, 68 True~Merged, 15 split/sub-cluster overlaps). Fifteen isolated systems (14 KCS20, one CG20) overlap by only a single star ($n_{\rm inter} = 1$); adhering strictly to Paper~I's $\mathrm{rel} \neq 8$ rule keeps Papers~I and~II consistent, while all 15 are audited and DR4-verified in Sec.~\ref{sec:extended_boundary} and Appendix~\ref{app:sso_extended}. Our supplementary centroid-only legacy check adds four verified Milky Way matches---\texttt{1-4651} (MWSC \texttt{Cam\_OB3}), \texttt{1-2208} (Cl~Ferrero~54), \texttt{1-1439-1} (\texttt{[HOG2000] 11}), and \texttt{1-3869} (Price-Whelan~1; \citealt{PriceWhelan2019}, GALAH~DR4 $\mathrm{RV} = +274.0\,\kms$, $\feh = -0.79$)---for 135 known matches (9.6\%) overall.

\subsection{Extragalactic contaminants, galaxy-disc artefacts, and field fluctuations}
\label{sec:census_contam}

At high latitudes, three contaminant classes account for roughly a quarter of the unmatched catalogue. First, 68 structures (4.8\%; 55 isolated, 13 nested) are extragalactic: 24 confirmed spectroscopically by DESI~DR1 (539 unique quasars at $z = 0.15$--$3.52$, median $z = 1.53$, plus 17 galaxies; e.g.\ \texttt{1-3690} contains 106 quasars and zero stars) and 44 via \gaia{} DSC probabilities or resolved nearby galaxies (NGC~55 [\texttt{1-3478}], M83 [\texttt{1-3889}], M101 [\texttt{1-5145}]). Every DESI-confirmed quasar clump is caught by \gaia{} DSC probabilities.

Second, 295 structures (20.9\%) are uninteresting overdensities exposing two subtle failure modes of blind 5D clustering alongside 122 loose field/extinction features and 104 weak-CMD fluctuations:
\begin{itemize}
  \item \emph{Foreground Milky Way crowding artefacts on nearby galaxy discs (52 structures).} Projected onto M31 (34, $<1.5^\circ$; e.g.\ \texttt{1-3949}), NGC~185 (12, $<0.30^\circ$), and M83 (6, $<0.25^\circ$), these carry foreground Milky Way astrometry ($\varpi = 0.2$--$5.8\,\mathrm{mas}$, $|\boldsymbol{\mu}| = 1$--$15\,\masyr$): unresolved galaxy light depresses \gaia{} completeness $S_{\rm tot}$, so Paper~I's $1/S_{\rm tot}$ weighting amplifies foreground stars across the galaxy footprint.
  \item \emph{Distance-contracted hot halo fields (17 structures).} Seventeen isolated high-latitude clusters with $N_{\rm RV} \ge 3$ exhibit hot field dispersions ($\sigma_{\rm RV} > 35\,\kms$), including compact-looking \texttt{1-3943} ($\mathrm{RV} = -119.8 \pm 53.7\,\kms$) and extended stream mimics \texttt{1-4228}, \texttt{1-4696}, \texttt{1-4706}, and \texttt{1-4968} ($\sigma_{\rm RV} = 74$--$136\,\kms$). Because distant halo stars have uncertain parallaxes and small proper motions, Paper~I's distance contraction compresses an extended volume of unrelated halo stars onto a narrow shell in feature space.
\end{itemize}

\begin{figure*}[t]
  \centering
  \includegraphics[width=0.94\textwidth]{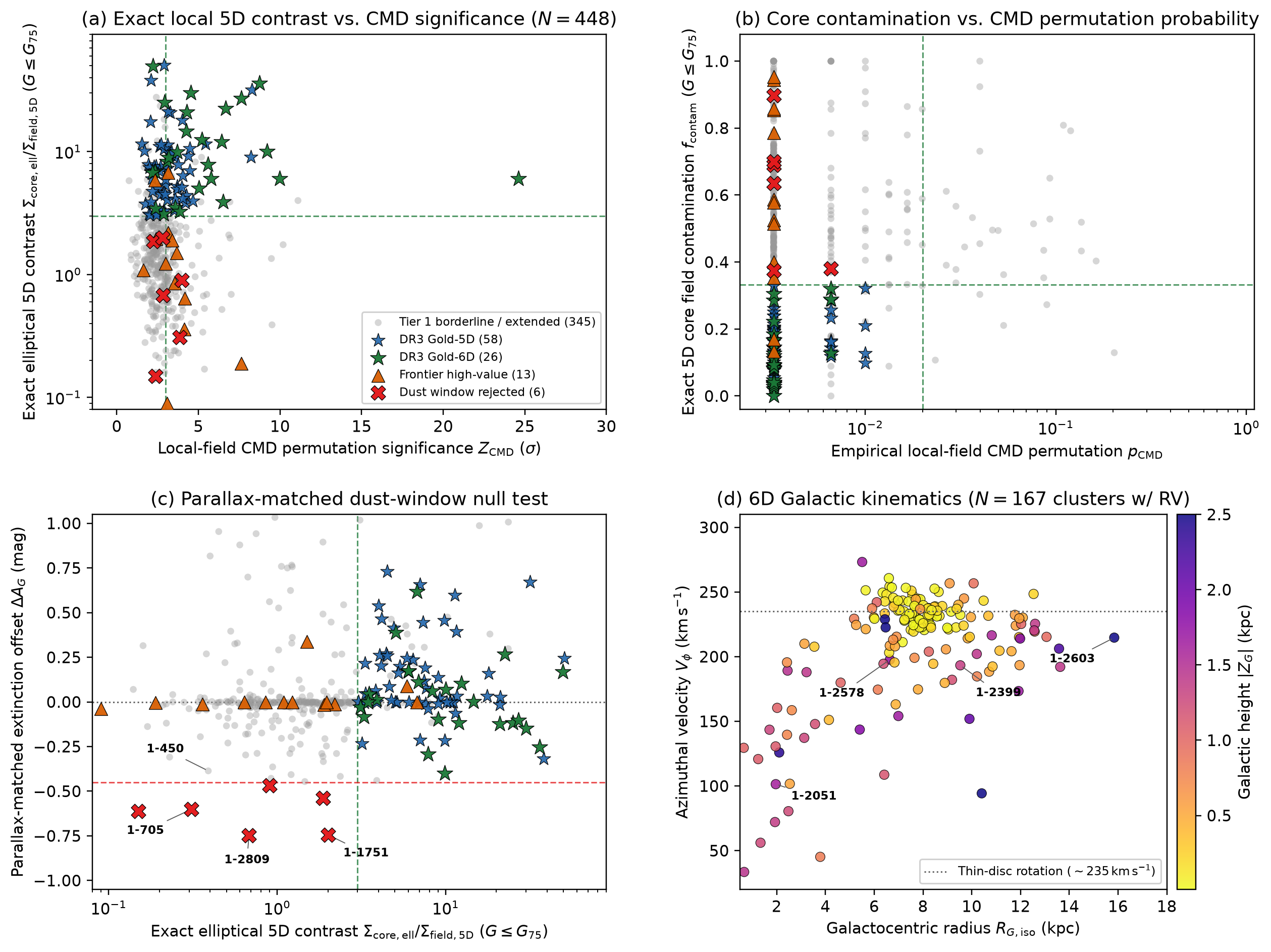}
  \caption{Uniform validation diagnostics across all 438 isolated Tier~1 candidates plus 10 Tier~2 Frontier and benchmark targets ($N = 448$). (a)~Conservative, exact untruncated morphology-adaptive elliptical local 5D member-only contrast $\Sigma_{\rm core,ell}/\Sigma_{\rm field,5D}$ ($G \le G_{75}$) versus CMD permutation significance $Z_{\rm CMD}$; all 84 Track~A DR3 Gold candidates (26 Gold-6D green stars, 58 Gold-5D blue stars) occupy the upper-right quadrant ($\ge 3.0\times$ and $p_{\rm CMD} \le 0.02$), where the two overlapping Frontier triangles (\texttt{1-2578} and \texttt{1-4375}) fail Track~A's physical compactness cut ($r_{50} = 13.5$ and $20.3\,\mathrm{pc} > 12.5\,\mathrm{pc}$). (b)~Expected local 5D core contamination $f_{\rm contam}$ (Appendix~\ref{app:annulus}) versus $p_{\rm CMD}$. (c)~Parallax-matched extinction offset $\Delta A_G$, exposing six low-contrast dust windows below $-0.45\,\mathrm{mag}$ (red crosses, e.g.\ \texttt{1-705}) while verified clusters scatter around zero and the annotated grey point \texttt{1-450} marks our extended Perseus/outer-arm benchmark ($\Delta A_G = -0.39\,\mathrm{mag}$, caught by its $0.39\times$ 5D contrast). (d)~Galactocentric azimuthal velocity $V_\phi$ versus $R_{G,\mathrm{iso}}$ for 167 tested systems with spectroscopic RVs, colour-coded by $|Z_G|$.}
  \label{fig:stresstests}
\end{figure*}

\subsection{Isolated star-cluster candidates and stellar-population checks}
\label{sec:census_candidates}

Applying the candidate tiering criteria of Sec.~\ref{sec:data_xmatch} yields 676 isolated Milky Way discovery candidates (48.0\% of 1409) with zero star-level overlap across all nine reference catalogues: 438 Tier~1 candidates (31.1\%; 44 on the 6D spectroscopic branch, including the DESI-confirmed Anticentre structure \texttt{1-2603}, and 394 on the compact 5D isochrone-locked branch) and 238 Tier~2 promising candidates (16.9\%; 170 high-latitude/distant systems including \texttt{1-3722}, 51 moderate disc candidates, and 17 cold RV pairs/streams). All 13 Track~B Frontier discoveries (Sec.~\ref{sec:frontier}) lie within this Tier~1 (6) and Tier~2 (7) pool.

Figure~\ref{fig:specval} confirms the global coherence of our derived parameters. Quality-filtered spectroscopic metallicities agree closely with SHBoost $\mh$ across 144 overlapping Milky Way clusters ($\Delta = +0.08\,\mathrm{dex}$, $\sigma_{\rm MAD} = 0.25\,\mathrm{dex}$; Fig.~\ref{fig:specval}a, with rare single-star outliers like \texttt{1-5319} motivating our $N_{\rm spec,[Fe/H]} \ge 2$ anchor rule). Across 279 clusters with $N_{\rm RV} \ge 3$, the $(\sigma_\mu, \sigma_{\rm RV})$ plane cleanly separates cold bound clusters ($\sigma_{\rm RV} \lesssim 10\,\kms$) from the 17 hot halo fields above $35\,\kms$ (Fig.~\ref{fig:specval}b). All 676 isolated candidates trace a coherent age--radius--metallicity gradient (Fig.~\ref{fig:specval}c). In Appendix~\ref{app:mass_functions}, we further verify that combining Paper~I's matched open clusters with our 438 Tier~1 candidates (5639 systems) recovers the canonical disc cluster mass function \citep[$\mathrm{d}N/\mathrm{d}M \propto M^{-1.88 \pm 0.04}$ above $150\,M_\odot$;][]{LadaLada2003,Krumholz2019}, with our uncatalogued discoveries populating its lower-mass tail (evolved stellar PDMF $\Gamma = -2.46 \pm 0.29$ above $1\,M_\odot$).

%% file: tables/table1_census.tex
\begin{table*}[t]
\centering
\caption{Uniform astrophysical categorisation of all 1409 uncatalogued \gaia{} DR3 \astrolink{} structures from Paper~I after multi-survey spectroscopic, photometric, catalogue-deduplication, and MIST~v1.2 isochrone vetting.}
\label{tab:census}
\small
\resizebox{\textwidth}{!}{%
\begin{tabular}{lrrl}
\toprule
Discovery tier & $N_{\rm cl}$ & Fraction & Composition \& key evidence \\
\midrule
Tier 1: New Discovery Candidates & 438 & 31.1\% & Isolated; 44 6D-confirmed + 394 5D isochrone-locked; 0 matches across all 9 star-level catalogues \\
Tier 2: Promising Frontier / Disc & 238 & 16.9\% & Isolated; 170 halo/distant + 51 disc + 17 cold RV pairs/streams \\
Known-Parent Substructure & 235 & 16.7\% & Nested MW/Magellanic sub-clusters inside LMC/SMC, Sgr, or OB associations (248 total nested minus 13 extragalactic) \\
Known Matched Catalogues & 135 & 9.6\% & Availability-aware star matches: 130 Theia KCS20/KC19 + 1 CG20 (15 w/ $n_{\rm inter}=1$); plus 4 legacy centroid (SIMBAD/MWSC) \\
Extragalactic Contaminants & 68 & 4.8\% & 24 DESI~DR1 QSO/galaxy clumps (539 QSOs, $z=0.15$--$3.52$) + 44 \gaia{} DSC QSOs / resolved nearby galaxies (NGC~55, M83, M101) \\
Uninteresting Overdensities & 295 & 20.9\% & 17 hot-RV halo fields ($\sigma_{\rm RV}>35\,\kms$) + 52 M31/NGC~185/M83 disc crowding artefacts + 122 loose/dust + 104 weak CMD \\
\midrule
\textbf{Total uncatalogued sample} & \textbf{1409} & \textbf{100.0\%} & 127\,420 memberships (120\,819 unique \gaia{} DR3 stars); 610 w/ RV; 1339 MIST-fitted \\
\bottomrule
\end{tabular}%
}
\end{table*}

%% file: sections/04_stress_tests_and_orbits.tex
\begin{figure*}[t]
  \centering
  \includegraphics[width=0.94\textwidth]{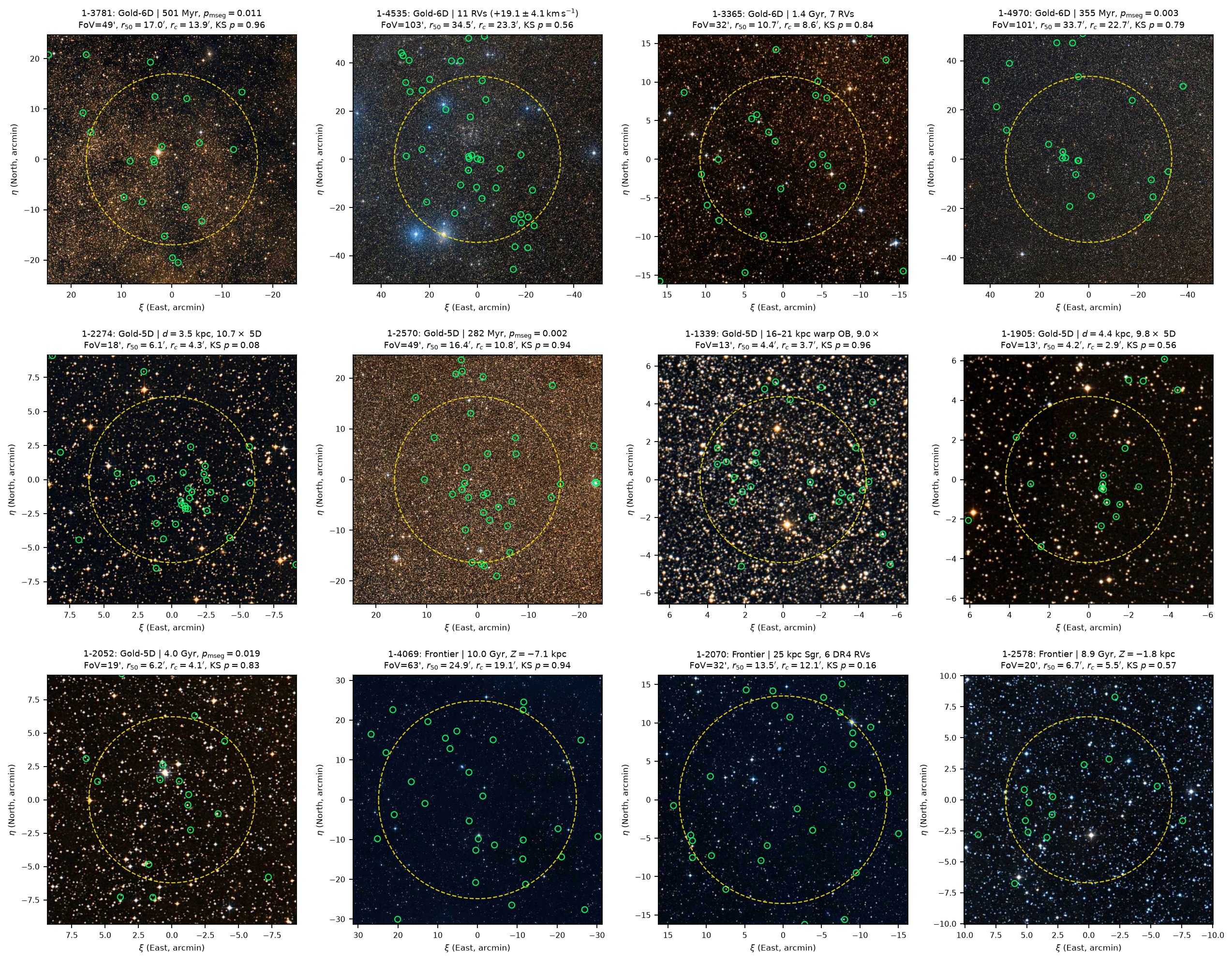}
  \caption{Optical DSS2-Color sky cutouts (via CDS HiPS2FITS) for twelve representative Gold and Frontier discoveries, overlaid with \gaia{} DR3 \astrolink{} members (green circles) and half-number radii $r_{50}$ (yellow dashed circles). The fields are free of diffraction spikes or uncatalogued galaxies, directly resolving compact stellar cores in clusters such as \texttt{1-2274}, \texttt{1-2052}, \texttt{1-1339}, \texttt{1-1905}, and \texttt{1-2578}, alongside wider high-latitude fields such as \texttt{1-4069} and the Sagittarius-outskirts overdensity \texttt{1-2070}.}
  \label{fig:cutouts}
\end{figure*}

\section{Validation diagnostics, Galactic orbits, and \gaia{} DR4 verification}
\label{sec:stresstests}

Although our 438 isolated Tier~1 candidates already pass nine-catalogue availability-aware deduplication and MIST isochrone fitting, low-latitude fields harbour interstellar extinction windows and extended spiral-arm overdensities that mimic bound clusters in 5D astrometry and photometry. We therefore evaluated all 438 Tier~1 candidates together with 10 high-reward Tier~2 Frontier and benchmark targets ($N = 448$ in total) uniformly using the diagnostics of Sec.~\ref{sec:data_stress}, integrated 6D \galax{} orbits where archival radial velocities exist, and then tested all resulting Gold and Frontier systems blindly against \gaia{} DR4.

\begin{figure*}[t]
  \centering
  \includegraphics[width=0.94\textwidth]{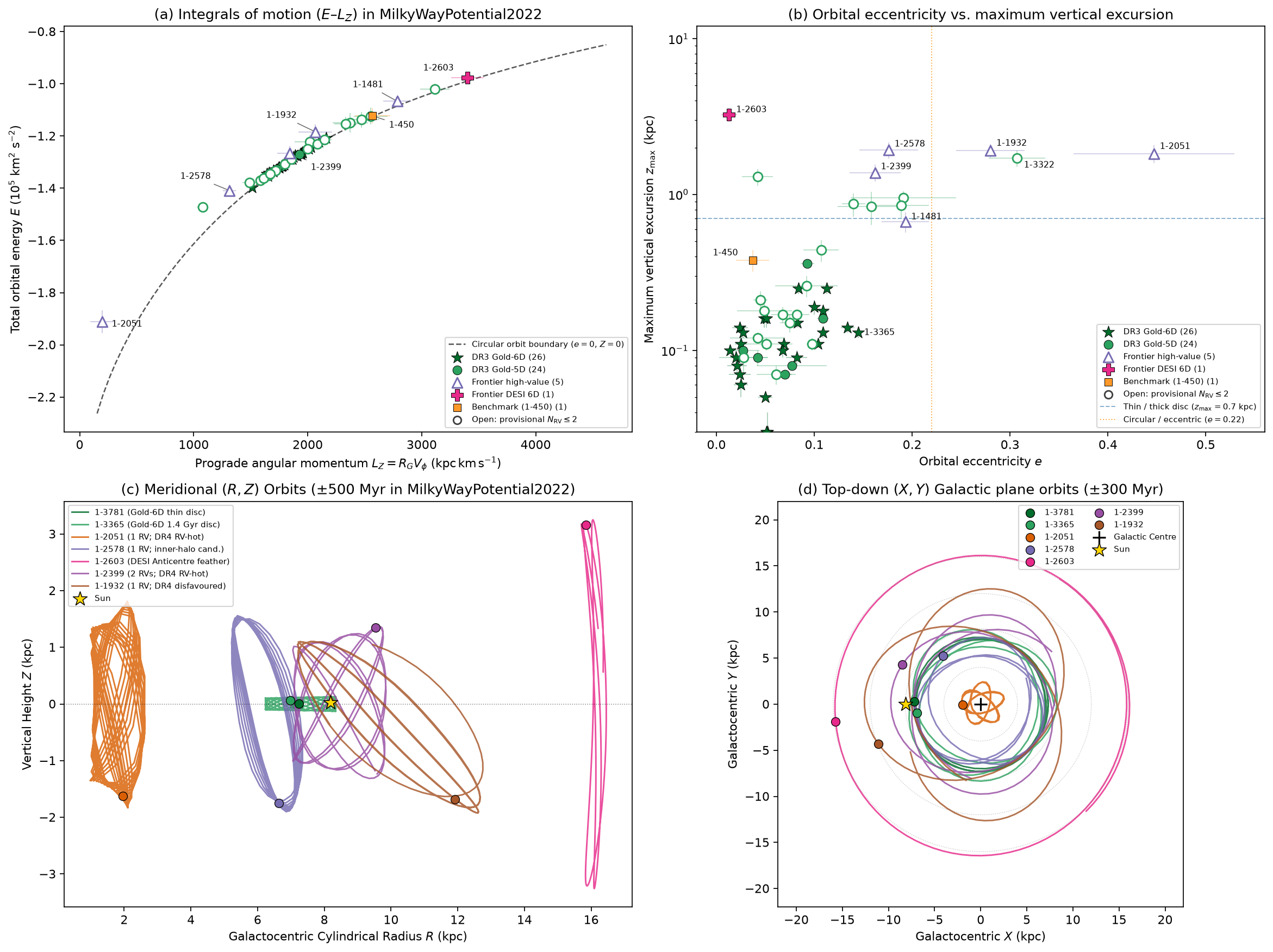}
  \caption{Six-dimensional Milky Way orbits integrated in \galax{} (\texttt{MilkyWayPotential2022}) with $200\times$ Monte Carlo uncertainties for all 57 DR3 Gold, Frontier, and benchmark systems with archival RVs (filled: $N_{\rm RV} \ge 3$, 34 clusters; open: provisional 1--2 RV orbits, 23 systems). (a)~Integrals of motion $(L_Z, E)$ versus the in-plane circular boundary ($e = 0$, $Z = 0$). (b)~Eccentricity $e$ versus $z_{\max}$, cleanly separating the 26 thin-disc Gold-6D clusters ($e \le 0.15$, $z_{\max} \le 0.25\,\mathrm{kpc}$) from provisional heated orbits above $z_{\max} = 0.70\,\mathrm{kpc}$. (c)~Meridional $(R, Z)$ trajectories over $\pm 500\,\mathrm{Myr}$. (d)~Galactic-plane $(X, Y)$ trajectories over $\pm 300\,\mathrm{Myr}$.}
  \label{fig:orbits}
\end{figure*}

\subsection{Separating compact bound clusters from dust windows and spiral-arm waves}
\label{sec:stress_dust}

Figure~\ref{fig:stresstests} illustrates how our uniform local tests isolate compact bound Track~A clusters across all 448 tested systems. To enter the Track~A DR3 Gold sample, a Tier~1 candidate must satisfy physical compactness ($r_{50} \le 12.5\,\mathrm{pc}$, tangential velocity dispersion $\le 4.0\,\kms$, $\Delta c \le 0.090\,\mathrm{mag}$ in 6D or $\le 0.060\,\mathrm{mag}$ in 5D), exact untruncated elliptical 5D member-only contrast $\Sigma_{\rm core,ell}/\Sigma_{\rm field,5D} \ge 3.0\times$ at $G \le G_{75}$ (conservatively guaranteeing $< 33\%$ core field contamination; signed \citealt{LiMa1983} $Z_{\rm LiMa}$ is tabulated in parallel), local-field CMD permutation $p_{\rm CMD} \le 0.02$, the joint dust-window cut (not simultaneously $\Delta A_G < -0.45\,\mathrm{mag}$ and contrast $< 3.0\times$), a consistent 2D Plummer fit, and clean blending flags. Exactly 84 strictly unmatched systems pass all Track~A criteria simultaneously (26 Gold-6D and 58 Gold-5D; contrast $3.0\times$--$50.5\times$, $Z_{\rm LiMa} = 1.5$--$7.4\sigma$, maximum $f_{\rm contam} = 32.9\%$, 69/84 beating all 300/300 random draws at $p_{\rm CMD} = 0.0033$; Fig.~\ref{fig:stresstests}a--b). Using an eigen-aligned elliptical footprint avoids penalising genuinely elongated clusters such as \texttt{1-4535} ($b/a = 0.30$) and \texttt{1-3300} ($b/a = 0.29$).

Of the remaining 364 tested systems, 13 form our Track~B outer-disc, halo, and bulge Frontier sample (Sec.~\ref{sec:frontier}), six are rejected as low-contrast differential-extinction dust windows ($\Delta A_G < -0.45\,\mathrm{mag}$ paired with contrast $< 3.0\times$: Tier~2 benchmark \texttt{1-705} [$\Delta A_G = -0.60\,\mathrm{mag}$, $0.31\times$] and five Tier~1 candidates \texttt{1-2809}, \texttt{1-1751}, \texttt{1-233}, \texttt{1-3466}, and \texttt{1-735}; Fig.~\ref{fig:stresstests}c), and 345 extended or lower-contrast systems are retained in our digital release (with 16 notable extended/elongated Track~B structures audited alongside 15 single-star overlaps in Sec.~\ref{sec:extended_boundary} and Appendix~\ref{app:sso_extended}). Once strict parallax matching is enforced, all 79 Gold candidates with sufficient GSP-Phot coverage lie cleanly at $\Delta A_G \ge -0.40\,\mathrm{mag}$ (median $+0.03\,\mathrm{mag}$), leaving the six rejected dust windows as the sole systems across all 448 below $-0.45\,\mathrm{mag}$. Conversely, the rich outer-disc overdensity \texttt{1-450} ($N = 400$, $d = 5.0\,\mathrm{kpc}$, $1.26\,\mathrm{Gyr}$, $e = 0.037$) exhibits a crisp CMD yet only $0.39\times$ member-only contrast ($1.57\times$ total on/off at $Z_{\rm LiMa} = +9.2\sigma$; Appendix~\ref{app:annulus}), exposing a coherent Perseus/outer-arm density wave rather than a compact bound cluster.

\subsection{Radial profiles, mass segregation, and optical imaging}
\label{sec:stress_struct}

All 97 high-priority Gold and Frontier systems pass our complementary blending checks (median astrometric excess noise $\le 0.45\,\mathrm{mas}$, image-parameter harmonic amplitude $\le 0.092$, median visibility periods $\ge 14$) and are statistically consistent with 2D truncated Plummer profiles (KS $p > 0.08$, yielding $r_{\rm core} = 1.4$--$11.2\,\mathrm{pc}$ across the 84 Gold candidates).

Across the 83 DR3 Gold candidates with $N_\star \ge 12$ (\texttt{1-1029} has $N_\star = 11$), fourteen (five Gold-6D, nine Gold-5D) exhibit one-sided 2D radial mass segregation at $p_{\rm mseg} < 0.05$ versus 4.15 expected by chance (one-sided binomial $p = 6.1 \times 10^{-5}$). All 14/14 belong to the 68 \gaia{} DR4-confirmed cold clusters (zero of the 15 tested DR4-dispersed/hot Gold-5D systems show $p_{\rm mseg} < 0.05$); even after excluding \texttt{1-1339}, whose apparent DR3 segregation vanishes ($p_{\rm mseg}: 0.023 \to 0.75$) once DR4 removes ten faint foreground interlopers (Sec.~\ref{sec:gold}), 13 of 68 DR4-confirmed clusters retain $p_{\rm mseg} < 0.05$ versus 3.4 expected (binomial $p = 2.9 \times 10^{-5}$). Under \citet{BenjaminiHochberg1995} multiple-testing control across 83 trials, the lowest adjusted false-discovery rate is 13\% (ten systems below 20\%), so individual $p_{\rm mseg} < 0.05$ flags (bolded in Tables~\ref{tab:gold6d_44} and~\ref{tab:gold5d_55}; led by \texttt{1-2570} [$p = 0.0018$], \texttt{1-4970} [$0.0031$], \texttt{1-2754} [$0.0069$], \texttt{1-1972} [$0.0084$], and \texttt{1-3781} [$0.0106$]) serve as candidate indicators supporting a highly significant population-level excess. Direct visual inspection of all 97 DSS2-Color cutouts (Fig.~\ref{fig:cutouts}; Sheet~1 of 30 clusters in Appendix~\ref{app:optical_atlas}, Fig.~\ref{fig:atlas_p1}, and the complete 97-cluster atlas on Zenodo) confirms discrete Milky Way star concentrations free of diffraction-spike or galaxy artefacts (apart from cautionary \texttt{1-4075} projected $5.3'$ from $\omega$~Centauri; Sec.~\ref{sec:gold}), resolving compact optical cores across clusters such as \texttt{1-2274}, \texttt{1-1905}, \texttt{1-2570}, \texttt{1-2052}, \texttt{1-1339}, and \texttt{1-2578}.

\begin{figure*}[t]
  \centering
  \includegraphics[width=0.94\textwidth]{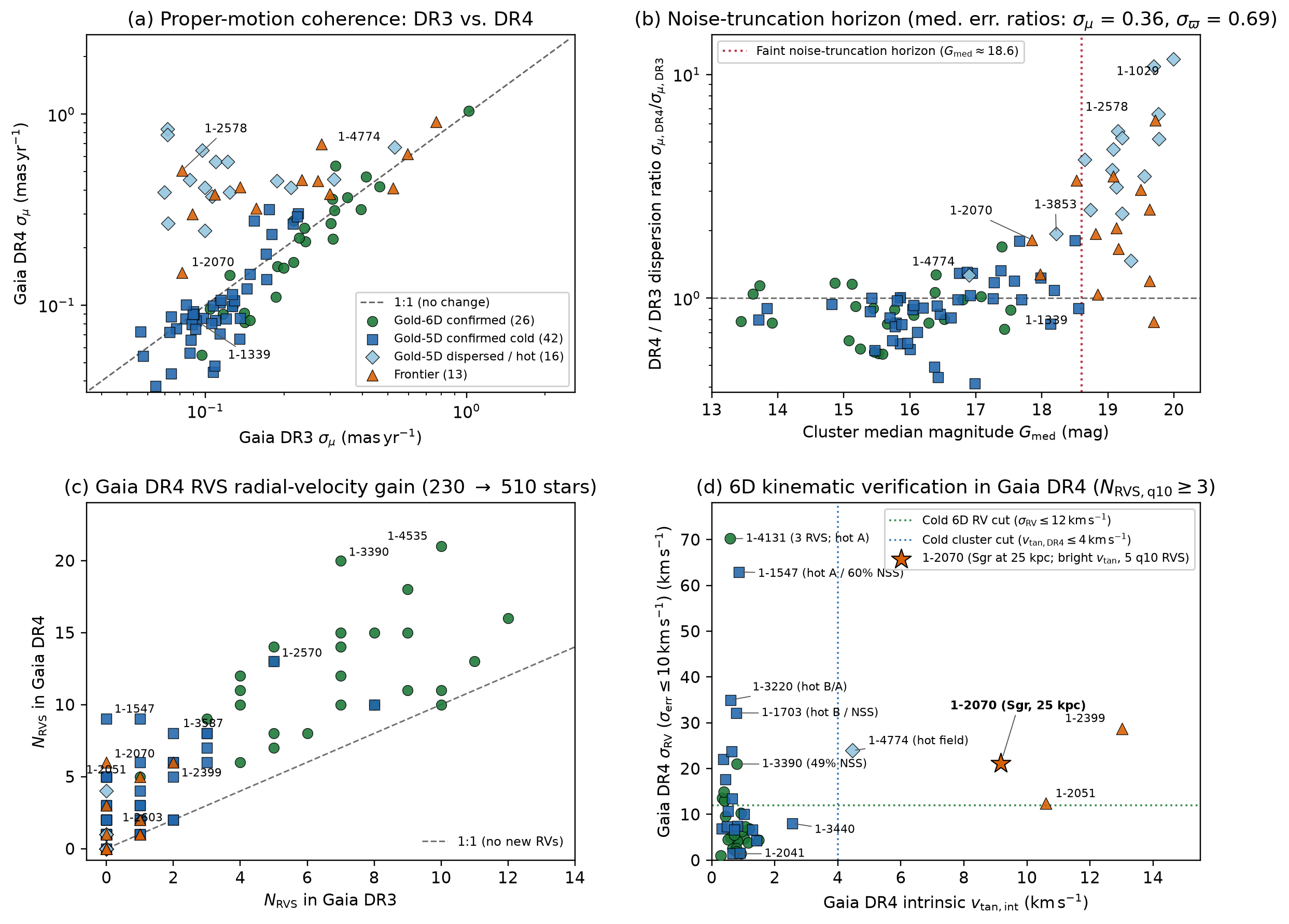}
  \caption{Targeted \gaia{} DR4 astrometric and 6D radial-velocity verification of all 84 DR3 Gold candidates (26 Gold-6D green circles, 42 DR4-confirmed cold Gold-5D dark-blue squares, 16 dispersed/RV-hot Gold-5D light-blue diamonds) and 13 Frontier discoveries (orange triangles). (a)~DR3 versus DR4 proper-motion dispersion $\sigma_\mu$. (b)~Dispersion ratio $\sigma_{\mu,\mathrm{DR4}}/\sigma_{\mu,\mathrm{DR3}}$ versus $G_{\rm med}$, exposing the sharp noise-truncation horizon at $G_{\rm med} \approx 18.6\,\mathrm{mag}$ separating 68/70 bright Gold clusters from all 14/14 faint dispersed candidates (median $4.4\times$). (c)~Expansion of \gaia{} RVS coverage from 230 to 510 stars ($2.22\times$). (d)~Unclipped intrinsic DR4 tangential velocity dispersion $v_{\rm tan,int}$ versus quality-filtered ($\sigma_{\rm RV,err} \le 10\,\kms$) DR4 RV dispersion for systems with $N_{\rm RVS,q10} \ge 3$ (plotting \texttt{1-2070} at its 5-\texttt{q10}-star $21.2\,\kms$ and $25\,\mathrm{kpc}$ bright-half $v_{\rm tan,int} = 9.2\,\kms$), confirming 11 newly 6D-unlocked Gold-5D clusters and \texttt{1-2070}, highlighting binary/hot-star-broadened cold-PM clusters (\texttt{5D}$^\ddagger$; Appendix~\ref{app:dr4_notes}), and exposing \texttt{1-4774}, \texttt{1-2399}, and \texttt{1-2051} as RV-hot fields.}
  \label{fig:dr4_confirm}
\end{figure*}

\subsection{Six-dimensional Galactic orbits}
\label{sec:stress_orbits}

Integrating $\pm 1\,\mathrm{Gyr}$ \galax{} orbits for all 57 validated DR3 systems with archival radial velocities (Fig.~\ref{fig:orbits}) places 42 systems, including all 26 Gold-6D clusters ($e \le 0.145$, $z_{\max} \le 0.25\,\mathrm{kpc}$) and 16 Gold-5D clusters, on cold near-circular thin-disc orbits ($z_{\max} \le 0.36\,\mathrm{kpc}$, $r_{\rm apo} \le 11.5\,\mathrm{kpc}$), plus four systems on outer thin-disc orbits ($r_{\rm apo} > 11.5\,\mathrm{kpc}$, $z_{\max} \le 0.67\,\mathrm{kpc}$: \texttt{1-772}, \texttt{1-450}, \texttt{1-2274}, and \texttt{1-1481}). Eleven systems cross the $z_{\max} = 0.70\,\mathrm{kpc}$ boundary: ten thick-disc/transition orbits ($z_{\max} = 0.84$--$1.93\,\mathrm{kpc}$: Frontier \texttt{1-2051}, \texttt{1-2578}, \texttt{1-2399}, \texttt{1-1932} and Gold-5D \texttt{1-2052}, \texttt{1-4075}, \texttt{1-3751}, \texttt{1-1905}, \texttt{1-3483}, \texttt{1-3322}) plus the circular yet vertically excited ($e = 0.013$, $z_{\max} = 3.26\,\mathrm{kpc}$) DESI-confirmed Anticentre structure \texttt{1-2603}. Because eight of these eleven heated DR3 orbits rest on a single archival RV ($N_{\rm RV} = 1$), they remain provisional until tested with multi-star \gaia{} DR4 velocities below (which expose four---\texttt{1-3322}, \texttt{1-2399}, \texttt{1-1932}, and \texttt{1-2051}---as dispersed or RV-hot fields and revise single-RV orbits such as \texttt{1-1412} from $e = 0.05$ to $0.15$).

\subsection{Blind \gaia{} DR4 verification and the faint-end clustering horizon}
\label{sec:disc_dr4}

\input{tables/table4_dr4_confirmation}
\input{tables/table2_gold_discoveries}

The newly released \gaia{} Data Release~4 \citep[DR4; 66-month baseline;][]{GaiaDR4_2026} enables an immediate blind test of all 84 DR3 Gold and 13 Frontier discoveries. Joining all 2474 exact 64-bit DR3 member identifiers directly against the official ESA \gaia{} DR4 \texttt{Dr3Neighbourhood}, \texttt{GaiaSource}, \texttt{ApRvs}, and \texttt{NssMultiplicity} tables recovers 2474/2474 stars (100.0\%; 2452 identical \texttt{source\_id}s, 22 re-indexed via \texttt{Dr3Neighbourhood}), cuts median proper-motion uncertainties by $2.76\times$ and parallax uncertainties by $1.46\times$, and more than doubles RVS coverage from 230 to 510 stars ($2.22\times$). For each cluster we evaluate the error-deconvolved DR4 tangential velocity dispersion $v_{\rm tan,int,DR4} = 4.74047\,d_{\rm iso}\sqrt{\max(0,\, \sigma_{\mu,\mathrm{DR4}}^2 - \sigma_{\mu,\mathrm{err,DR4}}^2)}$ from $1.4826\times\mathrm{MAD}$ proper-motion dispersions (requiring $v_{\rm tan,int,DR4} \le 4.0\,\kms$ for cold 5D confirmation) and require $N_{\rm RVS,q10} \ge 3$ DR4 RVS stars with $\sigma_{\rm RV,err} \le 10\,\kms$ and $\sigma_{\rm RV,q10} \le 12\,\kms$ for direct 6D confirmation. Where DR4 parallax distances are quoted (Sec.~\ref{sec:discoveries}), we subtract the per-star \texttt{tentative\_parallax\_bias} ($\approx -0.045$ to $-0.057\,\mathrm{mas}$) and propagate a conservative $0.010\,\mathrm{mas}$ zero-point systematic in quadrature.

Figure~\ref{fig:dr4_confirm} reveals a remarkably clean dichotomy across our 84 DR3 Gold candidates:
\begin{enumerate}
  \item \emph{Bright Gold confirmation} (68 of 70 = 97.1\% at $G_{\rm med} < 18.6$). All 26/26 Gold-6D clusters (100\%; median $\sigma_{\mu,\mathrm{DR4}}/\sigma_{\mu,\mathrm{DR3}} = 0.89$, $v_{\rm tan,int,DR4} = 0.28$--$1.49\,\kms$) and 42 of 44 bright Gold-5D clusters ($G_{\rm med} \le 18.56$; median ratio $0.90$, $v_{\rm tan,int,DR4} = 0.25$--$3.79\,\kms$) are confirmed as kinematically cold bound star clusters. Eleven of the 42 Gold-5D clusters immediately upgrade to full 6D confirmation via new DR4 RVS velocities, placing all eleven on circular disc orbits ($e = 0.032$--$0.149$, $z_{\max} = 0.07$--$0.73\,\mathrm{kpc}$; Table~\ref{tab:dr4_confirm}) and bringing our strictly unmatched 6D-confirmed new cluster total from 26 to 37. Twelve confirmed cold-PM clusters (five Gold-6D and seven young Gold-5D, flagged \texttt{5D}$^\ddagger$ in Tables~\ref{tab:gold}, \ref{tab:gold6d_44}, and~\ref{tab:gold5d_55}) exhibit broadened raw DR4 RVS dispersions despite razor-cold DR4 proper motions ($v_{\rm tan,int,DR4} = 0.33$--$0.86\,\kms$); star-by-star inspection of \texttt{NssMultiplicity} (median 22.6\% non-single fraction, up to 63.6\%) and $T_{\rm eff}$ confirms that hot O/B/A stars, binaries, or outer fringe interlopers drive the raw spread in every case (detailed in Appendix~\ref{app:dr4_notes}; cf.\ \citealt{GaiaDR4_Clusters2026}). Only two brighter Gold-5D candidates fail DR4 verification: \texttt{1-4774} ($G_{\rm med} = 16.90$, exposed by four DR4 RVS stars as an RV-hot field at $23.9\,\kms$) and borderline \texttt{1-3853} ($G_{\rm med} = 18.22$, $v_{\rm tan,int,DR4} = 4.95\,\kms$).
  \item \emph{A sharp faint-end noise-truncation horizon at $G_{\rm med} \approx 18.6$.} Conversely, all 14/14 DR3 Gold-5D candidates fainter than $G_{\rm med} = 18.6$ ($G_{\rm med} = 18.65$--$19.99$, $d = 3.8$--$7.4\,\mathrm{kpc}$) disperse in DR4 proper motion by $1.5\times$--$11.7\times$ (median $4.4\times$, $v_{\rm tan,int,DR4} = 4.06$--$27.39\,\kms$; Fig.~\ref{fig:dr4_confirm}b). Physically, $G_{\rm med} \approx 18.6$ marks where per-star DR3 proper-motion uncertainties ($\sim 0.25$--$0.70\,\masyr$) exceed distant cluster dispersions by $\sigma_{\mu,\mathrm{err}}/\sigma_{\mu,\mathrm{int}} \gtrsim 2$--$3$, causing blind 5D clustering to harvest field stars whose random errors scatter into a tight core (Eddington selection bias). Because DR4 cuts proper-motion errors by $2.76\times$, native DR4 clustering in Paper~III is expected to push this horizon $\sim 1.0$--$1.2\,\mathrm{mag}$ deeper ($G_{\rm med} \approx 19.6$--$19.8$)---directly corroborated by \citet{GaiaDR4_Clusters2026}'s native DR4 anti-centre search, where faint DR4-selected clusters sharpen by $\sim 3\times$ relative to DR3 while our Paper~I+II pipeline independently confirms 10/10 bright anti-centre Gold clusters (Appendix~\ref{app:dr4_notes}). All 16 rejected Gold-5D systems are explicitly flagged in Table~\ref{tab:gold5d_55}.
\end{enumerate}

The same DR4 pipeline also delivers decisive physical verdicts across our 13 Frontier systems (Sec.~\ref{sec:frontier}) and confirms 30 of 31 audited Track~B extended/elongated and single-star-overlap boundary systems as cold in tangential proper motion (Sec.~\ref{sec:extended_boundary} and Appendix~\ref{app:sso_extended}).

%% file: tables/table4_dr4_confirmation.tex
\begin{table*}[t]
\centering
\caption{Eleven DR3 Gold-5D star clusters newly upgraded to full 6D radial-velocity and orbital confirmation by \gaia{} DR4 RVS ($N_{\rm RVS,q10} \ge 3$ with $\sigma_{\rm RV,err} \le 10\,\kms$ and $\sigma_{\rm RV,q10} \le 12\,\kms$).}
\label{tab:dr4_confirm}
\scriptsize
\setlength{\tabcolsep}{4.0pt}
\begin{tabular}{lcccccccccl}
\toprule
Cluster & $G_{\rm med}$ & $d_{\rm iso}$ & $\sigma_{\mu,\mathrm{DR3}}$ & $\sigma_{\mu,\mathrm{DR4}}$ & $v_{\rm tan,int}^{\rm DR4}$ & $N_{\rm RVS}$ & $\mathrm{RV}_{\rm DR4}$ & $(r_{\rm peri}, r_{\rm apo})$ & $(e,\, z_{\max})$ & DR4 dynamical class \\
ID & (mag) & (kpc) & ($\masyr$) & ($\masyr$) & ($\kms$) & (DR3$\to$DR4) & ($\kms$) & (kpc) & (---, kpc) & \\
\midrule
\texttt{1-2041} & 16.04 & 1.91 & 0.089 & 0.079 & 0.67 & 2$\to$6 (3) & $+23.1\pm1.4$ & 6.3--7.6 & 0.10, 0.11 & DR4 6D thin-disc cluster \\
\texttt{1-2758} & 16.98 & 1.81 & 0.107 & 0.044 & 0.32 & 0$\to$5 (3) & $-19.1\pm6.9$ & 9.0--10.4 & 0.07, 0.29 & DR4 6D thin-disc cluster \\
\texttt{1-2454} & 16.20 & 1.73 & 0.114 & 0.103 & 0.81 & 2$\to$6 (4) & $-9.4\pm7.4$ & 6.4--7.6 & 0.08, 0.18 & DR4 6D thin-disc cluster \\
\texttt{1-4773} & 13.71 & 0.73 & 0.171 & 0.137 & 0.48 & 8$\to$10 (8) & $-2.7\pm7.3$ & 7.3--7.8 & 0.03, 0.09 & DR4 6D thin-disc cluster \\
\texttt{1-1412} & 15.97 & 2.25 & 0.136 & 0.086 & 0.90 & 1$\to$3 (3) & $+31.0\pm1.6$ & 5.7--7.6 & 0.15, 0.19 & DR4 6D thin-disc cluster \\
\texttt{1-3177} & 15.42 & 1.68 & 0.090 & 0.090 & 0.71 & 1$\to$6 (5) & $-24.5\pm6.6$ & 8.2--9.4 & 0.07, 0.17 & DR4 6D thin-disc cluster \\
\texttt{1-4513} & 17.98 & 1.18 & 0.217 & 0.267 & 1.41 & 2$\to$5 (5) & $+26.4\pm4.3$ & 8.6--9.7 & 0.06, 0.20 & DR4 6D thin-disc cluster \\
\texttt{1-5088} & 16.75 & 0.95 & 0.225 & 0.290 & 1.30 & 3$\to$6 (3) & $-16.1\pm6.7$ & 7.3--8.8 & 0.09, 0.36 & DR4 6D thin-disc cluster \\
\texttt{1-3587} & 16.72 & 1.51 & 0.148 & 0.146 & 1.02 & 2$\to$8 (7) & $-3.0\pm10.0$ & 8.0--9.9 & 0.10, 0.18 & DR4 6D thin-disc cluster \\
\texttt{1-4182} & 13.84 & 0.95 & 0.127 & 0.114 & 0.51 & 3$\to$8 (7) & $-7.1\pm10.7$ & 7.9--9.1 & 0.07, 0.07 & DR4 6D thin-disc cluster \\
\texttt{1-3440} & 16.87 & 2.33 & 0.179 & 0.235 & 2.56 & 0$\to$5 (3) & $+35.5\pm8.0$ & 10.3--11.5 & 0.06, 0.73 & DR4 6D disc/transition \\
\bottomrule
\end{tabular}
\tablefoot{$N_{\rm RVS}$ lists total \gaia{} DR3$\to$DR4 RVS members, with the quality-filtered ($\sigma_{\rm RV,err} \le 10\,\kms$) DR4 count in parentheses. Orbits are integrated for $\pm 1\,\mathrm{Gyr}$ in \galax{} (\texttt{MilkyWayPotential2022}) using \gaia{} DR4 proper motions and radial velocities. DR4 verdicts for all Frontier systems appear in Table~\ref{tab:frontier} and for all 84 Gold systems in Tables~\ref{tab:gold6d_44} and~\ref{tab:gold5d_55}.}
\end{table*}

%% file: tables/table2_gold_discoveries.tex
\begin{table*}[t]
\centering
\caption{Representative sample of 10 \gaia{} DR4-confirmed Gold star clusters (top 6 of 26 Gold-6D and 4 flagship DR4-confirmed Gold-5D discoveries) passing all six Track~A validation tests ($\Sigma_{\rm ell}/\Sigma_{\rm 5D} \ge 3.0\times$ at $G \le G_{75}$). DR4 status: \texttt{6D} (cold 5D + $\ge 3$ DR4 RVS stars with $\sigma_{\rm RV,q10} \le 12\,\kms$), \texttt{5D} (confirmed cold $v_{\rm tan,4} \le 4\,\kms$), and \texttt{5D}$^\ddagger$ (cold DR4 PM with hot-star/binary-broadened DR4 RVS; Appendix~\ref{app:dr4_notes}). The complete 84-cluster catalogue (68 DR4-confirmed) is given in Appendix~\ref{app:gold99} (Tables~\ref{tab:gold6d_44} and~\ref{tab:gold5d_55}) and on Zenodo.}
\label{tab:gold}
\scriptsize
\setlength{\tabcolsep}{2.4pt}
\resizebox{\textwidth}{!}{%
\begin{tabular}{llrrrrrrrrrrrcrrrrc}
\toprule
Cluster ID & Class & $S$ & $N_\star$ & $G_{\rm med}$ & $(l, b)$ & $r_{50}$ & $d_{\rm iso}$ & Age & $\Delta c$ & $\Sigma_{\rm ell}/\Sigma_{\rm 5D}$ & $Z_{\rm LiMa}$ & $p_{\rm CMD}$ & $\Delta A_G$ & $N_{\rm RV}$ & $\mathrm{RV}\pm\sigma_{\rm RV}$ & $e$ & $z_{\max}$ & DR4 \\
 & & ($\sigma$) & & (mag) & (deg) & (pc) & (kpc) & (Gyr) & (mag) & ($\times$) & ($\sigma$) & & (mag) & & ($\mathrm{km\,s^{-1}}$) & & (kpc) & \\
\midrule
1-3781 & Gold-6D & 5.77 & 27 & 15.18 & (17.5, -0.7) & 4.9 & 0.99 & 0.50 & 0.055 & 49.5 & 5.3 & 0.0033 & +0.17 & 6 & $-14.6\pm9.1$ & 0.02 & 0.07 & 6D \\
1-4535 & Gold-6D & 5.49 & 52 & 16.28 & (339.9, -8.0) & 8.8 & 0.88 & 0.22 & 0.049 & 10.0 & 6.0 & 0.0033 & +0.07 & 11 & $+19.1\pm4.1$ & 0.10 & 0.19 & 6D \\
1-3365 & Gold-6D & 5.37 & 29 & 16.05 & (323.1, +1.6) & 4.9 & 1.58 & 1.41 & 0.069 & 6.9 & 4.4 & 0.0033 & +0.11 & 7 & $-59.4\pm4.0$ & 0.14 & 0.13 & 6D \\
1-4970 & Gold-6D & 4.82 & 28 & 16.38 & (24.9, -6.7) & 6.2 & 0.63 & 0.35 & 0.038 & 6.0 & 4.0 & 0.0033 & +0.17 & 7 & $-14.6\pm4.3$ & 0.01 & 0.10 & 6D \\
1-3643 & Gold-6D & 4.80 & 19 & 15.52 & (96.2, +3.9) & 4.0 & 1.14 & 0.45 & 0.047 & 8.3 & 3.8 & 0.0033 & +0.06 & 4 & $-18.9\pm5.4$ & 0.02 & 0.14 & 6D \\
1-5265 & Gold-6D & 4.42 & 22 & 16.52 & (62.0, -3.2) & 2.6 & 0.62 & 1.00 & 0.037 & 25.1 & 4.7 & 0.0033 & -0.12 & 4 & $-17.5\pm2.9$ & 0.02 & 0.09 & 6D \\
1-2570 & Gold-5D & 5.48 & 45 & 15.40 & (16.3, -4.5) & 7.8 & 1.64 & 0.28 & 0.034 & 7.0 & 5.2 & 0.0033 & +0.66 & 5 & $-1.7\pm16.0$ & 0.11 & 0.16 & 5D$^{\ddagger}$ \\
1-1339$^a$ & Gold-5D & 5.29 & 34 & 18.56 & (67.6, +5.8) & 12.2 & 9.55$^a$ & 0.20$^a$ & 0.055 & 9.0 & 5.5 & 0.0033 & -0.01 & 0 & $\cdots$ & $\cdots$ & $\cdots$ & 5D \\
1-2285 & Gold-5D & 5.20 & 21 & 16.91 & (178.2, +4.1) & 2.4 & 2.63 & 0.56 & 0.022 & 50.5 & 7.4 & 0.0033 & +0.24 & 0 & $\cdots$ & $\cdots$ & $\cdots$ & 5D \\
1-2274 & Gold-5D & 5.08 & 48 & 17.69 & (231.3, +5.8) & 6.2 & 3.47 & 0.56 & 0.034 & 10.7 & 7.0 & 0.0033 & +0.00 & 1 & $+85.5$ & 0.11 & 0.44 & 5D \\
\bottomrule
\end{tabular}%
}
\tablefoot{$^a$Uniform DR3 pipeline values shown for \texttt{1-1339}; DR4-cleaned refit of its 24 coherent hot O/B/A members places it on the northern Galactic warp at $d = 15.5$--$19.5\,\mathrm{kpc}$ ($d_\varpi = 21.2 \pm 2.0\,(\mathrm{stat})^{+5.7}_{-3.7}\,(\mathrm{sys})\,\mathrm{kpc}$), age $63$--$89\,\mathrm{Myr}$, and $\Delta c = 0.023\,\mathrm{mag}$ (Sec.~\ref{sec:gold}).}
\end{table*}

%% file: sections/05_gold_and_frontier_discoveries.tex
\begin{figure}[t!]
  \centering
  \includegraphics[width=0.94\columnwidth,height=0.82\textheight,keepaspectratio]{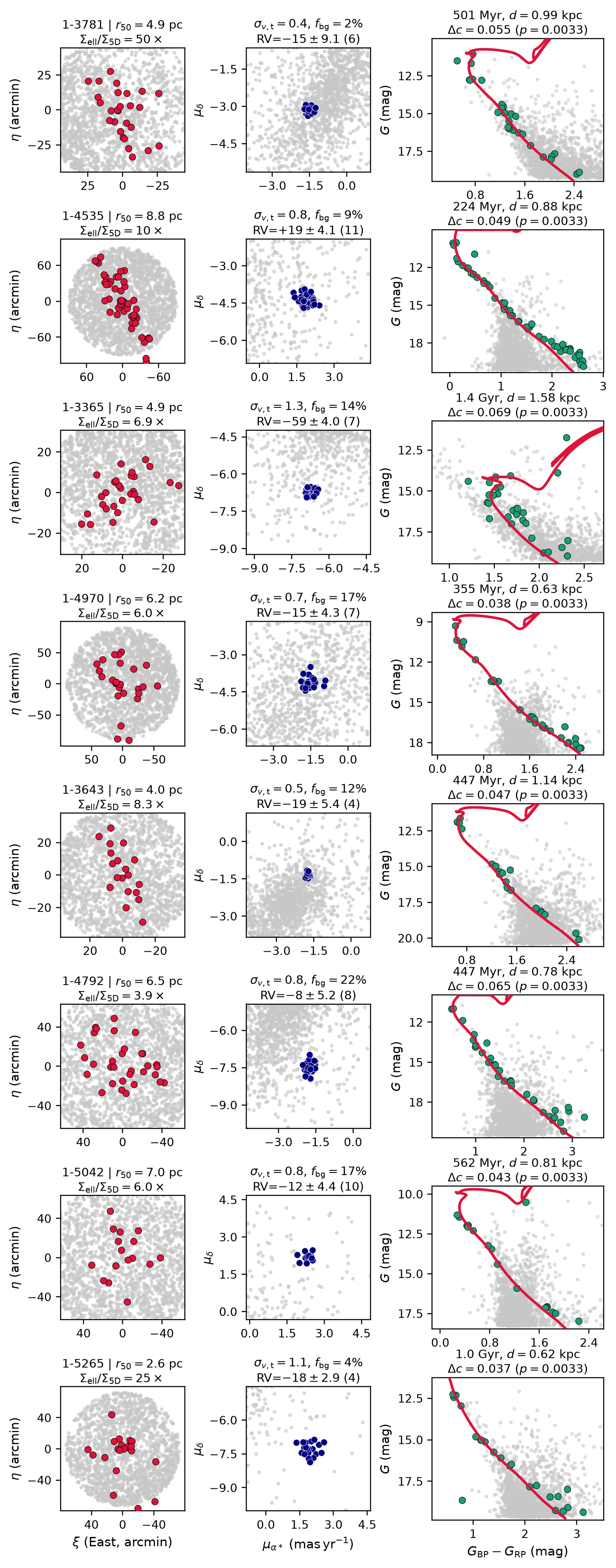}
  \caption{Representative Gold-6D discoveries comparing \astrolink{} members (coloured points) against spatially uniform \gaia{} DR3 local control fields (grey) in on-sky position (left), proper-motion vector-point diagram (middle), and CMD with best-fit MIST~v1.2 isochrones (right).}
  \label{fig:gold_dossiers}
\end{figure}

\section{Verified new star clusters and frontier discoveries}
\label{sec:discoveries}

With the blind \gaia{} DR4 verification established in Sec.~\ref{sec:disc_dr4}, we now present our final DR3+DR4-characterised discoveries across Track~A (68 \gaia{} DR4-confirmed compact bound Gold star clusters out of 84 DR3 candidates) and Track~B (13 outer-disc, halo, and bulge Frontier systems alongside 30 DR4-confirmed extended associations, tidal filaments, and single-star-overlap boundary clusters).

\subsection{The Gold sample: 68 \gaia{} DR4-confirmed star clusters}
\label{sec:gold}

Table~\ref{tab:gold} summarises ten flagship DR4-confirmed Gold discoveries spanning both the 6D and 5D subsets, Fig.~\ref{fig:gold_dossiers} displays sky, proper-motion, and CMD diagnostics for eight standout Gold-6D clusters, and Appendix~\ref{app:gold99} (Tables~\ref{tab:gold6d_44} and~\ref{tab:gold5d_55}) provides the complete 84-cluster catalogue with individual DR4 status flags.

All 26 DR3 Gold-6D clusters are confirmed cold in \gaia{} DR4 ($v_{\rm tan,int,DR4} = 0.28$--$1.49\,\kms$). Each combines 4--12 coherent archival radial velocities ($\sigma_{\rm RV} = 0.2$--$9.9\,\kms$), compact physical radii ($r_{50} = 2.6$--$8.8\,\mathrm{pc}$), sharp isochrone fits ($\Delta c = 0.015$--$0.087\,\mathrm{mag}$), and $3.1\times$--$49.5\times$ exact untruncated local 5D contrast ($Z_{\rm LiMa} = 2.0$--$6.3\sigma$; replacing subsampled rings directly rescues five cold 6D clusters: \texttt{1-3390}, \texttt{1-3475}, \texttt{1-2306}, \texttt{1-4712}, and \texttt{1-5079}). Spanning $79\,\mathrm{Myr}$ to $1.41\,\mathrm{Gyr}$ on cold thin-disc orbits ($e \le 0.145$, $z_{\max} \le 0.25\,\mathrm{kpc}$), standout examples include the elongated 52-star cluster \texttt{1-4535} ($224\,\mathrm{Myr}$, $b/a = 0.30$, 11 DR3 / 21 DR4 RVs, $10.0\times$ contrast), mass-segregated \texttt{1-4970} ($355\,\mathrm{Myr}$, $p_{\rm mseg} = 0.0031$) and \texttt{1-3781} ($501\,\mathrm{Myr}$, $49.5\times$, $p_{\rm mseg} = 0.0106$), and gigayear-old disc systems \texttt{1-5265} ($1.0\,\mathrm{Gyr}$, $r_{50} = 2.6\,\mathrm{pc}$), \texttt{1-3365} ($1.41\,\mathrm{Gyr}$, $-59.4 \pm 4.0\,\kms$), and \texttt{1-4309} ($1.41\,\mathrm{Gyr}$).

Among the 42 DR4-confirmed Gold-5D clusters ($v_{\rm tan,int,DR4} = 0.25$--$3.79\,\kms$, including the 11 newly 6D-unlocked circular disc clusters in Table~\ref{tab:dr4_confirm} and nearby mass-segregated \texttt{1-2570} [$p_{\rm mseg} = 0.0018$] or elongated \texttt{1-3300} [$b/a = 0.29$, $11.4\times$]), two distant populations stand out:
\begin{itemize}
  \item \emph{A young OB cluster on the northern Galactic warp (\texttt{1-1339}).} At $(l, b) = (67.6^\circ, +5.8^\circ)$ and $G_{\rm med} = 18.56$, \texttt{1-1339} is our most distant confirmed Gold discovery ($9.0\times$ contrast; uniform DR3 pipeline $d_{\rm iso} = 9.55\,\mathrm{kpc}$). In \gaia{} DR4, its proper-motion dispersion tightens to $0.90\times$ while cleanly separating 24 coherent hot O/B/A members ($G = 13.15$--$19.45$, $T_{\rm eff} = 7600$--$32\,000\,\mathrm{K}$, $|\Delta\boldsymbol{\mu}| < 0.15\,\masyr$, bright-13 $\sigma_{\mu,\mathrm{int}} = 0.036\,\masyr$) from 10 faint DR3 noise-truncated foreground disc stars ($G = 19.69$--$20.51$, dispersing to $\mu_\delta = -2.46$ to $-3.63\,\masyr$). Removing those 10 outer interlopers eliminates the apparent DR3 radial segregation ($p_{\rm mseg}: 0.023 \to 0.75$) and the FGK-extrapolated $\feh = -1.25$ pipeline fit: refitting MIST to the 24 coherent members at outer-disc metallicities ($\feh = -0.50$ to $0.00$) halves the CMD residual from $0.055$ to $0.023$--$0.025\,\mathrm{mag}$ at $d = 15.5$--$19.5\,\mathrm{kpc}$, age $63$--$89\,\mathrm{Myr}$, and $A_V = 0.85$ (matching DR4 GSP-Phot $A_G = 0.72$). Two independent DR4 observables lock in this extreme distance: its ZP-corrected inverse-variance-weighted DR4 parallax across the 24 coherent members is $+0.0471 \pm 0.0045\,(\mathrm{stat}) \pm 0.010\,(\mathrm{sys})\,\mathrm{mas}$ ($d_\varpi = 21.2 \pm 2.0\,(\mathrm{stat})^{+5.7}_{-3.7}\,(\mathrm{sys})\,\mathrm{kpc}$, ruling out $9.55\,\mathrm{kpc}$ at $> 5\sigma$ including ZP systematics), and its DR4 proper motion $(-1.685, -2.198)\,\masyr$ matches northern-warp circular rotation ($V_c = 225\,\kms$) at $d \approx 19$--$22\,\mathrm{kpc}$ ($R_G \approx 15$--$20\,\mathrm{kpc}$, $Z_G \approx +1.6$--$+2.2\,\mathrm{kpc}$, $\phi_{\rm GC} \approx +82^\circ$--$+90^\circ$) to within $0.4\,\masyr$ (bright-core $v_{\rm tan,br} \approx 2.9$--$3.6\,\kms$, $r_{50} \approx 22$--$27\,\mathrm{pc}$).
  \item \emph{Old, vertically elevated outer-disc clusters.} Beyond the solar circle ($R_G = 9.1$--$10.7\,\mathrm{kpc}$), DR4 confirms four genuinely old ($4.0$--$7.9\,\mathrm{Gyr}$) compact clusters sitting at $|Z_G| \approx 0.54$--$0.61\,\mathrm{kpc}$: \texttt{1-3440} (newly DR4 6D-confirmed at $4.0\,\mathrm{Gyr}$, $z_{\max} = 0.73\,\mathrm{kpc}$), \texttt{1-2052} ($4.0\,\mathrm{Gyr}$, $R_G = 10.7\,\mathrm{kpc}$, $z_{\max} = 0.95\,\mathrm{kpc}$, $p_{\rm mseg} = 0.019$), \texttt{1-3751} ($5.6\,\mathrm{Gyr}$), and \texttt{1-3483} ($7.9\,\mathrm{Gyr}$), alongside younger outer-disc systems \texttt{1-1905} ($d = 4.38\,\mathrm{kpc}$, $9.8\times$) and \texttt{1-2274} ($3.47\,\mathrm{kpc}$, $10.7\times$).
\end{itemize}
Finally, we flag one Gold-5D system, \texttt{1-4075} ($N_\star = 12$, $d = 2.50\,\mathrm{kpc}$, $Z_{\rm LiMa} = 1.8\sigma$), projected $5.3'$ from the crowded core of $\omega$~Centauri (NGC~5139); although its foreground proper motion and two DR4 RVS stars ($+6.9$, $+9.6\,\kms$) are unrelated to $\omega$~Centauri, its ring-like geometry around the saturated globular-cluster core and $1.33\times$ DR4 PM broadening ($v_{\rm tan,4} = 3.52\,\kms$) caution that it may be enhanced by inverse-completeness weighting and requires spectroscopic follow-up.

\subsection{Outer-disc, halo, and bulge Frontier discoveries}
\label{sec:frontier}

\begin{figure}[t!]
  \centering
  \includegraphics[width=\columnwidth]{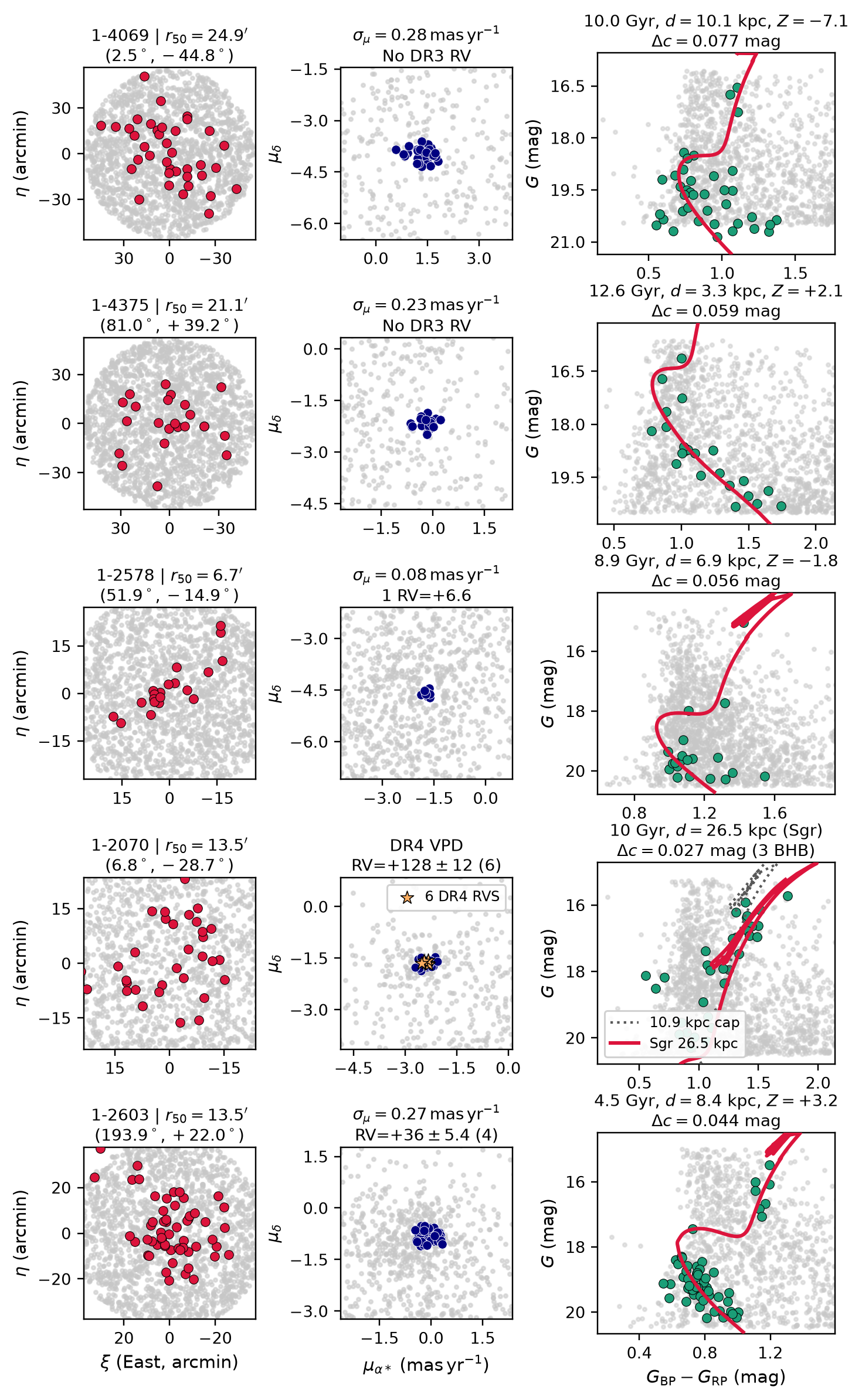}
  \caption{Sky, proper-motion, and CMD diagnostics for five high-latitude and outer-disc Frontier systems (\texttt{1-4069}, \texttt{1-4375}, \texttt{1-2578}, DR4 6D-confirmed Sagittarius-outskirts overdensity \texttt{1-2070} with six DR4 RVS giants [gold stars] and extended $26.5\,\mathrm{kpc}$ isochrone [crimson] vs.\ grid-capped $10.9\,\mathrm{kpc}$ pipeline track [dotted], and DESI-confirmed $4.5\,\mathrm{Gyr}$ Anticentre tidal feather \texttt{1-2603}) compared with local DR3 control fields (grey).}
  \label{fig:frontier_dossiers}
\end{figure}

Table~\ref{tab:frontier} (Appendix~\ref{app:gold99}) and Fig.~\ref{fig:frontier_dossiers} present all 13 Track~B Frontier candidates (plus benchmarks \texttt{1-450} and \texttt{1-705}) with their combined DR3 and \gaia{} DR4 verdicts:
\begin{itemize}
  \item \emph{6D \gaia{} DR4 confirmation of a Sagittarius-outskirts overdensity (\texttt{1-2070}).} Located at $(l, b) = (6.8^\circ, -28.7^\circ)$ ($14.7^\circ$ from M54, $G_{\rm med} = 17.85$, SHBoost $\mh = -0.91$) with no DR3 RVs, \texttt{1-2070} unlocks six new \gaia{} DR4 RVS red giants ($G = 15.7$--$16.8$) at $\mathrm{RV} = +128.3 \pm 11.6\,\kms$ (five \texttt{q10} giants: $+126.8 \pm 21.2\,\kms$; two highest-S/N giants: $+126.8 \pm 3.6$ and $+131.1 \pm 6.5\,\kms$), tight bright-half proper motion ($\sigma_{\mu,\mathrm{bright,int}} = 0.077\,\masyr$ around $\boldsymbol{\mu} = (-2.37, -1.65)\,\masyr$, 29/32 stars within $0.3\,\masyr$), and a ZP-corrected weighted DR4 parallax of $+0.0203 \pm 0.0098\,(\mathrm{stat}) \pm 0.010\,(\mathrm{sys})\,\mathrm{mas}$, ruling out the automated grid-capped DR3 pipeline distance ($10.87\,\mathrm{kpc}$) at $> 5\sigma$. Extending the MIST distance modulus to $25$--$27\,\mathrm{kpc}$ (corroborated by three blue horizontal branch members at $G = 18.09$--$18.53$, $G_{\rm BP}-G_{\rm RP} = 0.59$--$0.69$) slashes $\Delta c$ nearly threefold from $0.076$ to $0.027\,\mathrm{mag}$ ($\feh = -1.0$, $10\,\mathrm{Gyr}$; Fig.~\ref{fig:frontier_dossiers}, fourth row). Evaluated consistently at $d = 25.0\,\mathrm{kpc}$, \texttt{1-2070} spans $r_{50} = 13.5' = 98\,\mathrm{pc}$ with bright-half $v_{\rm tan,br,int} = 9.2\,\kms$ ($16.5\,\kms$ all-star) on a canonical polar Sagittarius orbit ($r_{\rm peri} = 16.2\,\mathrm{kpc}$, $r_{\rm apo} = 45.4\,\mathrm{kpc}$, $e = 0.47$, $z_{\max} = 42.6\,\mathrm{kpc}$), confirming it in 6D as a coherent $\sim 100\,\mathrm{pc}$ overdensity in the disrupting Sagittarius envelope.
  \item \emph{A DESI+DR4 perturbed outer-disc tidal feather (\texttt{1-2603}).} At $(l, b) = (193.9^\circ, +22.0^\circ)$, four DESI~DR1 F/G turnoff stars ($G = 18.3$--$19.7$) yield $\mathrm{RV} = +35.7 \pm 5.4\,\kms$ and $d = 9.17\,\mathrm{kpc}$, matching our MIST fit ($4.5\,\mathrm{Gyr}$ at $\feh_{\rm iso} = -0.25$, $d = 8.4\,\mathrm{kpc}$, $\Delta c = 0.044\,\mathrm{mag}$; Fig.~\ref{fig:frontier_dossiers}, bottom row). \gaia{} DR4 adds two outer-disc RVS giants ($+54.6 \pm 3.5$ and $+39.8 \pm 9.6\,\kms$) and settles $\sigma_{\mu,\mathrm{DR4}} = 0.45\,\masyr$ ($17\,\kms$ at $8.4\,\mathrm{kpc}$). Its \galax{} orbit is strikingly circular ($e = 0.013$, $R \approx 16.0$--$16.5\,\mathrm{kpc}$, $L_Z = +3402\,\mathrm{kpc\,\kms}$) yet reaches $z_{\max} = 3.26\,\mathrm{kpc}$---the textbook signature of an outer-disc tidal feather kicked out of the midplane by Sagittarius pericentric passages \citep{Laporte2020,RuizLara2020}. Its turnoff age places an upper bound on that vertical heating episode ($\lesssim 4.5\,\mathrm{Gyr}$, or $\sim 6$--$7.5\,\mathrm{Gyr}$ if spectroscopy confirms the lower SHBoost $\mh = -0.56$), bridging the Monoceros Ring and Anticentre Stream.
  \item \emph{Inner-halo candidate \texttt{1-2578} and remaining high-latitude Frontier fields.} At $d = 6.9\,\mathrm{kpc}$ ($Z_G = -1.8\,\mathrm{kpc}$, $5.9\times$ contrast, $8.9\,\mathrm{Gyr}$ turnoff + 3 RGB stars; Fig.~\ref{fig:frontier_dossiers}, third row), \texttt{1-2578}'s three brightest central stars ($r < 3.3'$) remain tightly locked in DR4 ($\sigma_{\mu,\mathrm{bright}} = 0.17\,\masyr$; central giant $\mathrm{RV} = +9.2 \pm 3.8\,\kms$, $z_{\max} = 1.93\,\mathrm{kpc}$), whereas its faint ($G > 19.3$) outer stars expand $6.2\times$ ($\sigma_{\mu,\mathrm{DR4}} = 0.51\,\masyr$), showing that the apparent faint DR3 diagonal tails were noise-truncated and motivating spectroscopy of the compact core. Across the remaining ten Frontier systems, DR4 RVS cleanly exposes \texttt{1-2399} (six RVS stars, $\sigma_{\rm RV} = 28.8\,\kms$), \texttt{1-2051} (five RVS stars spanning $-26$ to $+55\,\kms$, $3.5\times$ PM expansion), and \texttt{1-1932} (two RVS stars separated by $41\,\kms$) as hot thick-disc/bulge fields, while the seven faint high-latitude candidates ($G_{\rm med} = 18.0$--$19.7$: \texttt{1-4069}, \texttt{1-4375}, \texttt{1-3722}, \texttt{1-3662}, \texttt{1-2344}, \texttt{1-1481}, and \texttt{1-2308}, the last tightening $0.79\times$ yet remaining broad at $17.4\,\kms$) require deep 4MOST \citep{deJong2019}, WEAVE \citep{Jin2024}, and DESI-II spectroscopy alongside native DR4 re-clustering.
\end{itemize}

\subsection{DR4-confirmed extended associations, filaments, and boundary systems}
\label{sec:extended_boundary}

\begin{figure}[t!]
  \centering
  \includegraphics[width=0.96\columnwidth]{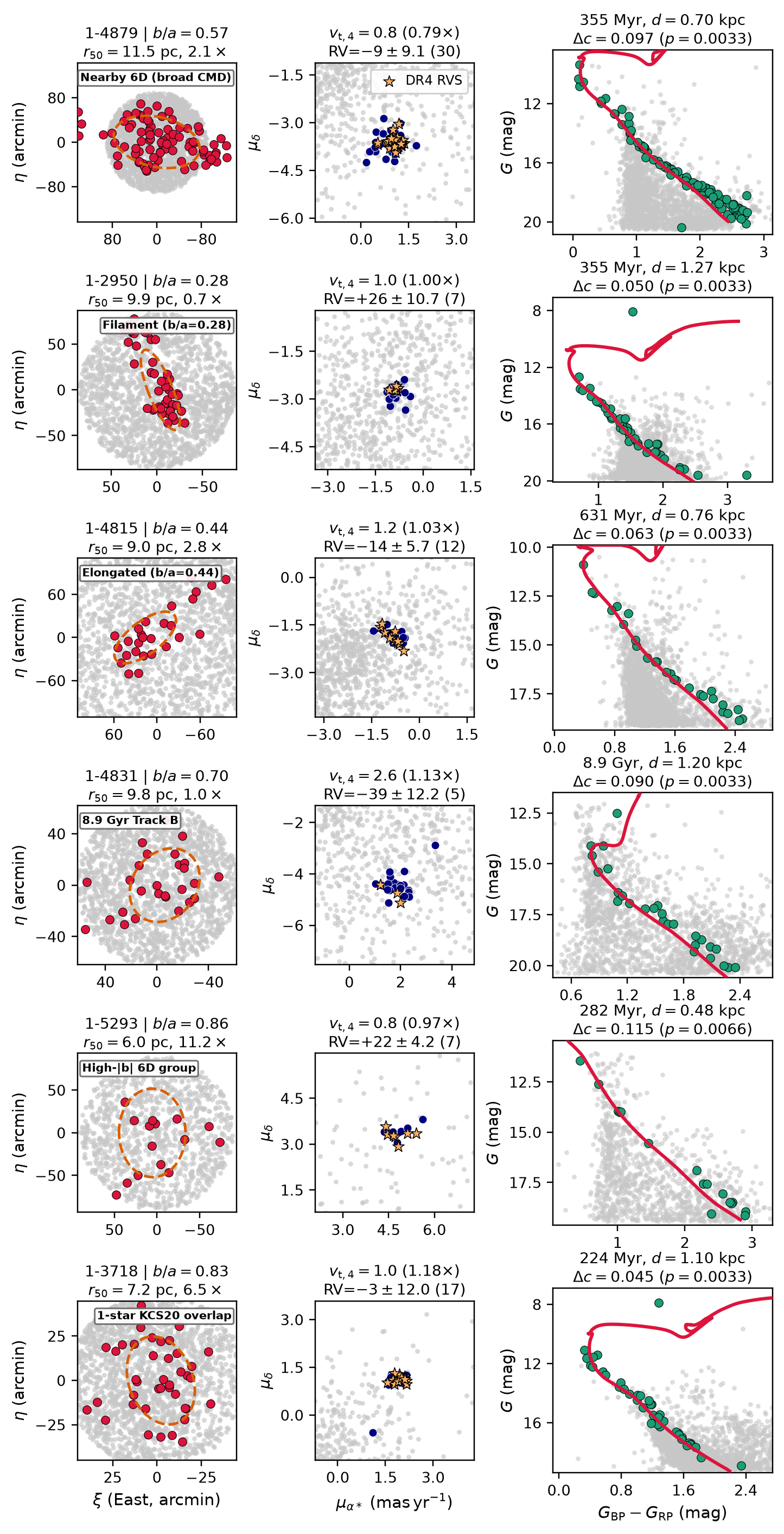}
  \caption{Sky (left, with 50\% eigen-ellipse in orange), \gaia{} DR4 proper motion (middle; quality-filtered DR4 RVS stars as gold stars), and DR3 CMD with MIST~v1.2 isochrone (right) for six flagship DR4-confirmed Track~B extended/elongated structures and single-star-overlap boundary clusters outside Track~A Gold: \texttt{1-4879}, \texttt{1-2950}, \texttt{1-4815}, \texttt{1-4831}, \texttt{1-5293}, and \texttt{1-3718}. Full tables of all 15 single-star overlap and 16 extended Track~B systems appear in Appendix~\ref{app:sso_extended}.}
  \label{fig:extended_showcase}
\end{figure}

To verify what lies just outside our strict compact zero-overlap Track~A cuts, we audited two boundary populations directly in \gaia{} DR4 (complete tables in Appendix~\ref{app:sso_extended}): all 16 notable extended or elongated Track~B systems ($N_{\rm RV,DR3} \ge 3$ cold RVs or $b/a < 0.45$ with $\ge 3\times$ contrast) and all 15 isolated systems excluded under Paper~I's $\mathrm{rel} \neq 8$ rule via only a single shared star ($n_{\rm inter} = 1$, 14 with sprawling Theia~KCS20 strings and one with CG20). Remarkably, \gaia{} DR4 confirms 15/16 extended Track~B systems and 15/15 single-star overlaps (30/31 overall) as cold in tangential proper motion ($v_{\rm tan,int,DR4} \le 2.64\,\kms$), with 21/31 also satisfying $\sigma_{\rm RV,q10} \le 12\,\kms$ across $N_{\rm RVS,q10} \ge 3$ DR4 RVS stars.

Figure~\ref{fig:extended_showcase} showcases six standout examples with circular disc DR4 \galax{} orbits: rich nearby associations broadened slightly above our fixed $\Delta c$ or contrast threshold such as \texttt{1-4879} ($N_\star = 93$, $355\,\mathrm{Myr}$, 30 DR4 RVS stars at $-9.5 \pm 9.1\,\kms$, $v_{\rm tan,4} = 0.80\,\kms$, $e = 0.024$) and high-latitude \texttt{1-5293} ($b = -47.9^\circ$, $282\,\mathrm{Myr}$, 7 DR4 RVS stars at $+22.3 \pm 4.2\,\kms$); strongly elongated cold tidal filaments and diffuse groups such as \texttt{1-2950} ($b/a = 0.28$, $r_{50} = 9.9\,\mathrm{pc}$, $v_{\rm tan,4} = 1.02\,\kms$, 7 DR4 RVS stars), \texttt{1-4815} ($b/a = 0.44$, 12 DR4 RVS stars), and the old high-latitude system \texttt{1-4831} ($b = -29.9^\circ$, $8.9\,\mathrm{Gyr}$, $z_{\max} = 0.60\,\mathrm{kpc}$, $e = 0.114$); and eight Gold-grade compact clusters sharing just one star with a Theia string, exemplified by \texttt{1-3718} ($6.5\times$ contrast, 17 DR4 RVS stars at $-3.0 \pm 12.0\,\kms$, $v_{\rm tan,4} = 1.03\,\kms$, sharing 1 star with 138-star \texttt{Theia20\_4890}). Keeping these 30 DR4-confirmed boundary systems separated from our 68-cluster Track~A headline preserves strict catalogue homogeneity while documenting the continuous transition from bound cores to dissolving filaments.

%% file: sections/06_discussion_and_conclusions.tex
\section{Discussion and conclusions}
\label{sec:discussion}

\subsection{Astrophysical implications for Milky Way assembly and disc evolution}
\label{sec:disc_implications}

Even after exhaustive \gaia{} DR3 searches exceeding 18\,000 UCC entries and 8293 Theia~KCS20 groups, our blind dissection of Paper~I's 1409 unmatched structures confirms 68 strictly uncatalogued compact bound star clusters in \gaia{} DR4 (plus 30 DR4-confirmed extended/boundary systems). They escaped earlier searches for two reasons: Paper~I's inverse-selection-function weighting and distance contraction preserve distant outer-disc and warp overdensities, while \astrolink{}'s adaptive density hierarchy recovers compact, low-richness ($N \approx 15$--$45$) disc clusters embedded in dense fields without spatial tiling. Stepping back from individual catalogues, our validated discoveries yield four broader astrophysical insights into the assembly and evolution of the Milky Way.

First, a single blind 5D clustering run simultaneously captures three linked dynamical manifestations of the outer Galaxy and its ongoing interaction with the Sagittarius dwarf galaxy. In the accreted halo, \gaia{} DR4 confirms \texttt{1-2070} in 6D at $d \approx 25$--$27\,\mathrm{kpc}$ ($r_{50} \approx 98\,\mathrm{pc}$, polar orbit $r_{\rm peri} = 16.2\,\mathrm{kpc}$, $r_{\rm apo} = 45.4\,\mathrm{kpc}$, $z_{\max} = 42.6\,\mathrm{kpc}$, $14.7^\circ$ from M54), showing that hierarchical phase-space clustering resolves coherent $\sim 100\,\mathrm{pc}$ substructure inside a disrupting satellite's outer envelope---bridging bound halo clusters and diffuse tidal streams. In the perturbed outer disc, \texttt{1-2603} ($R \approx 16\,\mathrm{kpc}$, $Z_G = +3.2\,\mathrm{kpc}$, $e = 0.013$, $z_{\max} = 3.26\,\mathrm{kpc}$, $\sigma_v \sim 15$--$20\,\kms$) displays the textbook signature of an outer-disc tidal feather kicked out of the midplane by Sagittarius passages \citep{Laporte2020,RuizLara2020}, with its turnoff age ($\sim 4.5\,\mathrm{Gyr}$, or $\sim 6$--$7.5\,\mathrm{Gyr}$ at $\feh \approx -0.6$) directly bounding the lookback time of that vertical heating episode. Finally, our most distant Gold discovery, \texttt{1-1339} ($d \approx 16$--$21\,\mathrm{kpc}$, $R_G \approx 15$--$20\,\mathrm{kpc}$, $Z_G \approx +1.6$--$+2.2\,\mathrm{kpc}$, $\phi_{\rm GC} \approx +82^\circ$--$+90^\circ$), sits near the positive peak of the northern Milky Way warp. Whereas nearly all previously catalogued clusters beyond $R_G \gtrsim 16\,\mathrm{kpc}$ are multi-gigayear systems, \texttt{1-1339}'s young ($63$--$89\,\mathrm{Myr}$) O/B/A population directly demonstrates active formation of coherent massive clusters on the warped outer gas disc, offering a rare young kinematic anchor for models of warp precession and low-density outer-disc star formation.

Second, our 68 \gaia{} DR4-confirmed Gold clusters expose a sharp radial survival dichotomy even within the compact, low-mass tail ($M_{\rm est} \sim 28\,M_\odot$) missed by earlier surveys. Inside the solar circle ($R_G < 8.18\,\mathrm{kpc}$; 36 confirmed clusters), excluding cautionary $\omega$~Centauri-projected \texttt{1-4075}, no confirmed cluster exceeds $1.4\,\mathrm{Gyr}$ (oldest: \texttt{1-3365} and \texttt{1-4309} at $1.41\,\mathrm{Gyr}$, $z_{\max} \le 0.13\,\mathrm{kpc}$), reflecting rapid disruption by giant molecular clouds and stronger inner-disc tidal shear. Outside the solar circle ($R_G = 9.1$--$10.7\,\mathrm{kpc}$), by contrast, every genuinely old ($4.0$--$7.9\,\mathrm{Gyr}$) DR4-confirmed Gold cluster---\texttt{1-3440} ($4.0\,\mathrm{Gyr}$, DR4 6D $z_{\max} = 0.73\,\mathrm{kpc}$), \texttt{1-2052} ($4.0\,\mathrm{Gyr}$, $z_{\max} = 0.95\,\mathrm{kpc}$, $p_{\rm mseg} = 0.019$), \texttt{1-3751} ($5.6\,\mathrm{Gyr}$), and \texttt{1-3483} ($7.9\,\mathrm{Gyr}$)---together with the $8.9\,\mathrm{Gyr}$ Track~B system \texttt{1-4831} ($z_{\max} = 0.60\,\mathrm{kpc}$) survives at both larger radii and elevated heights ($|Z_G| \approx 0.5$--$0.6\,\mathrm{kpc}$). Paired with the highly significant 2D mass-segregation excess ($13/68$, binomial $p = 2.9 \times 10^{-5}$), these systems confirm that low-mass bound clusters survive for gigayears primarily when weaker outer-disc shear and vertical heating lift them clear of the destructive midplane.

Third, our joint Track~A and Track~B census empirically reinforces the hierarchical, scale-free continuum of disc star formation and dissolution \citep{Krumholz2019,Kounkel2020}. Fifteen of 68 DR4-confirmed Gold clusters are markedly elongated ($b/a < 0.5$, down to $0.29$ in \texttt{1-3300} and $0.30$ in \texttt{1-4535}), eight compact Gold-grade clusters sit embedded inside sprawling Theia moving groups (overlapping by one star, e.g.\ \texttt{1-3718}), and 15/16 extended Track~B systems (e.g.\ \texttt{1-2950}, \texttt{1-4879}) are confirmed cold in DR4 tangential motion. Bound clusters thus emerge as dynamically relaxed cores within a continuous phase-space hierarchy transitioning smoothly into shearing filaments and moving groups, while the combined Paper~I+II open-cluster population (5639 systems) recovers the canonical $\mathrm{d}N/\mathrm{d}M \propto M^{-1.88 \pm 0.04}$ disc cluster mass function above $150\,M_\odot$ (Appendix~\ref{app:mass_functions}), sharpening benchmarks for cosmological Milky Way simulations \citep{Grand2017,Hopkins2018,Buck2019,Buck2020,Buder2026a,Buder2026b}.

Fourth, our unbiased high-latitude audit establishes an empirical completeness bound on the bright Milky Way halo. Across over one billion \gaia{} DR3 stars, once extragalactic clumps (68), galaxy-disc crowding artefacts (52), distance-contracted hot halo fields (17), and faint noise-truncated clumps ($G_{\rm med} \ge 18.65$) are removed, \emph{no} bright ($G_{\rm med} \lesssim 18.5$) uncatalogued halo globular clusters or ultra-faint dwarf galaxies emerge in \gaia{} DR3 (\texttt{1-2578} retains only a tight three-star bright core in DR4). The bright \gaia{} DR3 halo cluster census is therefore already nearly complete, pinpointing the $G \gtrsim 18.6$ regime, accessible to native \gaia{} DR4 clustering ($\sim 1.0$--$1.2\,\mathrm{mag}$ deeper), \fuzzycat{} \citep{OliverBuck2024}, and deep 4MOST/WEAVE/DESI-II spectroscopy, as the primary discovery frontier for ancient halo remnants \citep[e.g.][]{Helmi2020,Sestito2026}.

\subsection{Methodological lessons for full-sky \gaia{} DR4 clustering (Paper~III)}
\label{sec:disc_lessons}

Our 1409-cluster census and day-one \gaia{} DR4 verification deliver four concrete design principles for our forthcoming full-sky \astrolink{} rerun on \gaia{} DR4 (Paper~III): (i)~pre-filtering \gaia{} DSC quasar/galaxy sources and masking bright nearby-galaxy discs (M31, NGC~185, M83) and saturated globular-cluster cores ($\omega$~Centauri) prior to inverse-completeness weighting eliminates both extragalactic clumps and foreground crowding artefacts upstream; (ii)~automating exact untruncated elliptical 5D local contrasts and parallax-matched extinction null tests cleanly separates bound clusters from dust windows and spiral-arm waves; (iii)~enforcing an explicit astrometric error-to-dispersion gate ($\sigma_{\mu,\mathrm{err}}/\sigma_\mu$) eliminates faint-end proper-motion noise truncation; and (iv)~propagating full \gaia{} DR4 5D astrometric covariances into fuzzy memberships via \fuzzycat{} \citep{OliverBuck2024} prevents noise-selected field stars from coalescing into spurious faint halo clusters.

\subsection{Conclusions}
\label{sec:conclusions}

We have carried out a uniform astrophysical characterisation of all 1409 uncatalogued \gaia{} DR3 \astrolink{} structures from Paper~I, combining multi-survey astrometry, photometry, spectroscopy, MIST isochrone modelling, nine-catalogue availability-aware star-level cross-matching, uniform local validation across all 438 isolated Tier~1 candidates, 6D \galax{} orbits, and blind verification with \gaia{} DR4. Our principal conclusions are:
\begin{enumerate}
  \item \emph{Complete taxonomy of the 1409 unmatched Paper~I structures.} Slightly over half are nested Milky Way/Magellanic substructures inside matched parents (235, 16.7\%), literature matches (135, 9.6\%; 131 via Paper~I's exact star-level matching---130 Theia~KCS20/KC19, one CG20---plus four legacy centroid matches), extragalactic contaminants (68, 4.8\%; 539 DESI quasars at $z = 0.15$--$3.52$), or uninteresting overdensities (295, 20.9\%, exposing 52 nearby-galaxy-disc crowding artefacts and 17 distance-contracted hot halo fields alongside 226 loose/weak-CMD fluctuations). The remaining 676 isolated Milky Way candidates (438 Tier~1, 238 Tier~2) have zero star-level overlap across all nine reference catalogues.
  \item \emph{Track~A DR3 validation and blind \gaia{} DR4 confirmation.} Uniform elliptical 5D local-contrast ($\ge 3.0\times$ at $G \le G_{75}$), CMD permutation ($p_{\rm CMD} \le 0.02$), parallax-matched dust-window (rejecting six dust holes), Plummer, and DSS2 imaging tests across all 438 Tier~1 candidates select 84 DR3 Gold candidates (26 Gold-6D, 58 Gold-5D). Blind \gaia{} DR4 verification (2474/2474 stars recovered; $2.76\times$ sharper PMs; $2.22\times$ more RVS stars) confirms 68 of 70 bright ($G_{\rm med} < 18.6$) Gold candidates (97.1\%: 26/26 Gold-6D and 42/44 bright Gold-5D, including 11 newly upgraded to 6D on circular disc orbits for 37 6D-confirmed new clusters overall), alongside 30 of 31 audited Track~B extended/elongated and single-star-overlap boundary systems (21/31 cold in DR4 RVS).
  \item \emph{Sharp faint-end noise-truncation horizon.} Every DR3 Gold-5D candidate fainter than $G_{\rm med} = 18.6$ (14/14 at $G_{\rm med} = 18.65$--$19.99$) disperses in \gaia{} DR4 proper motion by $1.5\times$--$11.7\times$ (median $4.4\times$), exposing Eddington proper-motion noise truncation and forecasting a $\sim 1.0$--$1.2\,\mathrm{mag}$ deeper clustering horizon natively in \gaia{} DR4.
  \item \emph{Flagship outer-disc and halo discoveries.} \gaia{} DR4 resolves \texttt{1-1339} as an uncatalogued young ($63$--$89\,\mathrm{Myr}$) OB cluster on the northern Galactic warp at $d \approx 16$--$21\,\mathrm{kpc}$, confirms \texttt{1-2070} in 6D (six RVS giants at $+128.3 \pm 11.6\,\kms$, three BHB stars, polar orbit $z_{\max} = 42.6\,\mathrm{kpc}$) as a $\sim 100\,\mathrm{pc}$ Sagittarius-outskirts overdensity at $25$--$27\,\mathrm{kpc}$, corroborates the DESI-confirmed $4.5\,\mathrm{Gyr}$ Anticentre tidal feather \texttt{1-2603} ($R \approx 16\,\mathrm{kpc}$, $e = 0.013$, $z_{\max} = 3.26\,\mathrm{kpc}$), isolates a tight three-star bright core in \texttt{1-2578} while dispersing its faint DR3 tails, and exposes \texttt{1-2399}, \texttt{1-2051}, and \texttt{1-1932} as hot thick-disc/bulge fields.
  \item \emph{Astrophysical synthesis.} Collectively, our discoveries demonstrate active star formation on the northern warp, preferential outer-disc survival of old ($4$--$8\,\mathrm{Gyr}$) vertically elevated low-mass clusters paired with significant 2D mass segregation ($13/68$, $p = 2.9 \times 10^{-5}$), hierarchical continuity between bound cores and dissolving filaments, and near-completeness of the bright ($G_{\rm med} \lesssim 18.5$) \gaia{} DR3 halo cluster census.
\end{enumerate}

\section*{Data availability}

The complete validated 1409-cluster census, 84-cluster DR3 Gold catalogue (68 DR4-confirmed), 13-cluster Frontier catalogue, targeted \gaia{} DR4 verification catalogues (97 clusters and 2474 stars), Appendix~\ref{app:sso_extended} boundary audits (15 single-star overlap and 16 extended Track~B systems), exact 64-bit \gaia{} DR3 member-star tables (127\,420 rows across 120\,819 unique stars), and the complete 4-sheet high-resolution PDF edition of the 97-cluster DSS2-Color optical atlas (with column schemas and SHA-256 checksums) are archived in FITS, CSV, and Parquet formats on Zenodo (\url{https://doi.org/10.5281/zenodo.24863117}; Appendix~\ref{app:optical_atlas}). All reproducible analysis, cross-matching, orbit-integration, plotting, and table-generation scripts are publicly maintained at \url{https://github.com/TobiBu/astrolink-paper2}.

%% file: sections/07_appendix.tex
\section{Control-annulus validation tests and \gaia{} DR4 verification notes}
\label{app:annulus}

\subsection{Annulus geometry, exact untruncated 5D counts, and uniform sampling}

Around each cluster centre $(\alpha_0, \delta_0)$ with angular half-number radius $r_{50}$, 90\%-number radius $r_{90}$, and eigen-aligned 50\%-enclosed semi-major and semi-minor axes $(a_{50}, b_{50})$, we define an uncapped control ring with
\begin{align}
  r_{\rm in} &= \max(1.15\,r_{90},\, 1.8\,r_{50},\, 12'), \\
  r_{\rm out} &= \sqrt{r_{\rm in}^2 + \max\!\left[4.5\,a_{50}b_{50},\, (r_{\rm in} + 10')^2 - r_{\rm in}^2\right]},
\end{align}
guaranteeing an unmasked background area of at least $3.0\,A_{\rm core,ell}$ even after applying transverse flanking sectors for elongated structures ($b/a < 0.6$).

For the local 5D contrast and on/off significance, we query the \emph{complete, untruncated} \gaia{} DR3 catalogue satisfying Paper~I's $\mathrm{RUWE} < 1.2$ cut, the cluster's proper-motion and parallax box, and $G \le \min(G_{\max} + 0.3,\, 20.5)$ across $r \le r_{\rm out}$, applying exact 64-bit \texttt{source\_id} member exclusion, annular bounds, circular PM selection, and transverse sectors locally. Primary contrasts are evaluated at $G \le G_{75}$ (mitigating faint-tail completeness drops in Paper~I's $S_{\rm Gaia} > 0.99$ input sample), with $G \le G_{50}$ and full-$G$ values also tabulated digitally. For the CMD permutation and dust-window tests---which need all proper motions---we draw a spatially uniform random ring subsample of $n_{\rm sub} \approx 1500$--$2000$ stars via \texttt{MOD(random\_index, K) = 0} over $G \in [G_{\min}-0.5,\, \min(G_{\max}+0.3,\, 20.5)]$, capping $r_{\rm in} \le 85'$ (affecting 18 nearby $d < 0.90\,\mathrm{kpc}$ systems conservatively; all eight affected Gold-6D clusters still reach $p_{\rm CMD} \le 0.0066$).

\subsection{Morphology-adaptive 5D contrast, CMD permutation, and dust-window tests}

\begin{enumerate}
  \item \emph{Local 5D contrast ($\Sigma_{\rm core,ell}/\Sigma_{\rm field,5D}$) and \citet{LiMa1983} significance ($Z_{\rm LiMa}$).} From the robust covariance of the inner 90\% tangent-plane members we obtain $(a_{50}, b_{50})$, axis ratio $b/a$, and core area $A_{\rm core,ell} = \pi a_{50} b_{50}$. Inside the circular proper-motion and parallax box,
  \begin{align}
    |\Delta \boldsymbol{\mu}| &\le \max(2\sigma_\mu,\, 0.15\,\masyr), \\
    |\Delta \varpi| &\le \max(2\sigma_\varpi,\, 0.15\,\mathrm{mas}),
  \end{align}
  we count $G \le G_{75}$ clustered members ($N_{\rm core,mem}$) and total apples-to-apples $\mathrm{RUWE} < 1.2$ stars ($N_{\rm on}$) inside the ellipse alongside $k_{\rm bg}$ non-member stars across the control ring ($A_{\rm bg} = \tfrac{2}{3}\pi(r_{\rm out}^2 - r_{\rm in}^2)$ across transverse sectors $|\Delta\theta| > 30^\circ$ when $b/a < 0.6$, else $\pi(r_{\rm out}^2 - r_{\rm in}^2)$). With $\alpha = A_{\rm core,ell}/A_{\rm bg}$, $\Sigma_{\rm field,5D} = k_{\rm bg}/A_{\rm bg}$, and $N_{\rm bg,core} = \alpha\,k_{\rm bg}$, our conservative member-only contrast $\Sigma_{\rm core,ell}/\Sigma_{\rm field,5D} = N_{\rm core,mem}/N_{\rm bg,core} \ge 3.0\times$ guarantees $< 33\%$ background contamination, while $N_{\rm on}$ defines $f_{\rm contam} = \min[1,\, N_{\rm bg,core}/\max(N_{\rm on}, N_{\rm core,mem}, 1)]$ and signed $Z_{\rm LiMa}(N_{\rm on}, k_{\rm bg}, \alpha)$. Because $N_{\rm on} \ge N_{\rm core,mem}$, extended enhancements such as Perseus feature \texttt{1-450} ($0.39\times$ member-only vs.\ $1.57\times$ total on/off, $Z_{\rm LiMa} = +9.2\sigma$) and dust window \texttt{1-705} ($0.31\times$ vs.\ $1.45\times$, $Z_{\rm LiMa} = +3.9\sigma$) can show member-only contrasts $< 1$ alongside positive $Z_{\rm LiMa}$. Where $k_{\rm bg} = 0$ (6/463 queries), we report \citet{Gehrels1986} $1\sigma$ lower limits ($N_{\rm core,mem}/[1.841\,\alpha]$).
  \item \emph{Local-field CMD permutation ($p_{\rm CMD}$, $Z_{\rm CMD}$).} Across 300 random $N_\star$-star ring draws evaluated against the cluster's best-fit isochrone, $p_{\rm CMD} = [1 + N(\Delta c_{\rm draw} \le \Delta c_{\rm obs})]/301$ and $Z_{\rm CMD} = (\mathrm{med}[\Delta c_{\rm draw}] - \Delta c_{\rm obs})/\mathrm{MAD}(\Delta c_{\rm draw})$. Because draws are evaluated against the fixed optimised track without magnitude stratification, $p_{\rm CMD}$ carries mild post-selection optimism and is always paired with independent 5D contrast, extinction, and DR4 tests.
  \item \emph{Parallax-matched dust-window test ($\Delta A_G$).} Selecting ring stars within $|\Delta\varpi| \le \max(2.5\sigma_\varpi,\, 0.25\,\mathrm{mas})$, $\Delta A_G = \mathrm{med}(A_{G,\mathrm{cluster}}) - \mathrm{med}(A_{G,\mathrm{annulus},\varpi})$ (requiring $\ge 3$ members and $\ge 8$ parallax-matched ring stars, or $\ge 5$ parallax-matched outer-cone non-members for $d < 1\,\mathrm{kpc}$, otherwise undefined). Joint $\Delta A_G < -0.45\,\mathrm{mag}$ and contrast $< 3.0\times$ rejects exactly six dust windows across all 448 tested clusters.
\end{enumerate}

\subsection{Binary/hot-star-broadened \texorpdfstring{\texttt{5D}$^\ddagger$}{5D} clusters and \gaia{} DR4 anti-centre comparison}
\label{app:dr4_notes}

Twelve DR4-confirmed cold-PM Gold clusters (five Gold-6D and seven young $56$--$355\,\mathrm{Myr}$ Gold-5D, flagged \texttt{5D}$^\ddagger$) exhibit broadened raw DR4 RVS dispersions despite tight proper motions ($v_{\rm tan,int,DR4} = 0.33$--$0.86\,\kms$) and DR4 ZP-corrected parallaxes matching $d_{\rm iso}$ to $1$--$2\%$. Among the five Gold-6D systems, removing \texttt{NssMultiplicity}-flagged binaries drops \texttt{1-3509} (63.6\% non-single) from $\sigma_{\rm RV,q10} = 13.0$ to $8.2\,\kms$, \texttt{1-4390} (25.0\% non-single) from $13.6$ to $8.2\,\kms$, and \texttt{1-4309} (23.1\% non-single) from $14.9$ to $10.8\,\kms$; \texttt{1-3390} (48.6\% non-single) is broadened by warm A/F stars ($T_{\rm eff,med} = 6815\,\mathrm{K}$) and two faint outliers around $+17\,\kms$; and \texttt{1-4131} ($70.2\,\kms$, three \texttt{q10} stars) contains two hot A stars ($7711$--$7712\,\mathrm{K}$) including a $+181.8\,\kms$ outlier. Among the seven young Gold-5D systems, five (\texttt{1-1547}, \texttt{1-3220}, \texttt{1-1703}, \texttt{1-3074}, and \texttt{1-2570}) are dominated by hot O/B/A stars ($T_{\rm eff} = 8500$--$15\,050\,\mathrm{K}$) and/or $28$--$61\%$ binary fractions (removing hot/non-single stars in \texttt{1-2570} leaves four cool single stars at $-3.9 \pm 6.7\,\kms$); \texttt{1-4330} ($21.1\times$, $1/\varpi_{\rm ZP} = 1.17\,\mathrm{kpc}$) locks core stars at $+42.5$--$+42.8\,\kms$ while an outer star at $2.7\,r_{50}$ jumped $+43.5\,\kms$ from DR3 to DR4; and \texttt{1-2598} ($42\%$ non-single) locks three core stars at $-22.6 \pm 5.8\,\kms$ while two positive-RV outliers lie at $1.4$--$2.2\,r_{50}$ with $> 3\sigma$ parallax offsets.

In the Galactic anti-centre ($140^\circ < l < 240^\circ$, $|b| < 10^\circ$), \citet{GaiaDR4_Clusters2026} applied \texttt{OCfinder} natively to DR4 ($G \le 20$) and reported 50 clusters missed by \citet{Hunt2024} (39 UCC re-detections and 11 new \texttt{GaiaDR4\_OC\_1}--\texttt{11} at $d = 2.73$--$7.01\,\mathrm{kpc}$, $A_V = 0.75$--$2.67\,\mathrm{mag}$). Inside that footprint, our pipeline independently confirms 10/10 bright Gold clusters in DR4 (plus two single-star-overlap systems) with zero overlap against their 39 UCC entries; comparing published Table~A.7 distances, ages, and extinctions shows at least seven of our ten are disjoint (six at $d < 2.65\,\mathrm{kpc}$, plus old low-extinction \texttt{1-2052}), leaving at most three distant systems (\texttt{1-1972}, \texttt{1-2274}, \texttt{1-1905}) for future star-level cross-checking once their membership tables are published.

\section{Stellar and cluster mass functions}
\label{app:mass_functions}

\begin{figure*}[t]
  \centering
  \includegraphics[width=0.95\textwidth]{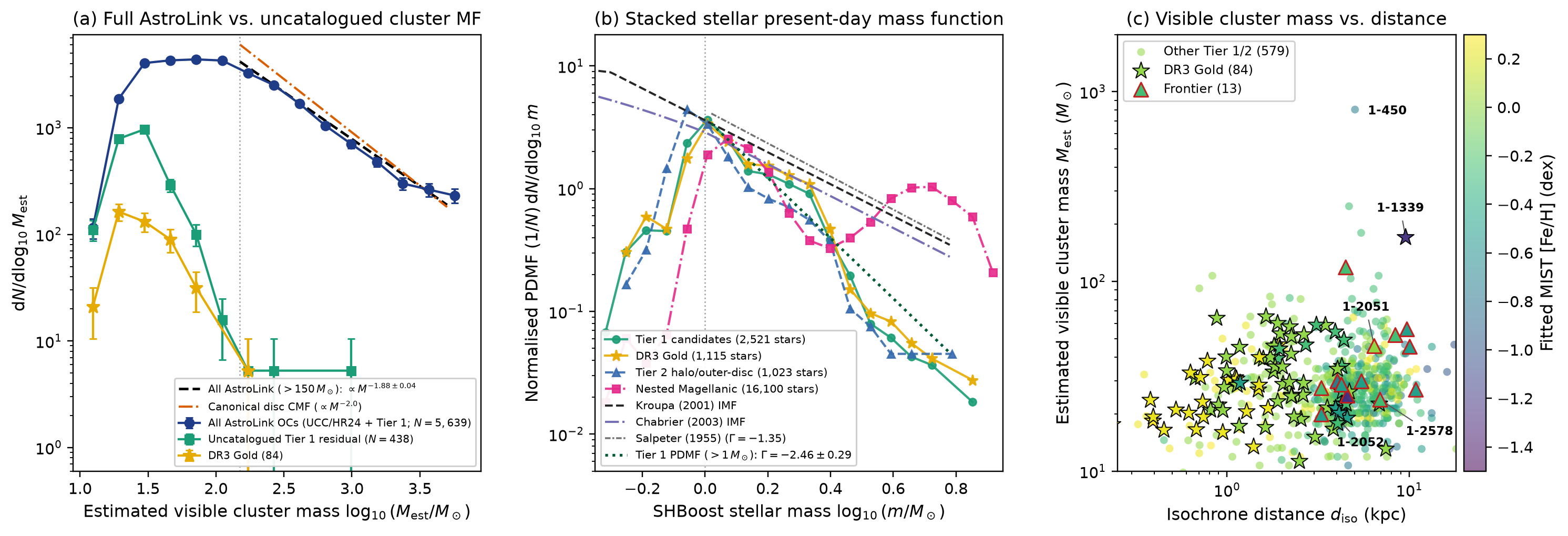}
  \caption{SHBoost-calibrated cluster and stacked stellar present-day mass functions. (a)~Visible cluster mass function for all 5639 Paper~I+II open clusters ($\mathrm{d}N/\mathrm{d}M \propto M^{-1.88 \pm 0.04}$ above $150\,M_\odot$), uncatalogued Tier~1 residual ($N=438$), and 84 DR3 Gold candidates. (b)~Stacked stellar PDMFs for Tier~1, Gold, Tier~2 halo/outer-disc, and nested Magellanic substructures versus canonical IMFs \citep{Kroupa2001,Chabrier2003,Salpeter1955}. (c)~Visible mass versus $d_{\rm iso}$ across all 676 Tier~1/2 candidates illustrating the \gaia{} detection envelope.}
  \label{fig:mass_functions}
\end{figure*}

Using clean SHBoost~2024 stellar masses (\texttt{xgb\_mass\_outputflag = 0}, $0.25 \le m/M_\odot \le 15$, deduplicated by 64-bit \texttt{source\_id}), the median mean stellar mass across 152 Tier~1 clusters with $\ge 5$ clean SHBoost stars is $\langle m \rangle = 1.19\,M_\odot$. Combining Paper~I's 5201 UCC/HR24-matched Milky Way open clusters (excluding globular clusters, dwarf galaxies, and $> 10^4$-star composite parents) with our 438 isolated Tier~1 candidates (5639 systems) via $M_{\rm est} = N_\star \langle m \rangle$ (a visible-star lower bound; Fig.~\ref{fig:mass_functions}), a Poisson-weighted fit above $M_{\rm est} > 150\,M_\odot$ recovers $\mathrm{d}N/\mathrm{d}M \propto M^{-1.88 \pm 0.04}$ (median $89.3\,M_\odot$), closely matching the canonical $M^{-2.0}$ disc cluster mass function \citep{LadaLada2003,Krumholz2019}. The uncatalogued Tier~1 residual ($N=438$, median $27.4\,M_\odot$) and Gold sample ($N=84$, median $28.1\,M_\odot$) populate its lower-mass tail (steepening to $M^{-3.30 \pm 0.63}$ above $35\,M_\odot$ as bright massive clusters are already catalogued). Stacked stellar PDMFs above $1\,M_\odot$ follow $\Gamma = -2.46 \pm 0.29$ for Tier~1 (2521 stars) and $-2.14 \pm 0.40$ for Gold (1115 stars)---steeper than \citet{Salpeter1955}/\citet{Kroupa2001}/\citet{Chabrier2003} IMFs ($\Gamma \approx -1.35$) due to turnoff depletion in $0.1$--$3\,\mathrm{Gyr}$ disc clusters---whereas 16\,100 nested Magellanic stars peak at $4$--$6\,M_\odot$ (young OB/supergiants).

\section{Complete catalogues of the 84 DR3 Gold and 13 Frontier candidates}
\label{app:gold99}

Tables~\ref{tab:gold6d_44} and~\ref{tab:gold5d_55} list all 84 strictly unmatched Track~A DR3 Gold candidates (26 Gold-6D, all confirmed cold in DR4; 58 Gold-5D, 42 confirmed cold including 11 newly 6D-confirmed, 14 faint dispersed at $G_{\rm med} \ge 18.65$, and two rejected brighter systems), while Table~\ref{tab:frontier} lists all 13 Track~B high-reward Frontier candidates plus two methodological benchmarks (\texttt{1-450} and \texttt{1-705}). Bold $p_{\rm mseg}$ entries mark the 14 candidate mass-segregated systems ($p_{\rm mseg} < 0.05$). Complete machine-readable FITS/CSV tables and 64-bit member lists are archived on Zenodo (\url{https://doi.org/10.5281/zenodo.24863117}).

\input{tables/tableC1_gold6d_44}
\input{tables/tableC2_gold5d_55}
\input{tables/table3_frontier_discoveries}

\section{Single-star catalogue overlaps and notable extended Track~B structures}
\label{app:sso_extended}

Table~\ref{tab:single_star_overlaps} audits all 15 isolated \astrolink{} clusters excluded under Paper~I's $\mathrm{rel} \neq 8$ rule via a single shared star ($n_{\rm inter} = 1$: 14 with Theia~KCS20, one with CG20 \texttt{UFMG\_1}): eight pass every Track~A compact bound-cluster cut ($\ge 3.0\times$ contrast), all 15/15 remain cold in \gaia{} DR4 tangential motion ($v_{\rm tan,DR4} = 0.15$--$2.16\,\kms$), and 10/15 satisfy $\sigma_{\rm RV,q10} \le 12\,\kms$ across $N_{\rm RVS,q10} \ge 3$ stars (\texttt{1-2356}'s $32.9\,\kms$ spread comes from four hot B/A stars at $10\,657\,\mathrm{K}$). Table~\ref{tab:extended_trackb} audits all 16 notable extended/elongated Track~B candidates ($N_{\rm RV,DR3} \ge 3$ cold RVs or $b/a < 0.45$ at $\ge 3\times$ contrast): 15/16 are confirmed cold in DR4 proper motion ($v_{\rm tan,DR4} \le 2.64\,\kms$; \texttt{1-5605} sits marginally at $4.12\,\kms$ with $10.3\,\kms$ DR4 RVs) and 11/15 satisfy $\sigma_{\rm RV,q10} \le 12\,\kms$.

\input{tables/tableD1_single_star_overlaps}
\input{tables/tableD2_extended_trackb}

\section{DSS2-Color optical atlas (Sheet~1 of 30 clusters; full 97-cluster atlas online)}
\label{app:optical_atlas}

\begin{figure*}[p]
  \centering
  \includegraphics[width=\textwidth,height=0.89\textheight,keepaspectratio]{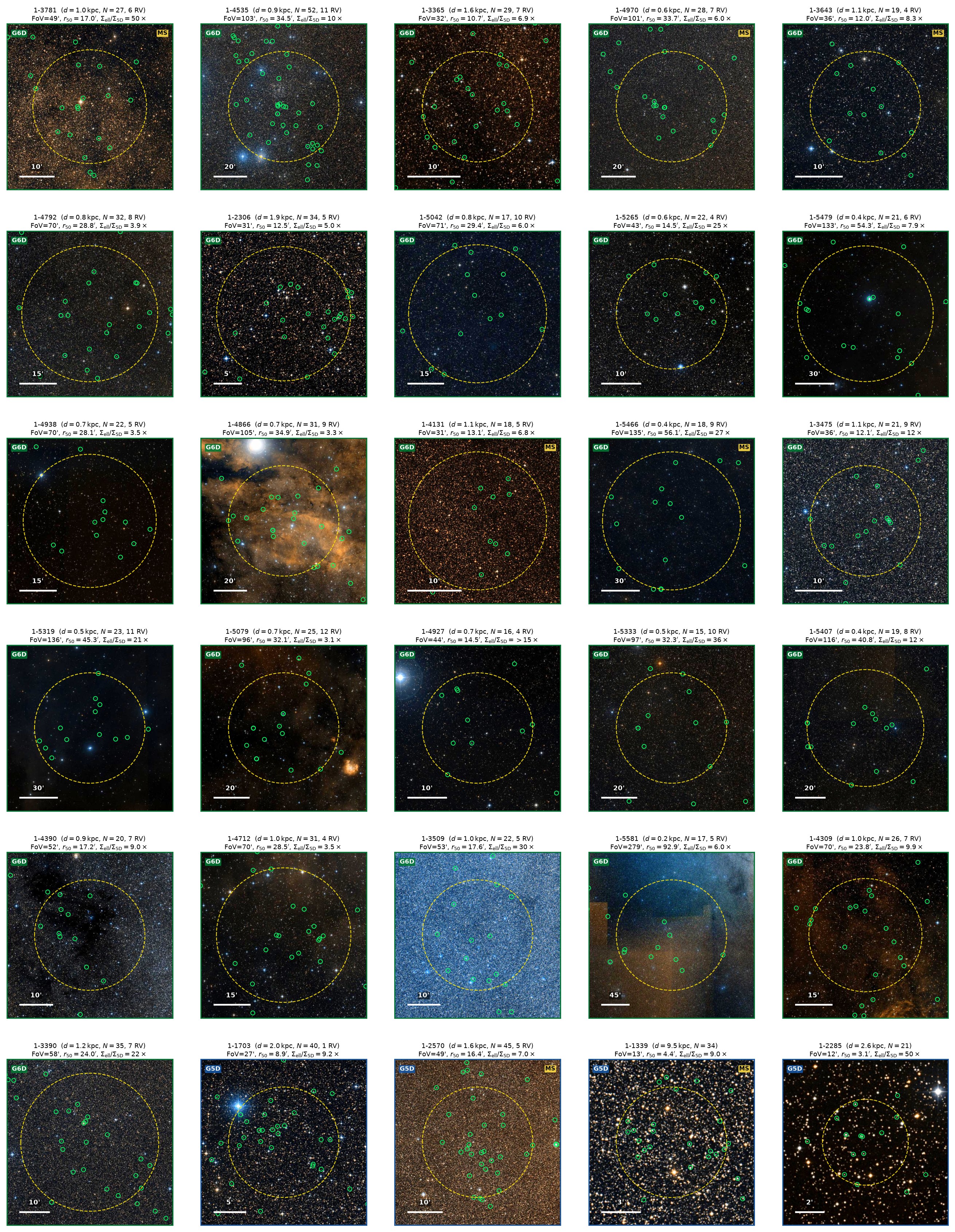}
  \caption{DSS2-Color optical sky cutouts (30-panel Sheet~1: all 26 DR3 Gold-6D clusters [green borders, all 26/26 confirmed cold in \gaia{} DR4] followed by the top 4 Gold-5D clusters [blue borders], ordered as in Tables~\ref{tab:gold6d_44} and~\ref{tab:gold5d_55}). Green circles mark \gaia{} DR3 \astrolink{} members, yellow dashed circles mark $r_{50}$, and gold \texttt{MS} badges flag candidate mass-segregated systems ($p_{\rm mseg} < 0.05$). The complete 97-cluster 4-sheet high-resolution optical atlas is available online at Zenodo (\url{https://doi.org/10.5281/zenodo.24863117}).}
  \label{fig:atlas_p1}
\end{figure*}

Figure~\ref{fig:atlas_p1} presents Sheet~1 (30 panels: all 26 DR3 Gold-6D clusters followed by the top 4 Gold-5D discoveries) of our $600\times 600$ pixel DSS2-Color optical sky cutout atlas (CDS \texttt{hips2fits}, exact \texttt{TAN} projection, north up, east left, $\mathrm{asinh}$ stretch, $\mathrm{FoV} = \max[2.4\,r_{50},\, \min(1.5\,r_{90},\, 3.0\,r_{50}),\, 12']$; \citealt{Lasker1990,Fernique2015}). The complete 4-sheet high-resolution PDF atlas covering all 97 Gold and Frontier discoveries (\texttt{astrolink\_dr3\_all97\_dss2\_optical\_atlas.pdf}), together with all FITS/CSV/Parquet catalogues, column schemas, and SHA-256 checksums, is available online on Zenodo (\url{https://doi.org/10.5281/zenodo.24863117}).

\section{Use of AI-assisted tools and verification protocol}
\label{app:ai_disclosure}

In accordance with the \emph{Astronomy \& Astrophysics} statement on the use of artificial intelligence (AI)-assisted technologies, we disclose how AI tools were employed during this study and summarise the verification protocol and practical lessons developed to ensure scientific trust and reproducibility.

During the preparation of this work, the authors used an agentic AI coding and research assistant (\texttt{Google Antigravity}, powered by large language models, specifically Gemini 4 Neon) under continuous human direction and oversight. The tool was used to accelerate software engineering for catalogue cross-matching, statistical validation, orbit integration, figure and \LaTeX{} table generation, literature retrieval, iterative language editing, and structured adversarial self-review. No AI tool is credited as an author or cited as a scientific source; the human authors conceived the scientific goals, chose all methodological criteria and trade-offs, critically audited intermediate and final outputs, and take full and sole responsibility for the scientific content, code, and text of this manuscript.

A central lesson of this project is that preventing outright hallucination---while mandatory---is not sufficient for trustworthy AI-assisted astrophysics. Even when every number originates from deterministic scripts running on public archives, AI-assisted workflows remain vulnerable to subtler scientific failure modes: silent defensive-coding fallbacks, code-to-prose drift, inconsistent metric definitions across tables or axes, and fluent post-hoc astrophysical rationalisations of mundane pipeline artefacts. To guard against both fabrication and these subtler failure modes, we enforced a five-pillar verification protocol:
\begin{enumerate}
  \item \emph{Authoritative data provenance and single-source-of-truth pipelines.} Every stellar cross-match, astrophysical parameter, statistical test, table entry, and figure was computed directly from authoritative public astronomical archives (\gaia{} DR3/DR4, SHBoost~2024, DESI~DR1, GALAH, APOGEE, LAMOST, the 2026 UCC, Theia~KC19/KCS20, CG20/CG22, SIMBAD, VizieR, and CDS \texttt{hips2fits}) by version-controlled Python scripts using exact 64-bit integer \gaia{} \texttt{source\_id} joins and cross-table reconciliation checks. No catalogue value, coordinate, metallicity, or classification was generated by a language model.
  \item \emph{Verbatim bibliography provenance.} No Bib\TeX{} entry was hand-written, edited, or model-generated; every record in our bibliography was downloaded verbatim from authoritative NASA ADS, DOI/Crossref/DataCite, or arXiv citation APIs and compiled cleanly with zero warnings under \texttt{aa.bst}.
  \item \emph{Line-by-line code-to-prose and fallback auditing.} After finalising analysis scripts, we audited every threshold, prior, loss function, and fallback branch directly in source code against the Methods text. Eliminating silent defensive-coding fallbacks---such as a denominator floor in subsampled local contrasts (replaced by exact untruncated \gaia{} DR3 counts with explicit \citealt{Gehrels1986} lower limits and \citealt{LiMa1983} significances) and an unmatched background-extinction fallback for nearby $d < 1\,\mathrm{kpc}$ clusters (which had artificially depressed $\Delta A_G$ for \texttt{1-5265} and \texttt{1-4390})---ensured that every reported metric matches its stated physical definition.
  \item \emph{Structured adversarial self-review and blind empirical testing.} Before submission, we executed a dedicated ``hostile referee'' pass attempting to falsify every headline discovery using independent observables (DR4 astrometry and \texttt{NssMultiplicity} binary flags, zero-point-corrected parallaxes, circular-rotation kinematics, and unclipped diagnostic plots). This pass reconciled \texttt{1-1339} (from an FGK-extrapolated $9.6\,\mathrm{kpc}$ fit to a DR4-cleaned $16$--$21\,\mathrm{kpc}$ outer-disc warp OB cluster) and \texttt{1-2070} (enforcing consistent $25$--$27\,\mathrm{kpc}$ Sagittarius kinematics and quality-filtered \texttt{q10} RVS dispersions), and exposed the sharp faint-end proper-motion noise-truncation horizon at $G_{\rm med} \approx 18.6$ directly via blind \gaia{} DR4 verification.
  \item \emph{Exhaustive visual inspection and full open reproducibility.} Automated scalar metrics cannot replace direct inspection of raw data products. Manually inspecting all 97 rendered DSS2-Color cutouts (Appendix~\ref{app:optical_atlas}) and all unclipped dossier panels immediately revealed \texttt{1-4075}'s $5.3'$ projection onto the crowded core of $\omega$~Centauri (triggering an explicit catalogue flag) as well as plotting geometry and isochrone-reddening discrepancies. All analysis, plotting, and table-generation scripts together with checksummed machine-readable catalogues are released publicly on GitHub and Zenodo so referees and readers can inspect and reproduce every step.
\end{enumerate}

Beyond this specific paper, our workflow distils five practical guidelines for building trust in AI-assisted scientific studies:
\begin{enumerate}
  \item \emph{Fail loudly rather than falling back silently.} AI coding assistants favour defensive \texttt{else} branches and numerical floors that prevent runtime crashes; in scientific pipelines, silent fallbacks (e.g.\ comparing foreground clusters against unmatched background stars when matched counts are low) corrupt physical meaning and should be replaced by explicit \texttt{NaN} values, lower-limit flags, or exact queries.
  \item \emph{Distrust fluent explanations of anomalous outliers.} Language models excel at generating physically plausible stories (e.g.\ ``adjacent molecular clouds'' or ``compact halo knot'') for unexpected numbers; every anomalous outlier should be traced back to individual source rows and raw data before narrating an astrophysical interpretation.
  \item \emph{Enforce project-specific continuity over generic literature defaults.} Left unguided, AI assistants default to conventional heuristics (centroid-box cross-matching, circular apertures, redundant quality cuts) even when bespoke upstream methods exist, and may overlook genuine boundary populations (here, 30 of 31 DR4-confirmed extended, elongated, or single-star-overlap systems). Human domain oversight is required to enforce methodological continuity, audit boundary cohorts, and replace statistical or pipeline jargon with clear physical exposition.
  \item \emph{Separate acceleration from scientific authority.} AI tools can profitably accelerate both pipeline construction and adversarial cross-checking (scanning hundreds of rows, checking cross-table sums, and verifying code-to-text alignment), but epistemic authority must remain anchored solely in public archive data, deterministic code, blind empirical tests, and accountable human judgement.
  \item \emph{Inspect the raw data visually.} Unclipped scatter plots, star-by-star tables, and direct sky imaging remain irreplaceable for catching crowding artefacts, projection effects, and subtle selection systematics that pass automated scalar quality gates.
\end{enumerate}

%% file: tables/tableC1_gold6d_44.tex
\begin{table*}[p]
\centering
\caption{Complete catalogue of all 26 Track~A DR3 Gold-6D star clusters ($\geq 4$ coherent archival spectroscopic RVs, all on cold thin-disc \galax{} orbits and all 26/26 confirmed cold in \gaia{} DR4). Every system has zero star-level availability-aware overlap across all nine Gaia-era reference catalogues (HR24, 2026 UCC, VB21, Battaglia+22, galstreams, Theia KC19, Theia KCS20, CG20, CG22) and no centroid match in MWSC, Bica+19, or SIMBAD, achieves $p_{\rm CMD} \leq 0.02$ (300 local-field CMD permutations), exact untruncated $\Sigma_{\rm ell}/\Sigma_{\rm 5D} \geq 3.0\times$ at $G \le G_{75}$ ($>$ marks Gehrels $1\sigma$ lower limits where $k_{\rm bg} = 0$, alongside signed \citealt{LiMa1983} significance $Z_{\rm LiMa}$), clean crowding/blending diagnostics, and 2D Plummer consistency ($\mathrm{KS}\ p > 0.08$). Bold $p_{\rm mseg}$ values highlight the 5 Gold-6D systems exhibiting statistically significant 2D mass segregation ($p_{\rm mseg} < 0.05$). In the DR4 column, \texttt{6D} (21 clusters) denotes cold DR4 PM plus $\ge 3$ DR4 RVS stars with $\sigma_{\rm RV,q10} \le 12\,\kms$, while \texttt{5D}$^\ddagger$ (5 clusters: \texttt{1-4131}, \texttt{1-3390}, \texttt{1-4309}, \texttt{1-4390}, and \texttt{1-3509}) denotes cold DR4 PM ($v_{\rm tan,4} \le 0.79\,\kms$) with binary- or hot-star-broadened DR4 RVS (Sec.~\ref{sec:disc_dr4}). Ages marked with $^\dagger$ indicate main-sequence-only CMDs with broad ($\ge 1.0\,\mathrm{dex}$) profiled age intervals.}
\label{tab:gold6d_44}
\scriptsize
\setlength{\tabcolsep}{2.0pt}
\renewcommand{\arraystretch}{1.02}
\resizebox{\textwidth}{!}{%
\begin{tabular}{llrrrrrrrrrrrrrrcrrrc}
\toprule
Cluster ID & Class & $S$ & $N_\star$ & $G_{\rm med}$ & $(l, b)$ & $r_{50}$ & $r_{\rm core}$ & $d_{\rm iso}$ & Age & $\Delta c$ & $\Sigma_{\rm ell}/\Sigma_{\rm 5D}$ & $Z_{\rm LiMa}$ & $\Delta A_G$ & $p_{\rm mseg}$ & $N_{\rm RV}$ & $\mathrm{RV}\pm\sigma_{\rm RV}$ & $r_{\rm peri}$--$r_{\rm apo}$ & $e$ & $z_{\max}$ & DR4 \\
 & & ($\sigma$) & & (mag) & (deg) & (pc) & (pc) & (kpc) & (Gyr) & (mag) & ($\times$) & ($\sigma$) & (mag) & & & ($\mathrm{km\,s^{-1}}$) & (kpc) & & (kpc) & \\
\midrule
1-3781 & Gold-6D & 5.77 & 27 & 15.18 & (17.5, -0.7) & 4.9 & 4.0 & 0.99 & 0.50 & 0.055 & 49.5 & 5.3 & +0.17 & \textbf{0.011} & 6 & $-14.6\pm9.1$ & 7.0--7.3 & 0.02 & 0.07 & 6D \\
1-4535 & Gold-6D & 5.49 & 52 & 16.28 & (339.9, -8.0) & 8.8 & 6.0 & 0.88 & 0.22 & 0.049 & 10.0 & 6.0 & +0.07 & 0.40 & 11 & $+19.1\pm4.1$ & 6.7--8.2 & 0.10 & 0.19 & 6D \\
1-3365 & Gold-6D & 5.37 & 29 & 16.05 & (323.1, +1.6) & 4.9 & 4.0 & 1.58 & 1.41 & 0.069 & 6.9 & 4.4 & +0.11 & 0.08 & 7 & $-59.4\pm4.0$ & 6.2--8.3 & 0.14 & 0.13 & 6D \\
1-4970 & Gold-6D & 4.82 & 28 & 16.38 & (24.9, -6.7) & 6.2 & 4.2 & 0.63 & 0.35 & 0.038 & 6.0 & 4.0 & +0.17 & \textbf{0.003} & 7 & $-14.6\pm4.3$ & 7.5--7.7 & 0.01 & 0.10 & 6D \\
1-3643 & Gold-6D & 4.80 & 19 & 15.52 & (96.2, +3.9) & 4.0 & 3.4 & 1.14 & 0.45 & 0.047 & 8.3 & 3.8 & +0.06 & \textbf{0.028} & 4 & $-18.9\pm5.4$ & 8.3--8.7 & 0.02 & 0.14 & 6D \\
1-4792 & Gold-6D & 4.72 & 32 & 16.40 & (60.2, -3.1) & 6.5 & 6.8 & 0.78 & 0.45 & 0.065 & 3.9 & 4.0 & +0.01 & 0.32 & 8 & $-7.8\pm5.2$ & 7.5--8.1 & 0.03 & 0.02 & 6D \\
1-2306 & Gold-6D & 4.52 & 34 & 15.66 & (295.1, +3.8) & 7.0 & 5.3 & 1.93 & 0.35 & 0.035 & 5.0 & 4.0 & +0.39 & 0.35 & 5 & $-18.3\pm4.4$ & 7.4--9.2 & 0.11 & 0.18 & 6D \\
1-5042 & Gold-6D & 4.46 & 17 & 13.44 & (33.1, +13.4) & 7.0 & 4.2 & 0.81 & 0.56 & 0.043 & 6.0 & 2.5 & +0.17 & 0.27 & 10 & $-12.4\pm4.4$ & 7.4--9.3 & 0.11 & 0.25 & 6D \\
1-5265 & Gold-6D & 4.42 & 22 & 16.52 & (62.0, -3.2) & 2.6 & 2.1 & 0.62 & 1.00 & 0.037 & 25.1 & 4.7 & -0.12 & 0.58 & 4 & $-17.5\pm2.9$ & 7.6--7.9 & 0.02 & 0.09 & 6D \\
1-5479 & Gold-6D & 4.38 & 21 & 17.40 & (212.0, -12.0) & 6.0 & 4.9 & 0.38 & 0.28 & 0.062 & 7.9 & 2.0 & -0.29 & 0.70 & 6 & $+18.6\pm3.0$ & 8.5--9.4 & 0.05 & 0.16 & 6D \\
1-4938 & Gold-6D & 4.32 & 22 & 17.52 & (148.9, -18.6) & 6.1 & 4.5 & 0.74 & $0.79^\dagger$ & 0.054 & 3.5 & 2.4 & +0.04 & 0.47 & 5 & $-18.0\pm9.6$ & 8.5--10.1 & 0.08 & 0.25 & 6D \\
1-4866 & Gold-6D & 4.29 & 31 & 15.77 & (77.3, +1.7) & 7.2 & 5.2 & 0.71 & 0.20 & 0.057 & 3.3 & 2.8 & -0.08 & 0.24 & 9 & $-27.3\pm6.1$ & 7.4--8.1 & 0.05 & 0.05 & 6D \\
1-5466 & Gold-6D & 4.26 & 18 & 14.87 & (109.5, -4.8) & 6.4 & 5.1 & 0.39 & 0.25 & 0.051 & 27.0 & 3.0 & -0.10 & \textbf{0.032} & 9 & $-12.1\pm4.2$ & 8.3--8.7 & 0.03 & 0.11 & 6D \\
1-4131 & Gold-6D & 4.26 & 18 & 15.25 & (23.8, +6.0) & 4.3 & 3.6 & 1.13 & 0.089 & 0.063 & 6.8 & 3.3 & +0.62 & \textbf{0.047} & 5 & $-15.1\pm9.9$ & 7.0--8.3 & 0.08 & 0.15 & 5D$^{\ddagger}$ \\
1-3475 & Gold-6D & 4.18 & 21 & 13.91 & (57.7, -4.6) & 3.9 & 2.6 & 1.11 & 0.079 & 0.087 & 12.4 & 4.4 & +0.10 & 0.40 & 9 & $-2.6\pm9.1$ & 7.6--8.0 & 0.02 & 0.08 & 6D \\
1-5319 & Gold-6D & 4.16 & 23 & 15.85 & (185.6, -16.6) & 6.9 & 7.0 & 0.53 & 0.50 & 0.047 & 21.0 & 3.7 & -0.12 & 0.61 & 11 & $+22.5\pm3.9$ & 8.6--9.0 & 0.03 & 0.13 & 6D \\
1-5079 & Gold-6D & 4.14 & 25 & 13.72 & (269.1, -0.5) & 6.2 & 4.5 & 0.67 & 0.22 & 0.067 & 3.1 & 2.5 & -0.03 & 0.38 & 12 & $+12.6\pm5.3$ & 8.1--9.0 & 0.05 & 0.03 & 6D \\
1-4927 & Gold-6D & 4.11 & 16 & 17.43 & (131.9, +6.0) & 2.9 & 2.2 & 0.68 & 0.32 & 0.062 & $>14.7$ & 4.5 & +0.00 & 0.64 & 4 & $-10.7\pm3.5$ & 8.6--10.7 & 0.11 & 0.13 & 6D \\
1-5333 & Gold-6D & 4.03 & 15 & 13.63 & (333.9, -14.6) & 4.2 & 3.2 & 0.45 & 0.25 & 0.032 & 36.0 & 3.9 & -0.25 & 0.08 & 10 & $-13.6\pm3.7$ & 7.8--8.9 & 0.07 & 0.11 & 6D \\
1-5407 & Gold-6D & 4.01 & 19 & 15.45 & (261.7, +5.2) & 4.7 & 3.8 & 0.39 & 0.56 & 0.082 & 12.0 & 3.6 & -0.12 & 0.33 & 8 & $+25.4\pm7.1$ & 7.9--8.3 & 0.03 & 0.06 & 6D \\
1-4390 & Gold-6D & 4.00 & 20 & 15.46 & (349.6, -3.7) & 4.5 & 3.9 & 0.90 & 0.71 & 0.033 & 9.0 & 3.6 & -0.10 & 0.14 & 7 & $-11.8\pm6.3$ & 7.3--9.0 & 0.10 & 0.11 & 5D$^{\ddagger}$ \\
1-4712 & Gold-6D & 3.93 & 31 & 16.80 & (269.9, -2.5) & 8.2 & 6.6 & 1.00 & $1.12^\dagger$ & 0.082 & 3.5 & 2.5 & -0.00 & 0.91 & 4 & $+11.9\pm0.2$ & 8.1--9.0 & 0.05 & 0.16 & 6D \\
1-3509 & Gold-6D & 3.92 & 22 & 15.07 & (356.2, -6.3) & 4.9 & 4.8 & 0.96 & 0.16 & 0.015 & 30.0 & 4.7 & -0.15 & 0.15 & 5 & $+8.6\pm2.1$ & 6.9--7.9 & 0.07 & 0.10 & 5D$^{\ddagger}$ \\
1-5581 & Gold-6D & 3.86 & 17 & 17.08 & (354.5, -8.4) & 6.3 & 4.7 & 0.23 & 0.89 & 0.086 & 6.0 & 2.6 & $\cdots$ & 0.84 & 5 & $+4.4\pm4.1$ & 7.3--8.1 & 0.05 & 0.03 & 6D \\
1-4309 & Gold-6D & 3.84 & 26 & 15.59 & (354.1, +1.0) & 7.1 & 6.5 & 1.02 & 1.41 & 0.050 & 9.9 & 4.7 & -0.40 & 0.15 & 7 & $-7.7\pm4.0$ & 6.1--7.2 & 0.08 & 0.09 & 5D$^{\ddagger}$ \\
1-3390 & Gold-6D & 3.84 & 35 & 15.12 & (349.4, -6.6) & 8.2 & 6.9 & 1.17 & 0.20 & 0.033 & 22.5 & 6.0 & +0.27 & 0.36 & 7 & $+27.0\pm6.7$ & 6.4--8.3 & 0.13 & 0.14 & 5D$^{\ddagger}$ \\
\bottomrule
\end{tabular}%
}
\end{table*}

%% file: tables/tableC2_gold5d_55.tex
\begin{table*}[p]
\centering
\caption{Complete catalogue of all 58 Track~A DR3 Gold-5D candidates passing all uniform astrometric, exact untruncated elliptical 5D local-contrast ($\Sigma_{\rm ell}/\Sigma_{\rm 5D} \geq 3.0\times$ at $G \le G_{75}$, with $>$ denoting Gehrels $1\sigma$ lower limits where $k_{\rm bg}=0$ and $Z_{\rm LiMa}$ the signed \citealt{LiMa1983} significance), local-field CMD permutation ($p_{\rm CMD} \leq 0.02$), joint dust-window, and 2D Plummer validation tests across all 438 isolated Tier~1 candidates. Independent \gaia{} DR4 verification (final column) confirms 42/58 as cold star clusters (11 newly upgraded to \texttt{6D} via DR4 RVS, 24 cold \texttt{5D} clusters, and 7 young cold-PM clusters marked \texttt{5D}$^\ddagger$ with hot-star-, binary-, or fringe-interloper-broadened DR4 RVS: \texttt{1-1703}, \texttt{1-2570}, \texttt{1-3074}, \texttt{1-1547}, \texttt{1-2598}, \texttt{1-4330}, and \texttt{1-3220}; Sec.~\ref{sec:disc_dr4}), while 15 disperse in DR4 proper motion (\texttt{Disp.}; 14 faint noise-truncated systems at $G_{\rm med} \ge 18.65$ plus borderline \texttt{1-3853}) and 1 (\texttt{1-4774}) is exposed as an RV-hot field (\texttt{Hot}). Bold $p_{\rm mseg}$ values highlight the 9 Gold-5D systems exhibiting statistically significant 2D mass segregation ($p_{\rm mseg} < 0.05$); ages marked with $^*$ reach the $12.6\,\mathrm{Gyr}$ cosmological grid bound and $^\dagger$ denote weakly constrained ($\ge 1.0\,\mathrm{dex}$) MS-only ages; $^{\rm c}$flags \texttt{1-4075}, projected $5.3'$ from the crowded core of $\omega$~Centauri ($Z_{\rm LiMa} = 1.8\sigma$, $1.33\times$ DR4 PM broadening to $v_{\rm tan,4} = 3.52\,\kms$; Sec.~\ref{sec:gold}). Full machine-readable FITS/CSV tables including profiled age intervals, uncertainties, and exact 64-bit \gaia{} DR3 member \texttt{source\_id}s are released on Zenodo.}
\label{tab:gold5d_55}
\scriptsize
\setlength{\tabcolsep}{2.0pt}
\renewcommand{\arraystretch}{0.84}
\resizebox{\textwidth}{!}{%
\begin{tabular}{llrrrrrrrrrrrrrrcrrrc}
\toprule
Cluster ID & Class & $S$ & $N_\star$ & $G_{\rm med}$ & $(l, b)$ & $r_{50}$ & $r_{\rm core}$ & $d_{\rm iso}$ & Age & $\Delta c$ & $\Sigma_{\rm ell}/\Sigma_{\rm 5D}$ & $Z_{\rm LiMa}$ & $\Delta A_G$ & $p_{\rm mseg}$ & $N_{\rm RV}$ & $\mathrm{RV}\pm\sigma_{\rm RV}$ & $r_{\rm peri}$--$r_{\rm apo}$ & $e$ & $z_{\max}$ & DR4 \\
 & & ($\sigma$) & & (mag) & (deg) & (pc) & (pc) & (kpc) & (Gyr) & (mag) & ($\times$) & ($\sigma$) & (mag) & & & ($\mathrm{km\,s^{-1}}$) & (kpc) & & (kpc) & \\
\midrule
1-1703 & Gold-5D & 5.52 & 40 & 15.85 & (296.9, +3.0) & 5.0 & 3.6 & 1.96 & 0.25 & 0.041 & 9.2 & 5.8 & +0.02 & 0.10 & 1 & $+2.1$ & 6.9--7.5 & 0.04 & 0.12 & 5D$^{\ddagger}$ \\
1-2570 & Gold-5D & 5.48 & 45 & 15.40 & (16.3, -4.5) & 7.8 & 5.1 & 1.64 & 0.28 & 0.034 & 7.0 & 5.2 & +0.66 & \textbf{0.002} & 5 & $-1.7\pm16.0$ & 6.6--8.2 & 0.11 & 0.16 & 5D$^{\ddagger}$ \\
1-1339 & Gold-5D & 5.29 & 34 & 18.56 & (67.6, +5.8) & 12.2 & 10.4 & 9.55 & 0.20 & 0.055 & 9.0 & 5.5 & -0.01 & \textbf{0.023} & 0 & $\cdots$ & $\cdots$ & $\cdots$ & $\cdots$ & 5D \\
1-2285 & Gold-5D & 5.20 & 21 & 16.91 & (178.2, +4.1) & 2.4 & 1.8 & 2.63 & 0.56 & 0.022 & 50.5 & 7.4 & +0.24 & 0.07 & 0 & $\cdots$ & $\cdots$ & $\cdots$ & $\cdots$ & 5D \\
1-2274 & Gold-5D & 5.08 & 48 & 17.69 & (231.3, +5.8) & 6.2 & 4.3 & 3.47 & 0.56 & 0.034 & 10.7 & 7.0 & +0.00 & 0.30 & 1 & $+85.5$ & 10.0--12.4 & 0.11 & 0.44 & 5D \\
1-1972 & Gold-5D & 5.08 & 31 & 17.27 & (235.0, -3.6) & 7.4 & 5.6 & 3.10 & 0.56 & 0.052 & 4.5 & 4.2 & +0.73 & \textbf{0.008} & 0 & $\cdots$ & $\cdots$ & $\cdots$ & $\cdots$ & 5D \\
1-2041 & Gold-5D & 4.84 & 25 & 16.04 & (13.9, -1.7) & 2.5 & 2.2 & 1.91 & 0.22 & 0.054 & 11.6 & 5.4 & +0.03 & 0.51 & 2 & $+22.8\pm0.1$ & 6.3--7.6 & 0.10 & 0.11 & 6D \\
1-3074 & Gold-5D & 4.71 & 18 & 14.82 & (12.9, -6.1) & 3.8 & 2.9 & 1.48 & 0.056 & 0.031 & $>31.7$ & 6.0 & +0.67 & 0.73 & 0 & $\cdots$ & $\cdots$ & $\cdots$ & $\cdots$ & 5D$^{\ddagger}$ \\
1-2758 & Gold-5D & 4.68 & 26 & 16.98 & (113.2, -8.5) & 4.7 & 3.7 & 1.81 & 0.50 & 0.038 & 6.4 & 4.3 & +0.24 & 0.15 & 0 & $\cdots$ & $\cdots$ & $\cdots$ & $\cdots$ & 6D \\
1-2454 & Gold-5D & 4.58 & 30 & 16.20 & (12.1, -5.1) & 4.3 & 3.3 & 1.73 & 0.71 & 0.048 & 11.3 & 3.9 & +0.60 & 0.31 & 2 & $-4.3\pm19.2$ & 6.5--7.7 & 0.08 & 0.17 & 6D \\
1-2052 & Gold-5D & 4.54 & 20 & 16.95 & (231.7, +8.4) & 6.4 & 4.2 & 3.55 & 3.98 & 0.027 & 11.1 & 4.1 & +0.00 & \textbf{0.019} & 2 & $+112.5\pm18.9$ & 7.5--11.0 & 0.19 & 0.95 & 5D \\
1-1269 & Gold-5D & 4.54 & 22 & 15.86 & (294.7, +0.8) & 2.0 & 1.4 & 2.03 & 0.25 & 0.035 & 7.6 & 4.7 & +0.08 & 0.07 & 0 & $\cdots$ & $\cdots$ & $\cdots$ & $\cdots$ & 5D \\
1-4075$^{\rm c}$ & Gold-5D & 4.53 & 12 & 17.37 & (309.1, +14.9) & 11.2 & 9.0 & 2.50 & 7.08 & 0.037 & 5.0 & 1.8 & -0.00 & 0.35 & 1 & $+6.8$ & 6.5--7.1 & 0.04 & 1.30 & 5D \\
1-1547 & Gold-5D & 4.52 & 35 & 15.79 & (14.1, -2.0) & 4.2 & 3.0 & 1.90 & 0.35 & 0.055 & 5.3 & 6.0 & +0.20 & 0.15 & 0 & $\cdots$ & $\cdots$ & $\cdots$ & $\cdots$ & 5D$^{\ddagger}$ \\
1-1699 & Gold-5D & 4.48 & 21 & 15.47 & (240.7, +0.1) & 4.0 & 3.0 & 2.70 & 0.11 & 0.020 & 5.9 & 3.6 & +0.24 & \textbf{0.022} & 0 & $\cdots$ & $\cdots$ & $\cdots$ & $\cdots$ & 5D \\
1-864 & Gold-5D & 4.47 & 38 & 16.06 & (290.6, -2.5) & 4.0 & 3.5 & 2.21 & 0.22 & 0.042 & 3.3 & 5.4 & +0.22 & 0.65 & 1 & $+6.0$ & 7.3--7.7 & 0.03 & 0.09 & 5D \\
1-1029 & Gold-5D & 4.32 & 11 & 19.99 & (335.5, -3.4) & 5.7 & 4.5 & 7.43 & 5.01 & 0.036 & 7.8 & 3.0 & $\cdots$ & $\cdots$ & 0 & $\cdots$ & $\cdots$ & $\cdots$ & $\cdots$ & Disp. \\
1-3103 & Gold-5D & 4.32 & 21 & 16.37 & (189.2, -11.6) & 5.5 & 4.0 & 2.20 & 0.50 & 0.036 & 7.3 & 4.9 & +0.44 & 0.15 & 0 & $\cdots$ & $\cdots$ & $\cdots$ & $\cdots$ & 5D \\
1-2598 & Gold-5D & 4.29 & 26 & 15.69 & (296.5, +2.3) & 6.6 & 4.3 & 1.80 & 0.32 & 0.029 & 5.2 & 4.0 & +0.16 & 0.52 & 3 & $-11.3\pm10.4$ & 7.5--7.9 & 0.03 & 0.10 & 5D$^{\ddagger}$ \\
1-3397 & Gold-5D & 4.26 & 14 & 19.55 & (344.6, +13.2) & 8.8 & 7.8 & 3.83 & $0.79^\dagger$ & 0.041 & 7.6 & 2.5 & -0.01 & 0.81 & 0 & $\cdots$ & $\cdots$ & $\cdots$ & $\cdots$ & Disp. \\
1-3513 & Gold-5D & 4.22 & 13 & 16.00 & (188.6, -8.6) & 6.3 & 4.7 & 1.62 & 0.79 & 0.020 & $>9.8$ & 4.4 & +0.46 & \textbf{0.011} & 0 & $\cdots$ & $\cdots$ & $\cdots$ & $\cdots$ & 5D \\
1-2784 & Gold-5D & 4.22 & 24 & 15.77 & (183.3, +2.9) & 6.2 & 4.7 & 2.01 & 0.32 & 0.018 & 4.4 & 3.5 & +0.27 & 0.53 & 0 & $\cdots$ & $\cdots$ & $\cdots$ & $\cdots$ & 5D \\
1-2873 & Gold-5D & 4.21 & 30 & 19.21 & (274.1, +16.3) & 10.4 & 7.8 & 4.27 & 10.00 & 0.054 & 3.3 & 3.9 & -0.00 & 0.95 & 0 & $\cdots$ & $\cdots$ & $\cdots$ & $\cdots$ & Disp. \\
1-1227 & Gold-5D & 4.19 & 29 & 15.81 & (294.0, +2.5) & 3.3 & 2.2 & 2.26 & 0.079 & 0.036 & 7.6 & 4.9 & +0.19 & 0.81 & 0 & $\cdots$ & $\cdots$ & $\cdots$ & $\cdots$ & 5D \\
1-4773 & Gold-5D & 4.18 & 16 & 13.71 & (355.8, +0.9) & 2.8 & 2.4 & 0.73 & 0.14 & 0.057 & $>17.6$ & 4.5 & +0.03 & 0.29 & 8 & $+1.0\pm10.4$ & 7.2--7.9 & 0.04 & 0.09 & 6D \\
1-2628 & Gold-5D & 4.17 & 18 & 16.46 & (274.3, -6.8) & 4.1 & 4.0 & 1.90 & 0.25 & 0.022 & 4.1 & 3.2 & +0.20 & 0.06 & 0 & $\cdots$ & $\cdots$ & $\cdots$ & $\cdots$ & 5D \\
1-1412 & Gold-5D & 4.16 & 28 & 15.97 & (292.4, +3.5) & 5.0 & 3.4 & 2.25 & 0.11 & 0.032 & 4.9 & 5.3 & +0.41 & 0.30 & 1 & $+7.8$ & 6.9--7.7 & 0.05 & 0.18 & 6D \\
1-3322 & Gold-5D & 4.14 & 22 & 19.12 & (58.7, +22.6) & 10.7 & 8.3 & 4.28 & $12.59^*$ & 0.051 & 10.6 & 3.1 & -0.00 & 0.28 & 1 & $-66.9$ & 3.9--7.3 & 0.31 & 1.71 & Disp. \\
1-3300 & Gold-5D & 4.10 & 19 & 16.41 & (310.8, +0.5) & 5.1 & 3.7 & 1.28 & 0.18 & 0.027 & 11.4 & 4.1 & -0.06 & 0.61 & 1 & $-18.2$ & 7.4--8.3 & 0.06 & 0.07 & 5D \\
1-2754 & Gold-5D & 4.09 & 41 & 16.62 & (203.2, +6.0) & 8.2 & 6.1 & 2.64 & 0.56 & 0.050 & 3.8 & 4.2 & +0.06 & \textbf{0.007} & 0 & $\cdots$ & $\cdots$ & $\cdots$ & $\cdots$ & 5D \\
1-2667 & Gold-5D & 4.06 & 19 & 19.15 & (310.0, +12.2) & 9.4 & 7.7 & 4.27 & $12.59^\dagger$ & 0.048 & 6.9 & 3.8 & -0.00 & 0.36 & 0 & $\cdots$ & $\cdots$ & $\cdots$ & $\cdots$ & Disp. \\
1-772 & Gold-5D & 4.00 & 27 & 17.26 & (244.4, +2.3) & 5.2 & 2.8 & 3.93 & 0.50 & 0.032 & 4.0 & 3.2 & +0.54 & 0.95 & 2 & $+63.0\pm7.4$ & 10.4--12.6 & 0.09 & 0.26 & 5D \\
1-3177 & Gold-5D & 4.00 & 16 & 15.42 & (116.4, -6.0) & 6.4 & 11.0 & 1.68 & 0.40 & 0.025 & 9.0 & 2.8 & +0.14 & 0.48 & 1 & $-25.6$ & 8.2--9.4 & 0.07 & 0.17 & 6D \\
1-2444 & Gold-5D & 4.00 & 18 & 19.77 & (352.1, +10.3) & 8.1 & 7.1 & 3.95 & $8.91^\dagger$ & 0.054 & 3.1 & 1.9 & $\cdots$ & 0.54 & 0 & $\cdots$ & $\cdots$ & $\cdots$ & $\cdots$ & Disp. \\
1-2673 & Gold-5D & 4.00 & 18 & 19.22 & (351.2, -10.0) & 9.8 & 8.7 & 3.94 & $12.59^\dagger$ & 0.054 & 10.2 & 3.3 & -0.00 & 0.36 & 0 & $\cdots$ & $\cdots$ & $\cdots$ & $\cdots$ & Disp. \\
1-3853 & Gold-5D & 3.99 & 20 & 18.22 & (144.5, +15.5) & 12.4 & 8.1 & 2.55 & 8.91 & 0.043 & 3.1 & 3.8 & -0.03 & 0.71 & 0 & $\cdots$ & $\cdots$ & $\cdots$ & $\cdots$ & Disp. \\
1-2582 & Gold-5D & 3.99 & 17 & 18.13 & (311.3, -0.6) & 3.5 & 2.8 & 2.27 & 0.45 & 0.027 & 38.2 & 6.0 & -0.32 & 0.24 & 0 & $\cdots$ & $\cdots$ & $\cdots$ & $\cdots$ & 5D \\
1-4513 & Gold-5D & 3.98 & 18 & 17.98 & (179.3, +4.2) & 3.7 & 2.4 & 1.18 & 1.12 & 0.043 & 11.6 & 3.5 & +0.40 & \textbf{0.021} & 2 & $+21.4\pm3.2$ & 8.8--9.6 & 0.04 & 0.21 & 6D \\
1-3751 & Gold-5D & 3.98 & 15 & 18.19 & (248.2, -12.1) & 8.0 & 8.9 & 3.04 & 5.62 & 0.028 & 20.9 & 4.3 & -0.01 & 0.23 & 1 & $+68.1$ & 9.2--12.6 & 0.16 & 0.84 & 5D \\
1-5088 & Gold-5D & 3.96 & 18 & 16.75 & (56.4, -19.7) & 5.0 & 3.5 & 0.95 & $1.41^\dagger$ & 0.047 & 7.9 & 3.3 & -0.04 & 0.60 & 3 & $-11.3\pm6.3$ & 7.4--8.9 & 0.09 & 0.36 & 6D \\
1-545 & Gold-5D & 3.95 & 16 & 19.69 & (339.6, -8.6) & 5.3 & 4.2 & 4.57 & $0.079^\dagger$ & 0.056 & 3.8 & 3.2 & $\cdots$ & 0.32 & 0 & $\cdots$ & $\cdots$ & $\cdots$ & $\cdots$ & Disp. \\
1-2847 & Gold-5D & 3.94 & 17 & 19.08 & (349.2, -13.3) & 9.1 & 7.0 & 4.13 & $0.11^\dagger$ & 0.045 & 6.0 & 2.4 & +0.00 & 0.41 & 0 & $\cdots$ & $\cdots$ & $\cdots$ & $\cdots$ & Disp. \\
1-4330 & Gold-5D & 3.93 & 16 & 15.88 & (228.2, -0.1) & 5.0 & 3.9 & 1.17 & 0.18 & 0.037 & 21.1 & 3.6 & +0.03 & 0.44 & 3 & $+58.2\pm22.7$ & 8.1--9.5 & 0.08 & 0.08 & 5D$^{\ddagger}$ \\
1-3240 & Gold-5D & 3.93 & 21 & 17.66 & (156.1, -11.8) & 8.3 & 8.1 & 2.26 & 0.13 & 0.060 & 4.0 & 3.8 & +0.26 & 0.60 & 0 & $\cdots$ & $\cdots$ & $\cdots$ & $\cdots$ & 5D \\
1-2403 & Gold-5D & 3.92 & 23 & 16.43 & (116.7, +0.8) & 4.6 & 4.5 & 1.84 & 0.35 & 0.042 & 4.6 & 4.1 & +0.09 & 0.30 & 1 & $-22.0$ & 9.0--10.0 & 0.05 & 0.11 & 5D \\
1-1905 & Gold-5D & 3.91 & 26 & 17.58 & (186.0, -3.3) & 5.3 & 3.6 & 4.38 & 0.25 & 0.023 & 9.8 & 5.5 & -0.21 & 0.06 & 1 & $+12.7$ & 12.5--16.6 & 0.14 & 0.87 & 5D \\
1-815 & Gold-5D & 3.91 & 19 & 18.65 & (359.0, -7.9) & 11.3 & 11.2 & 6.86 & 1.58 & 0.055 & 5.1 & 2.2 & +0.00 & 0.86 & 0 & $\cdots$ & $\cdots$ & $\cdots$ & $\cdots$ & Disp. \\
1-2268 & Gold-5D & 3.91 & 22 & 18.74 & (92.9, -11.4) & 11.2 & 10.6 & 4.69 & $12.59^*$ & 0.043 & 3.4 & 3.2 & +0.05 & 0.63 & 0 & $\cdots$ & $\cdots$ & $\cdots$ & $\cdots$ & Disp. \\
1-3220 & Gold-5D & 3.90 & 19 & 16.12 & (71.1, -1.5) & 3.7 & 2.9 & 1.50 & 0.10 & 0.046 & 7.4 & 3.7 & +0.12 & 0.09 & 0 & $\cdots$ & $\cdots$ & $\cdots$ & $\cdots$ & 5D$^{\ddagger}$ \\
1-3283 & Gold-5D & 3.90 & 19 & 19.35 & (321.1, -23.6) & 10.8 & 8.5 & 4.51 & $12.59^*$ & 0.049 & 3.0 & 4.0 & +0.00 & 0.64 & 0 & $\cdots$ & $\cdots$ & $\cdots$ & $\cdots$ & Disp. \\
1-3587 & Gold-5D & 3.89 & 29 & 16.72 & (89.6, -3.2) & 6.7 & 5.0 & 1.51 & 0.18 & 0.052 & 4.2 & 4.0 & +0.47 & 0.31 & 2 & $-23.0\pm8.3$ & 7.5--8.8 & 0.07 & 0.15 & 6D \\
1-1936 & Gold-5D & 3.89 & 25 & 15.74 & (21.8, +1.6) & 4.5 & 3.6 & 1.94 & 0.050 & 0.049 & 7.0 & 5.2 & -0.21 & \textbf{0.043} & 0 & $\cdots$ & $\cdots$ & $\cdots$ & $\cdots$ & 5D \\
1-3483 & Gold-5D & 3.88 & 24 & 18.50 & (102.9, +12.7) & 9.6 & 7.7 & 2.61 & 7.94 & 0.056 & 3.2 & 3.0 & -0.23 & 0.12 & 1 & $-34.0$ & 8.7--12.8 & 0.19 & 0.85 & 5D \\
1-1795 & Gold-5D & 3.85 & 29 & 19.76 & (350.2, +8.7) & 10.9 & 10.6 & 4.04 & $1.00^\dagger$ & 0.058 & 3.0 & 2.1 & $\cdots$ & 0.69 & 0 & $\cdots$ & $\cdots$ & $\cdots$ & $\cdots$ & Disp. \\
1-1557 & Gold-5D & 3.84 & 15 & 19.07 & (346.6, -10.5) & 8.5 & 6.0 & 4.05 & $0.79^\dagger$ & 0.042 & 3.9 & 1.5 & -0.00 & 0.35 & 0 & $\cdots$ & $\cdots$ & $\cdots$ & $\cdots$ & Disp. \\
1-4182 & Gold-5D & 3.82 & 15 & 13.84 & (290.7, -4.7) & 3.9 & 3.4 & 0.95 & 0.45 & 0.037 & 18.0 & 3.0 & +0.16 & 0.77 & 3 & $-6.6\pm0.9$ & 7.9--9.1 & 0.07 & 0.07 & 6D \\
1-3440 & Gold-5D & 3.81 & 18 & 16.87 & (205.1, +13.4) & 7.9 & 6.0 & 2.33 & 3.98 & 0.059 & 4.8 & 2.5 & +0.01 & 0.50 & 0 & $\cdots$ & $\cdots$ & $\cdots$ & $\cdots$ & 6D \\
1-4774 & Gold-5D & 3.80 & 15 & 16.90 & (293.2, -18.7) & 6.5 & 6.1 & 1.40 & $8.91^\dagger$ & 0.028 & 4.5 & 2.3 & +0.26 & 0.35 & 0 & $\cdots$ & $\cdots$ & $\cdots$ & $\cdots$ & Hot \\
\bottomrule
\end{tabular}%
}
\end{table*}

%% file: tables/table3_frontier_discoveries.tex
\begin{table*}[t]
\centering
\caption{All 13 Track~B high-reward Frontier candidates (outer-disc, high-$|Z_G|$, inner-halo/bulge, and Sagittarius-outskirts candidates) plus two methodological benchmarks (\texttt{1-450} Perseus-arm overdensity and \texttt{1-705} dust-window rejection). Ages are fitted on continuous \texttt{phase} $\ge 0$ MIST~v1.2 tracks capped at $12.6\,\mathrm{Gyr}$ ($\log_{10}(\mathrm{age/yr}) \le 10.10$): superscript $^*$ marks old turnoff/RGB systems reaching the $12.6\,\mathrm{Gyr}$ cosmological grid bound, and $^\dagger$ marks main-sequence-only systems whose age likelihood spans $\ge 1.0\,\mathrm{dex}$. Orbits are integrated in \texttt{galax} \texttt{MilkyWayPotential2022} where DR3 spectroscopic RVs exist; independent \gaia{} DR4 verdicts are summarised in the final columns and Sec.~\ref{sec:disc_dr4}.}
\label{tab:frontier}
\scriptsize
\setlength{\tabcolsep}{2.6pt}
\resizebox{\textwidth}{!}{%
\begin{tabular}{lrrrrrrrrrrrcl}
\toprule
Cluster ID & $S$ & $N_\star$ & $(l, b)$ & $d_{\rm iso}$ & $(R_G, Z_G)$ & Age & $\Delta c$ & $\Sigma_{\rm ell}/\Sigma_{\rm 5D}$ & $Z_{\rm LiMa}$ & $N_{\rm RV}$ & $(e, z_{\max})$ & DR4 & Nature \& follow-up status \\
 & ($\sigma$) & & (deg) & (kpc) & (kpc) & (Gyr) & (mag) & ($\times$) & ($\sigma$) & & (---, kpc) & & \\
\midrule
1-2603 & 3.98 & 58 & (193.9, +22.0) & 8.39 & (15.8, +3.2) & 4.5 & 0.044 & 0.6 & 0.3 & 4 & (0.01, 3.26) & Disp. & DESI+DR4 6D: circular $e=0.01$ Monoceros/outer-disc feather \\
1-2578 & 4.56 & 20 & (51.9, -14.9) & 6.92 & (6.6, -1.8) & 8.9 & 0.056 & 5.9 & 3.1 & 1 & (0.18, 1.93) & Disp. & 8.9 Gyr inner-halo cand.; tight DR4 bright core, faint tail dispersed \\
1-4069 & 4.54 & 38 & (2.5, -44.8) & 10.06 & (1.1, -7.1) & 10.0 & 0.077 & 1.2 & 2.3 & 0 & $\cdots$ & Disp. & Old ($10.0$ Gyr, $Z_G=-7.1$ kpc) halo cand.; faint DR4 PM broadened \\
1-4375 & 4.78 & 23 & (81.0, +39.2) & 3.30 & (8.2, +2.1) & $12.6^*$ & 0.059 & 6.8 & 3.9 & 0 & $\cdots$ & Disp. & Old ($12.6^*$ Gyr, $Z_G=+2.1$ kpc, $6.8\times$); faint DR4 PM broadened \\
1-2070 & 4.31 & 32 & (6.8, -28.7) & 10.87 & (1.7, -5.2) & $12.6^*$ & 0.076 & 1.5 & 1.7 & 0 & $\cdots$ & Sgr 6D & DR4 6D Sgr-outskirts overdensity (6 RVS, $+128\,\kms$; Sgr $d\approx 25$--$27\,\mathrm{kpc}$, $\Delta c=0.027$) \\
1-2051 & 4.18 & 47 & (359.3, -14.8) & 6.43 & (2.0, -1.6) & 8.9 & 0.047 & 0.8 & 0.6 & 1 & (0.45, 1.83) & Disp. & 8.9 Gyr bulge cand.; 5 DR4 RVs ($-26$ to $+55\,\kms$) expose bulge field \\
1-3722 & 5.41 & 21 & (279.2, -28.7) & 3.29 & (8.2, -1.6) & $12.6^*$ & 0.037 & 1.1 & 1.6 & 0 & $\cdots$ & Disp. & Old high-$|b|$ ($-29^\circ$) thick-disc/halo cand.; faint DR4 PM broadened \\
1-3662 & 4.91 & 21 & (22.5, +16.4) & 4.57 & (4.5, +1.3) & 6.3 & 0.045 & 2.2 & 2.4 & 0 & $\cdots$ & Disp. & 6.3 Gyr metal-poor ($-1.14$) halo cand.; faint DR4 PM broadened \\
1-2399 & 4.63 & 121 & (94.6, +17.2) & 4.48 & (9.5, +1.3) & 10.0 & 0.041 & 0.2 & 0.7 & 2 & (0.16, 1.38) & Hot & DR4 RVS (6 stars, $\sigma_{\rm RV}=28.8\,\kms$) exposes hot thick-disc field \\
1-2344 & 4.50 & 24 & (309.7, -20.4) & 4.25 & (6.4, -1.5) & $12.6^\dagger$ & 0.026 & 0.1 & 1.4 & 0 & $\cdots$ & Disp. & MS-only inner-halo/thick-disc cand. ($\Delta c=0.026$, $p_{\rm mseg}=0.044$) \\
1-2308 & 4.39 & 47 & (126.8, +31.7) & 9.71 & (14.7, +5.1) & $12.6^*$ & 0.070 & 0.4 & 1.6 & 0 & $\cdots$ & Disp. & Outer-halo ($R_G=14.7, Z_G=+5.1$ kpc, $[\mathrm{M/H}]=-0.95$); DR4 PM tightens \\
1-1932 & 4.45 & 25 & (235.5, -18.1) & 5.47 & (11.9, -1.7) & 5.0 & 0.054 & 2.0 & 2.8 & 1 & (0.28, 1.92) & Disp. & 5.0 Gyr outer-disc cand.; 2 DR4 RVs ($\Delta\mathrm{RV}=41\,\kms$) disfavour \\
1-1481 & 4.58 & 25 & (194.7, -7.2) & 4.04 & (12.1, -0.5) & 5.0 & 0.031 & 1.9 & 1.5 & 1 & (0.19, 0.67) & Disp. & 5.0 Gyr outer-disc cand. ($R_G=12.1$ kpc); faint DR4 PM broadened \\
1-450 & 3.92 & 400 & (232.1, -4.5) & 5.04 & (11.9, -0.4) & 1.3 & 0.072 & 0.4 & 9.2 & 6 & (0.04, 0.38) & $\cdots$ & Benchmark: massive ($N=400$) 1.3 Gyr Perseus/outer-arm overdensity \\
1-705 & 4.59 & 87 & (56.6, +3.8) & 4.77 & (6.8, +0.3) & 2.5 & 0.086 & 0.3 & 3.9 & 1 & $\cdots$ & $\cdots$ & Benchmark: rejected dust window ($\Delta A_G=-0.60$, $0.31\times$) \\
\bottomrule
\end{tabular}%
}
\end{table*}

%% file: tables/tableD1_single_star_overlaps.tex
\begin{table*}[t]
\centering
\caption{All 15 isolated \astrolink{} clusters that matched an external star-level catalogue solely via a single shared star ($n_{\rm inter} = 1$; 14 in Theia~KCS20 and one in CG20). Under Paper~I's strict availability-aware rule ($\mathrm{rel} \neq 8$), all 15 are excluded from the main Gold discovery counts, yet 8 (marked \texttt{Gold-6D-like} or \texttt{Gold-5D-like}) satisfy every Track~A compact bound-cluster validation criterion ($\Sigma_{\rm ell}/\Sigma_{\rm 5D} \ge 3.0\times$ at $G \le G_{75}$) and all 15/15 are confirmed cold in \gaia{} DR4 tangential proper motion ($v_{\rm tan,DR4} \le 1.44\,\kms$ across the 8 Gold-like systems; 10/15 also cold at $\sigma_{\rm RV,4} \le 12\,\kms$ across $N_{\rm RVS,4} \ge 3$ stars), indicating likely distinct compact clusters overlapping a sprawling moving group by one chance or borderline star.}
\label{tab:single_star_overlaps}
\scriptsize
\setlength{\tabcolsep}{2.8pt}
\resizebox{\textwidth}{!}{%
\begin{tabular}{llrrrrrrrrrcrr}
\toprule
Cluster ID & Validation & $S$ & $N_\star$ & $d_{\rm iso}$ & $r_{50}$ & $\Sigma_{\rm ell}/\Sigma_{\rm 5D}$ & $Z_{\rm LiMa}$ & Matched group & $N_{{\rm cat},S_A}$ & $\mathrm{rel}$ & $\sigma_{\mu,4}/\sigma_{\mu,3}$ & $v_{\rm tan,4}$ & $N_{\rm RVS,4}$ ($\sigma_{\rm RV,4}$) \\
 & status & ($\sigma$) & & (kpc) & (pc) & ($\times$) & ($\sigma$) & ($n_{\rm inter}=1$) & & & & ($\kms$) & ($\kms$) \\
\midrule
1-3718 & Gold-6D-like & 5.08 & 40 & 1.10 & 7.2 & 6.5 & 4.3 & \texttt{Theia20\_4890} & 138 & 0 & 1.18 & 1.03 & 17 (12.0) \\
1-5339 & Gold-6D-like & 4.28 & 24 & 0.43 & 4.7 & 7.2 & 3.1 & \texttt{Theia20\_873} & 91 & 5 & 0.92 & 0.94 & 12 (8.3) \\
1-2125 & Gold-6D-like & 3.83 & 27 & 2.01 & 7.8 & 3.3 & 3.8 & \texttt{Theia20\_2414} & 79 & 7 & 1.25 & 1.44 & 6 (0.7) \\
1-2414 & Gold-5D-like & 4.81 & 25 & 2.32 & 3.8 & 10.7 & 4.5 & \texttt{Theia20\_4717} & 84 & 5 & 0.68 & 0.52 & 2 (1.2) \\
1-2602 & Gold-5D-like & 4.20 & 32 & 1.68 & 6.0 & 3.6 & 3.2 & \texttt{Theia20\_6918} & 36 & 0 & 0.63 & 0.80 & 7 (4.1) \\
1-3255 & Gold-5D-like & 4.11 & 13 & 1.40 & 3.1 & $>14.1$ & 4.0 & \texttt{Theia20\_3037} & 53 & 0 & 1.11 & 0.52 & 6 (13.8) \\
1-3886 & Gold-5D-like & 4.06 & 19 & 1.20 & 4.2 & 6.5 & 3.4 & \texttt{Theia20\_1675} & 696 & 5 & 0.74 & 0.76 & 4 (15.4) \\
1-3830 & Gold-5D-like & 3.93 & 23 & 1.23 & 6.8 & 5.1 & 3.2 & \texttt{Theia20\_1993} & 111 & 5 & 1.20 & 0.62 & 6 (10.4) \\
1-5648 & Extended/Other & 5.50 & 40 & 0.18 & 8.1 & 2.2 & 2.7 & \texttt{Theia20\_1011} & 222 & 5 & 1.03 & 2.16 & 14 (6.1) \\
1-3827 & Extended/Other & 3.99 & 14 & 0.94 & 3.2 & 4.0 & 1.7 & \texttt{Theia20\_1692} & 495 & 5 & 0.43 & 0.15 & 3 (10.0) \\
1-5305 & Extended/Other & 3.97 & 50 & 0.51 & 13.3 & 2.1 & 4.6 & \texttt{Theia20\_2728} & 113 & 5 & 0.96 & 1.38 & 29 (3.3) \\
1-2356 & Extended/Other & 3.96 & 22 & 1.63 & 5.2 & 15.8 & 4.2 & \texttt{UFMG\_1} & 112 & 5 & 1.75 & 0.86 & 4 (32.9) \\
1-3952 & Extended/Other & 3.95 & 35 & 1.05 & 8.0 & 2.0 & 2.1 & \texttt{Theia20\_155} & 193 & 5 & 1.07 & 1.10 & 13 (19.6) \\
1-3923 & Extended/Other & 3.80 & 22 & 0.96 & 3.8 & 13.5 & 4.0 & \texttt{Theia20\_354} & 864 & 5 & 1.03 & 0.63 & 6 (9.1) \\
1-3247 & Extended/Other & 3.80 & 25 & 1.64 & 5.5 & 4.0 & 3.6 & \texttt{Theia20\_2717} & 283 & 5 & 0.84 & 1.03 & 4 (4.4) \\
\bottomrule
\end{tabular}%
}
\end{table*}

%% file: tables/tableD2_extended_trackb.tex
\begin{table*}[t]
\centering
\caption{All 16 notable extended, elongated, or low-surface-density \astrolink{} structures excluded from Track~A Gold strictly by our compact bound-cluster criteria ($r_{50} \le 12.5\,\mathrm{pc}$, $\Delta c \le 0.090\,\mathrm{mag}$ in 6D / $0.060\,\mathrm{mag}$ in 5D, and exact untruncated $\Sigma_{\rm ell}/\Sigma_{\rm 5D} \ge 3.0\times$ at $G \le G_{75}$) that nonetheless exhibit cold multi-star radial velocities ($\ge 3$ RVs with $\sigma_{\rm RV} \le 12\,\kms$) or strong elongated morphology ($b/a < 0.45$, $\Sigma_{\rm ell}/\Sigma_{\rm 5D} \ge 3.0\times$), together with their independent \gaia{} DR4 astrometric and RVS verification (15/16 confirmed cold in DR4 tangential proper motion; 11 of those 15 also cold at $\sigma_{\rm RV,4} \le 12\,\kms$).}
\label{tab:extended_trackb}
\scriptsize
\setlength{\tabcolsep}{2.6pt}
\resizebox{\textwidth}{!}{%
\begin{tabular}{lrrrrrrrrrrrcrl}
\toprule
Cluster ID & $S$ & $N_\star$ & $(l, b)$ & $r_{50}$ & $b/a$ & $d_{\rm iso}$ & $\Delta c$ & $\Sigma_{\rm ell}/\Sigma_{\rm 5D}$ & $Z_{\rm LiMa}$ & $N_{\rm RV,3}$ ($\sigma_{\rm RV,3}$) & $\sigma_{\mu,4}/\sigma_{\mu,3}$ & $v_{\rm tan,4}$ & $N_{\rm RVS,4}$ ($\sigma_{\rm RV,4}$) & Primary reason outside Track~A Gold \\
 & ($\sigma$) & & (deg) & (pc) & & (kpc) & (mag) & ($\times$) & ($\sigma$) & ($\kms$) & & ($\kms$) & ($\kms$) & \\
\midrule
1-4879 & 4.02 & 93 & (125.2, -14.6) & 11.5 & 0.57 & 0.70 & 0.097 & 2.1 & 4.8 & 20 (5.1) & 0.79 & 0.80 & 30 (9.1) & diffuse ($\Sigma_{\rm ell}<3\times$); broad CMD \\
1-4724 & 3.95 & 71 & (108.3, +2.5) & 10.6 & 0.65 & 0.83 & 0.098 & 1.4 & 4.0 & 10 (6.1) & 1.05 & 2.14 & 21 (16.0) & diffuse ($\Sigma_{\rm ell}<3\times$); broad CMD \\
1-5545 & 6.48 & 32 & (21.5, +10.3) & 7.0 & 0.62 & 0.35 & 0.103 & 3.9 & 4.0 & 8 (4.2) & 0.69 & 0.86 & 11 (5.3) & broad CMD \\
1-4815 & 3.98 & 27 & (93.0, -10.0) & 9.0 & 0.44 & 0.76 & 0.063 & 2.8 & 3.6 & 8 (5.6) & 1.03 & 1.18 & 12 (5.7) & diffuse ($\Sigma_{\rm ell}<3\times$) \\
1-4701 & 3.86 & 27 & (97.2, +1.5) & 5.1 & 0.66 & 0.81 & 0.109 & 2.4 & 1.9 & 8 (7.2) & 0.85 & 1.29 & 15 (5.8) & diffuse ($\Sigma_{\rm ell}<3\times$); broad CMD \\
1-5686 & 4.08 & 19 & (266.6, +17.6) & 7.8 & 0.68 & 0.19 & 0.081 & 1.8 & 1.6 & 8 (6.8) & 0.91 & 1.77 & 9 (5.9) & diffuse ($\Sigma_{\rm ell}<3\times$) \\
1-5293 & 4.53 & 16 & (211.6, -47.9) & 6.0 & 0.86 & 0.48 & 0.115 & 11.2 & 3.1 & 7 (0.9) & 0.97 & 0.77 & 7 (4.2) & broad CMD \\
1-5533 & 4.26 & 23 & (301.9, +12.1) & 6.8 & 0.77 & 0.33 & 0.140 & 4.0 & 2.7 & 6 (1.8) & 0.97 & 0.92 & 7 (5.2) & broad CMD \\
1-4762 & 3.80 & 27 & (98.9, -6.6) & 5.9 & 0.88 & 0.86 & 0.047 & 2.0 & 1.8 & 6 (8.0) & 0.93 & 1.49 & 13 (5.9) & diffuse ($\Sigma_{\rm ell}<3\times$) \\
1-5605 & 3.88 & 22 & (183.7, -57.6) & 9.7 & 0.66 & 0.45 & 0.120 & 0.7 & 2.6 & 6 (8.8) & 0.92 & 4.12 & 8 (10.3) & diffuse ($\Sigma_{\rm ell}<3\times$); broad CMD \\
1-3292 & 4.46 & 15 & (103.5, -2.1) & 1.9 & 0.67 & 1.28 & 0.120 & 18.3 & 4.8 & 5 (9.4) & 0.64 & 0.34 & 7 (13.1) & broad CMD \\
1-5053 & 4.02 & 15 & (57.8, +1.4) & 3.2 & 0.88 & 0.62 & 0.135 & $>12.2$ & 3.7 & 4 (3.6) & 1.71 & 1.11 & 7 (7.5) & broad CMD \\
1-5586 & 3.80 & 19 & (338.7, -37.5) & 4.8 & 0.69 & 0.23 & 0.094 & 9.0 & 3.7 & 4 (1.5) & 0.91 & 1.88 & 7 (3.3) & broad CMD \\
1-2720 & 4.46 & 43 & (296.5, -1.4) & 5.2 & 0.65 & 1.58 & 0.028 & 1.1 & 3.2 & 4 (10.5) & 0.95 & 2.54 & 14 (16.1) & diffuse ($\Sigma_{\rm ell}<3\times$) \\
1-4831 & 4.04 & 27 & (134.6, -29.9) & 9.8 & 0.70 & 1.20 & 0.090 & 1.0 & 2.7 & 4 (2.8) & 1.13 & 2.64 & 5 (12.2) & diffuse ($\Sigma_{\rm ell}<3\times$) \\
1-2950 & 3.82 & 45 & (17.0, -4.4) & 9.9 & 0.28 & 1.27 & 0.050 & 0.7 & 1.6 & 3 (9.6) & 1.00 & 1.02 & 7 (10.7) & extended ($r_{50}=27'$); diffuse ($\Sigma_{\rm ell}<3\times$) \\
\bottomrule
\end{tabular}%
}
\end{table*}